\documentclass[11pt,a4paper]{article}
\usepackage[T1]{fontenc}
\usepackage{xcolor}
\definecolor{grapheditcolor}{HTML}{000000}
\newcommand{\graphedit}[1]{{\color{grapheditcolor}#1}}
\usepackage{lmodern,microtype,amsmath,amssymb,amsthm,mathtools}
\usepackage[margin=25mm]{geometry}
\usepackage{enumitem}
\usepackage{mdframed}
\newmdenv[linecolor=black,linewidth=.4pt,backgroundcolor=white,
  innerleftmargin=8pt,innerrightmargin=8pt,
  innertopmargin=6pt,innerbottommargin=6pt]{assumptionframe}
\usepackage[hidelinks]{hyperref}
\hypersetup{pdftitle={Robust thermal topological order in sound quantum codes},
  pdfauthor={Wojciech De Roeck, Andy Lucas, Nathan Vandenbosch},pdflang={en-GB}}
\setlist{leftmargin=*,itemsep=5pt,topsep=5pt}
\newcommand{\supp}{\operatorname{supp}}

\newcommand{\diam}{\operatorname{diam}}
\newcommand{\e}{\mathrm e}
\newcommand{\Xsp}{X_{\mathrm{spin}}}
\newcommand{\Xch}{X_{\mathrm{chk}}}
\newcommand{\Scal}{\mathcal S}
\newcommand{\Qcal}{\mathcal Q}
\newcommand{\Stab}{\mathsf S}

\theoremstyle{plain}
\newtheorem{theorem}{Theorem}
\newtheorem{lemma}{Lemma}[section]
\newtheorem{corollary}{Corollary}[section]

\newtheorem{proposition}{Proposition}[section]
\theoremstyle{definition}
\newtheorem{assumption}{Assumption}
\newtheorem{assumptionprime}{Assumption}

\newtheoremstyle{paperremark}{4pt}{4pt}{\normalfont}{}{\itshape}{.}{.5em}
  {\thmname{#1}\thmnote{\space\textit{(#3)}}}
\theoremstyle{paperremark}
\newtheorem*{remark}{Remark}
\theoremstyle{remark}
\numberwithin{equation}{section}

\usepackage{graphicx,wrapfig,capt-of,float}

\newcommand{\Tr}{\operatorname{Tr}}

\usepackage{tikz}
\usetikzlibrary{arrows.meta}
\definecolor{sea}{HTML}{126864}
\definecolor{slate}{HTML}{475568}

\usepackage{amsthm} 

\theoremstyle{definition}
\newtheorem{definition}{Definition}[section]

\title{Robust thermal topological order in sound quantum codes}
\author{{Wojciech De Roeck$^{1}$, Andrew Lucas$^{2}$, and Nathan Vandenbosch$^{1}$}\\[3pt]
  \small\graphedit{$^{1}$Institute for Theoretical Physics, KU Leuven, 3001 Leuven, Belgium}\\
  \small\graphedit{$^{2}$Department of Physics and Center for Theory of Quantum Matter,}\\
  \small\graphedit{University of Colorado Boulder, Boulder, CO 80309, USA}}
\date{\today}

\begin{document}
\maketitle

\begin{abstract}
  We prove that thermal topological order is robust to perturbations in quantum codes obeying a suitable soundness condition at sufficiently low temperature.   Higher homological product codes, including the four-dimensional toric code, are natural applications of the general result.   The dressed logical symmetry algebra of the unperturbed code is an emergent higher-form symmetry of the perturbed code, implying that quantum information is robustly stored in the perturbed system without requiring a new perturbation-dependent decoder.   Our proof uses a generalized spacetime cluster expansion of the thermal partition function, applicable to perturbations around commuting but non-classical Hamiltonians. 
\end{abstract}

\section{Introduction}\label{sec:intro}

\subsection{Motivation for our work}\label{subsec:intro-motivation}
Quantum codes are a paradigmatic example of a stable gapped phase of quantum matter {\cite{BravyiHastingsMichalakis2010}}.  \graphedit{Two local Hamiltonians joined by a uniformly gapped path belong to the same ground-state phase. Quasiadiabatic continuation along the path relates their ground spaces by a quasilocal unitary~\cite{HastingsWen2005,BachmannEtAl2012}.}  There are a number of reasons why studying quantum codes from this perspective has been fruitful.  (1) Most interesting quantum codes, such as the toric code {\cite{Kitaev2003}}, exhibit topological order:  their ground states cannot be connected in this way to a trivial short-range entangled state. {For preparation-depth lower bounds for topological code states, including dissipative preparation, see \cite{KoenigPastawski2014}.}   (2) This topological order is \emph{robust to arbitrary few-body perturbations}, meaning that codes represent \emph{absolutely stable} phases (to weak perturbations) from the ground state perspective.  (3) Exotic families of modern quantum low-density parity-check (LDPC) codes have been developed\graphedit{~\cite{PanteleevKalachev2022,LeverrierZemor2022}}, which exhibit exciting properties: they are $q$-local (few-body) Hamiltonians, exhibiting extensive ground state entropy (which is stable), together with extreme robustness to errors {\cite{YinLucas2025,DeRoeckEtAl2025}}. 

By now, there is a rather complete theory of the stability of topological order in the ground states of quantum codes\graphedit{~\cite{BravyiHastingsMichalakis2010,BravyiHastings2011,MichalakisZwolak2013,NachtergaeleSimsYoung2022}}.  In this paper, we are interested in extending the notions of stability for quantum codes as phases of matter from zero temperature to finite temperature.

  Indeed, thinking about the stability of a phase at finite temperature is a far more ancient subject in physics -- we live at finite temperature and the interesting phases around us (solids, ferromagnets, etc.) are all stable to thermal fluctuations.  For \emph{classical} phases like ferromagnets, there do exist longstanding stability theorems at finite temperature {\cite{BorgsKoteckyUeltschi1996}}, both to classical and quantum perturbations that respect the symmetry.  (Symmetry-breaking perturbations qualitatively change the phase diagram, as they render a false vacuum metastable \cite{Yin:2024hjm}.)   It is natural to ask whether quantum codes may also form stable phases at finite temperature.   However, this is a more subtle question for two reasons.  Firstly, unlike classical magnets, there is no local order parameter for a quantum code: instead, a "quantum code phase" can be understood as spontaneously breaking a higher-form symmetry {\cite{GaiottoKapustinSeibergWillett2015}}. This means that certain technical tools used to characterize the robustness of a symmetry-broken phase must be generalized. Secondly, and more importantly, one expects that quantum codes have the chance to be stable to symmetry-breaking perturbations -- indeed, an analogous phenomenon is very well-established for the ground-state stability of codes.  One therefore expects at least some technical complications will arise when trying to generalize the existing theory of the stability of classical magnets (which can also be understood as codes) to a more general theory of the stability of quantum codes.

It is not expected that every quantum code which is stable in the ground state sense above, will also be stable at finite temperature.  Indeed, we can compare two quantum codes, both of which are robust as ground-state phases:  the toric code in two (spatial) dimensions vs. four dimensions.   In two dimensions, excitations in the unperturbed model are point-like anyons, which can freely proliferate once they are created.  It is therefore known that at finite temperature, the thermal Gibbs state $\rho \propto e^{-\beta H}$ of this model is topologically trivial {in the finite-temperature circuit sense of \cite{Hastings2011Thermal}}.  In four dimensions, excitations are loop-like and suppressed at low temperatures\graphedit{~\cite{DennisKitaevLandahlPreskill2002,AlickiEtAl2010}}; $\rho$ is now impossible to prepare with a constant-depth channel at sufficiently low temperatures\graphedit{~\cite{Hastings2011Thermal}}.  We define this property as \emph{thermal topological order}.    These are known statements about the unperturbed codes. \graphedit{For an entanglement diagnostic of the same dimensional distinction, see~\cite{LuHsiehGrover2020}.}  The question we will address in this paper is:  are such properties robust to perturbations?  

We will answer this question for the four-dimensional toric code, and many generalizations thereof, in this paper.   Our main result is that the following four properties\footnote{ These properties are stated in Assumption \ref{ass:coding-structure} in coding language. Assumption \ref{ass:coding-structure} implies the slightly weaker Assumption~\ref{ass:logarithmic-structure}, which are stated in the language of quantum many-body systems and imply all our result. Assumption~\ref{ass:logarithmic-structure} are easier to verify for our examples in Section \ref{sec:examples}} imply thermal topological order is robust to arbitrary geometrically-local perturbations:
\begin{enumerate}[label=\textup{(\arabic*)}]
\item no order parameter (logical operator) in a ball of radius ${R_N}=\Omega(\log n)$;
\item local topological order (a.k.a quadratic check soundness) in the same regions;
\item quadratic soundness: intuitively, every sufficiently low-energy excitation acts on a bounded number of qubits;
\item there are redundancy conditions (metachecks) that constrain the possible excitations of the model, and every solution to these metachecks of sufficiently small size corresponds to a physical error.
\end{enumerate} 
\textcolor{black}{For the four-dimensional toric code, the scale $R_N$ can be taken to be of order $L$, the linear system size.}

Under these conditions, we consider Hamiltonian $H=H_0-V$, where $V$ is extensive but acts weakly on any given qubit, and $H_0$ corresponds to the commuting and frustration-free Hamiltonian defining a quantum stabilizer code, satisfying the above assumptions. Our main results, stated in {\color{black}Theorems \ref{thm:emergent-symmetry} and \ref{thm:thermal-preparation-stability}}, are 
\par\smallskip
\noindent\begingroup%
\setlength{\fboxsep}{8pt}%
\setlength{\fboxrule}{.5pt}%
\fcolorbox{black!55}{black!3}{%
\begin{minipage}{\dimexpr\linewidth-2\fboxsep-2\fboxrule\relax}

\begin{enumerate}[label=\textup{(\arabic*)},nosep]
\item There is an "emergent higher-form symmetry" captured by the dressed logical algebra\graphedit{~\cite{AlickiEtAl2010,BombinEtAl2013}}:  in particular, we can construct logical operators $\overline{L}$ which are approximately conserved under time evolution with the full Hamiltonian:
\[
\left|\operatorname{Tr}\!\left(\rho_\beta e^{iHt}\overline L e^{-iHt}\overline L\right)-1\right|
 \leq C |t|\,{\color{black}e^{-cR_N}}.
\]
\item 
We transfer a preparation-depth lower bound $D$ for the maximally mixed code state $P/\operatorname{Tr}P$ to a lower bound $D-cR_N$ for the low-temperature Gibbs state of $H$. This gives a diverging depth obstruction when $D-cR_N\to\infty$.

\end{enumerate}
\end{minipage}}\endgroup\par
\smallskip
 A pleasant implication of this result is that one may leave information in a low energy (mixed) state of $H$, let it evolve for a long time under the dynamics of $H$, return and recover the protected information without doing any intermediate decoding.  Therefore, the name of ``passive memory" commonly ascribed to codes with thermal topological order is sensible, including when the system is subjected to \emph{closed, unitary dynamics} without getting to re-thermalize with a heat bath.

One important conjecture which we did not resolve in the present paper is to establish that the thermal topological order lies in the same phase of matter as the unperturbed code.  A practical definition for this would be the existence of a local channel that converts the Gibbs state of the perturbed code to the unperturbed code, and vice versa\graphedit{~\cite{SangZouHsieh2024}}.   We do expect that this is the case, and it would be interesting to settle this question elsewhere.

Lastly, it may be interesting to revisit questions about the stability of gauge theory using the ideas developed in this work.  Recent literature\graphedit{~\cite{PoulinMelkoHastings2019,StahlEtAl2026,Thorngren2026GaugeAveraging}} has considered the thermal stability of classical gauge theories to symmetry-breaking perturbations.  It would be fascinating to generalize beyond qubit stabilizer codes and understand whether models approaching U(1) lattice gauge theories may represent stable phases of matter, which relates to longstanding conjectures about the robustness of the emergent photon in the Coulomb phase\graphedit{~\cite{HastingsWen2005,HermeleFisherBalents2004}}; in condensed matter physics, these issues arise in the study of spin ice\graphedit{~\cite{HermeleFisherBalents2004,GingrasMcClarty2014}}.  The formalism which we develop rigorously for simpler stabilizer codes in this paper may suggest the right way to define notions of emergent higher-form symmetries in more general gauge theories, as well as prove their stability to generic (weak) perturbations.

\subsection{Building a cluster expansion for stabilizer codes}
In this subsection, we summarize the main technical innovation of this
work: a generalization of the standard cluster expansion methods for
classical many-body lattice models (with quantum perturbations) to
commuting, but intrinsically quantum, models.


Rigorous low-temperature analysis of quantum lattice systems goes
back to Ginibre's work on phase transitions in quantum spin systems
and lattice gases~\cite{Ginibre1969}, and Robinson's treatment of the
strongly anisotropic Heisenberg model~\cite{Robinson1969}.
Thomas and Yin subsequently developed low-temperature expansions
for Gibbs states of quantum Ising models
\cite{ThomasYin1983,ThomasYin1984}, while Kennedy constructed a
convergent expansion for the easy-axis quantum Heisenberg
ferromagnet~\cite{Kennedy1985}.
\graphedit{For quantum perturbations of
classical systems, spacetime contour expansions establish stability
of low-temperature phase diagrams under suitable Peierls and
ground-state assumptions~\cite{BorgsKoteckyUeltschi1996,DattaFernandezFrohlich1996}.
Extensions treat the lifting of infinite classical ground-state
degeneracy~\cite{DattaFernandezFrohlichReyBellet1996}, effective
interactions generated by quantum fluctuations~\cite{KoteckyUeltschi1999},
and intermediate-temperature phases described by restricted
ensembles~\cite{FrohlichReyBelletUeltschi2001}.
More recently, the contour representation has been used for efficient
low-temperature partition-function algorithms~\cite{HelmuthMann2023}. In all the works above, the aim is to obtain stability of the phase with respect to weak perturbation, via a convergent expansion.  That is also the aim in the present paper. 
}

{Our construction follows the spacetime expansion approach,
but takes a commuting stabilizer Hamiltonian $H_0$ as its reference system,
which need not be diagonalizable in a local product basis.} It is of the general form
\[
 H_0=\frac12\sum_x(1-C_x),
 \qquad [C_x,C_y]=0.
\]
where the operators $C_x$ are mutually commuting Pauli checks. \textcolor{black}{The number of checks is $N$, and this is proportional to the number of qubits $n$.} A check is
excited when its eigenvalue is $-1$. \textcolor{black}{The set of excited checks is called the \emph{syndrome}.} We now sketch the graphical
expansion for the partition function of the perturbed Hamiltonian $H=H_0-V$.
\subsubsection{The polymer representation}\label{subsubsec:intro-polymer-representation}
\begin{figure}[htbp]
 \centering
 \includegraphics[width=.78\linewidth]{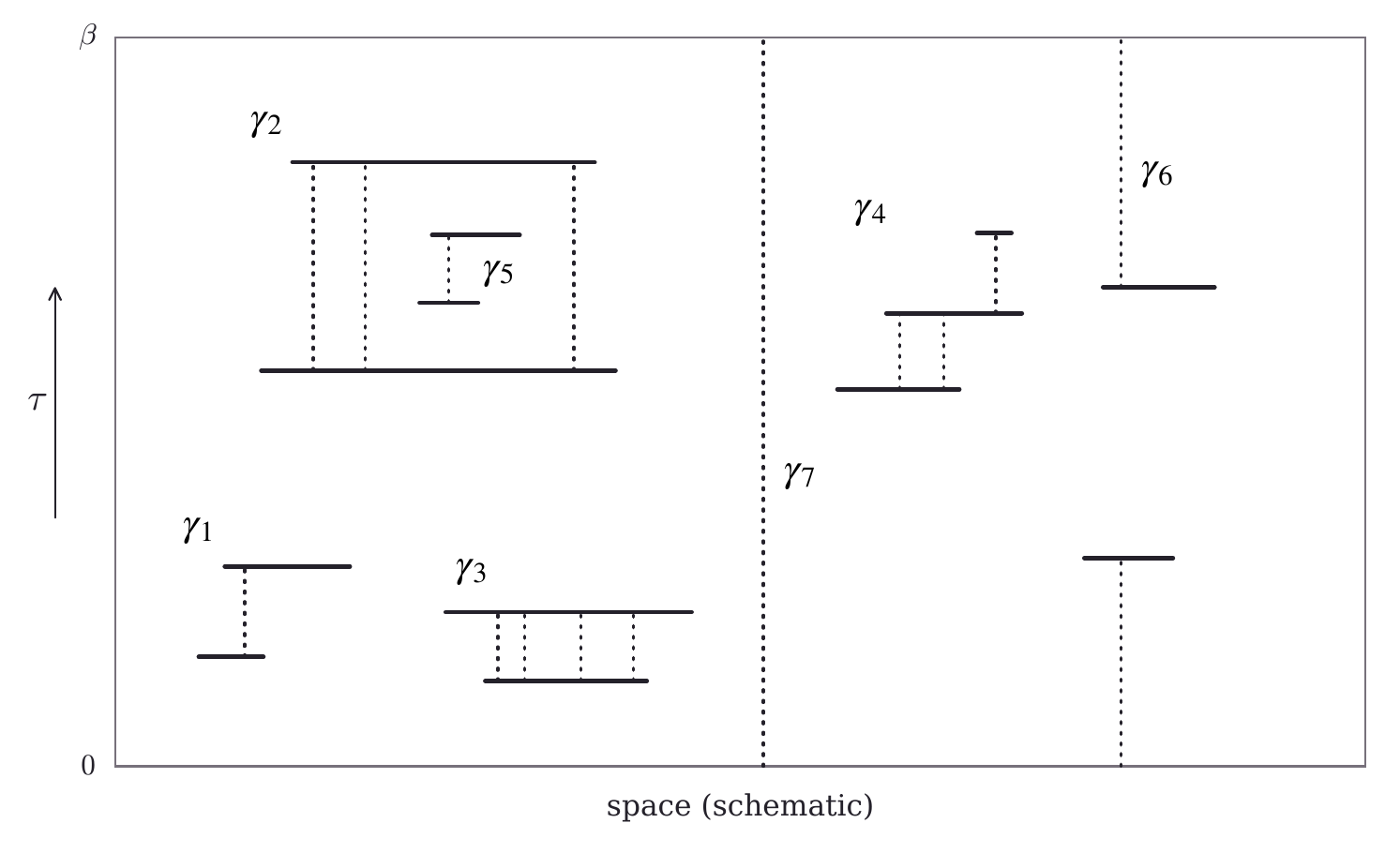}
 \caption{Graphical representation of the polymer model. Imaginary time runs from $0$ to $\beta$. Each dotted vertical
 segment marks the time during which a check is excited. {\color{black} In other words, at each time $\tau$, the checks through which a dotted line passes form the \emph{syndrome} $S$ at that time.} A solid
 horizontal bar represents a Pauli string from the perturbation $V$ acting at the
 indicated time. The seven connected spacetime components are the polymers
 $\gamma_1,\ldots,\gamma_7$.}
 \label{fig:spacetime-polymers}
\end{figure}

Let $P$ be the ground-state projector of $H_0$. Starting from a Dyson expansion, we write the normalized
partition function as a \emph{polymer model}
\begin{equation}\label{eq:intro-partition-expansion}
 \frac{Z_{{\color{black}\beta}}}{\operatorname{Tr}P}
 =\sum_{k=0}^{\infty}\frac{1}{k!}
 \int\limits_{\substack{\graphedit{(\gamma_1,\ldots,\gamma_k)}\\\graphedit{\text{compatible}}}}d\gamma_1\cdots d\gamma_k\,
 Z_{{\color{black}\beta}}(\gamma_1,\ldots,\gamma_k),\qquad Z_{{\color{black}\beta}}=\operatorname{Tr}e^{-\beta H},
\end{equation}
where the polymers $\gamma_1,\ldots,\gamma_k$ are the connected components of a space-time history, as
illustrated in Figure~\ref{fig:spacetime-polymers}. 

\graphedit{For simplicity, consider first a \emph{bulk polymer} $\gamma$, one that does not
meet the temporal boundary. In Figure~\ref{fig:spacetime-polymers}, all
polymers except $\gamma_6$ and $\gamma_7$ are bulk polymers. The
contribution of a single polymer $\gamma$ to \eqref{eq:intro-partition-expansion} is}
\[
 Z_{{\color{black}\beta}}(\gamma)=w(\gamma)\langle Q_\gamma\rangle_P,\qquad
 w(\gamma)=e^{-\ell_{\mathrm{vert}}(\gamma)}v(Q_m)\cdots v(Q_1),
 \qquad \langle A\rangle_P=\frac{\operatorname{Tr}(PAP)}{\operatorname{Tr}P},
\]
\graphedit{where}
\begin{enumerate}[itemsep=1pt,topsep=3pt]
\item \graphedit{Each horizontal bar in Figure~\ref{fig:spacetime-polymers} represents a Pauli string $Q$, and the perturbation $V$ is written as a sum of such strings, $V=\sum_Q v(Q)Q$.}
\item \graphedit{$Q_\gamma=Q_m\cdots Q_1$ is the product of these strings,
with $Q_1$ corresponding to the smallest time $\tau$ and $Q_m$ to the largest time $\tau$.}
\item \graphedit{$\ell_{\mathrm{vert}}(\gamma)$ is the total length of
the dotted segments in $\gamma$.}
\end{enumerate}

\graphedit{For several polymers, their contribution involves the normalized
trace of the time-ordered product $\mathcal T(\ldots)$ of all their Pauli strings,}
\[
 Z_{{\color{black}\beta}}(\gamma_1,\ldots,\gamma_k)=\left(\prod_i w(\gamma_i)\right)
 \langle\mathcal T(Q_{\gamma_1},\ldots,Q_{\gamma_k})\rangle_P.
\]
\graphedit{We would like this contribution to factorize,}
\begin{equation}\label{eq: factorization}
Z_{{\color{black}\beta}}(\gamma_1,\ldots,\gamma_k)=\prod_i Z_{{\color{black}\beta}}(\gamma_i),
\end{equation}
because that leads to good control on the free energy $F_{\textcolor{black}{\beta}}=-\log Z_{{\color{black}\beta}}$. This factorization would follow from factorization of 
\graphedit{ $\langle\mathcal T(\ldots)\rangle_P.$  
Since all the $Q$'s are Pauli strings, any two of them either
commute or anticommute. For two polymers we therefore get
\[
 \mathcal T(Q_{\gamma_1},Q_{\gamma_2})
 =L(\gamma_1,\gamma_2)\,Q_{\gamma_2}Q_{\gamma_1},
 \qquad L(\gamma_1,\gamma_2)\in\{+1,-1\},
\]
where we call $L(\gamma_1,\gamma_2)$ the \emph{linking sign}.}
\graphedit{If both Pauli strings $Q_{\gamma_1}$ and $Q_{\gamma_2}$ act as scalars on the}
code space, in the sense that
\begin{equation}\label{eq: trivial action on codespace}
 P Q_\gamma P=\langle Q_\gamma\rangle_P P,
\end{equation}
then
\[
Z_{{\color{black}\beta}}(\gamma_1,\gamma_2)=L(\gamma_1,\gamma_2)Z_{{\color{black}\beta}}(\gamma_1)Z_{{\color{black}\beta}}(\gamma_2).
\]
so that factorization requires $L=1$. \textcolor{black}{For a sufficiently small\footnote{Quantifying this smallness is done by the parameter $R_N$, introduced already above. In particular, since we require that $R_N<d$ where $d$ is the code distance, the scalar action of small polymers follows.} bulk polymer $\gamma$, the \emph{local topological order} assumption
(Assumption~\ref{ass:logarithmic-structure}(ii)) gives precisely this scalar
action \ref{eq: trivial action on codespace}. }

\begin{figure}[!t]
    \centering
    \includegraphics[width=\textwidth]{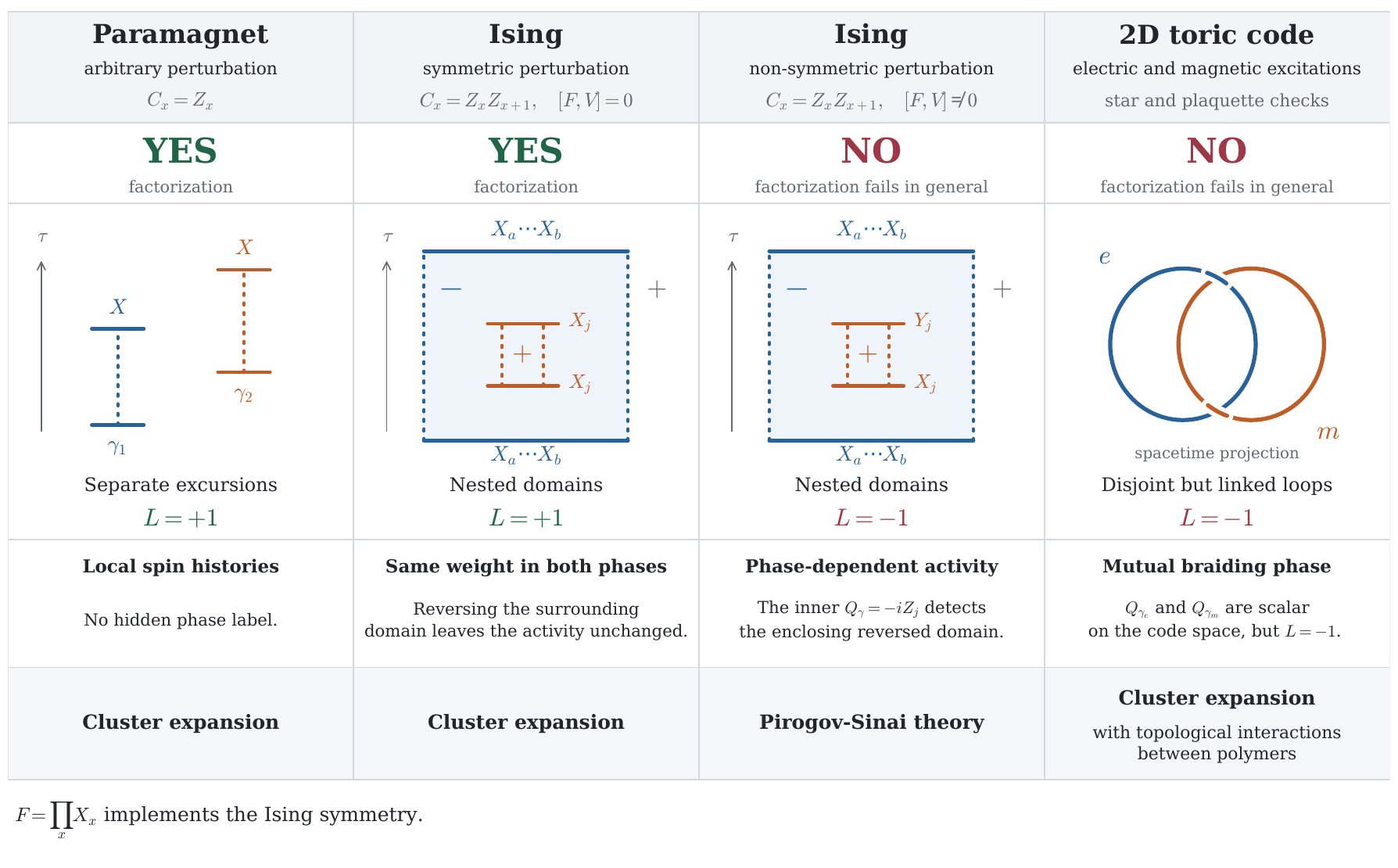}
    \caption{When do disjoint polymers factorize? In the Ising panels, $+$
 and $-$ label the local spin phase. Reversing the surrounding domain
 leaves the inner polymer's weight unchanged for a symmetric perturbation,
 but can change its sign when the perturbation breaks the symmetry. The distinction between the two Ising columns is familiar
from quantum Pirogov--Sinai theory\graphedit{~\cite{DattaFernandezFrohlich1996}}. In
 the toric-code panel the two curves are electric and magnetic histories.
 They are disjoint in spacetime, yet their linking gives $L=-1$.}
    \label{fig:polymer-factorization}
\end{figure}

\graphedit{To get a feeling for the linking signs $L$, let us consider a few examples, see Figure~\ref{fig:polymer-factorization}.}

\subsubsection{Cluster expansion for interacting polymers}
\graphedit{As is clear from Figure~\ref{fig:polymer-factorization}, we cannot
expect $L=+1$ for every pair of polymers in our models. The topological obstruction to $L=+1$ from the 2d toric code, occurs just as well in the 4d toric code, and in most of the codes that we treat. 
To incorporate
these linking signs, we define a \emph{pair factor} by
\[
 1+\eta(\gamma,\gamma')=
 \begin{cases}
 L(\gamma,\gamma'), & \text{if the polymers are compatible},\\
 0, & \text{otherwise}.
 \end{cases}
\]
For bulk polymers satisfying \eqref{eq: trivial action on codespace}, we can then rewrite
\begin{equation}\label{eq:intro-polymer-pair-product}
 Z_{{\color{black}\beta}}(\gamma_1,\ldots,\gamma_k)
 =\prod_{i=1}^{k} Z_{{\color{black}\beta}}(\gamma_i)
  \prod_{1\leq i<j\leq k}\bigl[1+\eta(\gamma_i,\gamma_j)\bigr].
\end{equation}}
This expression is  now  in the correct form to set up a cluster expansion, but of course, some conditions need to be satisfied. In particular, we will verify the Koteck\'y--Preiss
criterion~\cite{KoteckyPreiss1986,Ueltschi2004}:
\par\smallskip
\noindent\begingroup%
\setlength{\fboxsep}{8pt}%
\setlength{\fboxrule}{.5pt}%
\fcolorbox{black!55}{black!3}{%
\begin{minipage}{\dimexpr\linewidth-2\fboxsep-2\fboxrule\relax}
If  $|1+\eta|\leq1$ and there is a
nonnegative function $a$  on polymers such that
\begin{equation}\label{eq: kpintro}
 \int d\gamma'\,|Z_{{\color{black}\beta}}(\gamma')|\,|\eta(\gamma,\gamma')|\,e^{a(\gamma')}
 \leq a(\gamma)\qquad\text{for every }\gamma,
\end{equation}
then a convenient cluster expansion for $\log Z_{{\color{black}\beta}}$ exists.
\end{minipage}}\endgroup\par

This formulation has its roots in the Mayer
expansion~\cite{Mayer1937} and the Penrose tree-graph identity~\cite{Penrose1967}. The reference we use is  Theorem~1 of
Ueltschi~\cite{Ueltschi2004}.

The last panel of Figure~\ref{fig:polymer-factorization} shows why this pair function $\eta$ cannot derive from a physical short-range interaction.   Two linked polymers $\gamma,\gamma'$, thus such that $\gamma'$ contributes to the integral  in \eqref{eq: kpintro}, can be separated by a distance
of the order of the lengths of the loops, hence an arbitrarily long distance.

 Nevertheless, the bound \eqref{eq: kpintro} is true for toric codes, including in $2d$. The reason, taking the situation panel 4 of Figure \ref{fig:polymer-factorization} as an example, is that $|Z_{{\color{black}\beta}}(\gamma')|$ decays exponentially in the length of the associated loop, whereas the other loop, associated to $\gamma$, can pierce the filled interior of the loop of $\gamma'$ in a number of sites that is quadratic in its length.

\textcolor{black}{For a general code, the analogue of filling the interior of the loop is to write the
Pauli string $Q_\gamma$ of a small bulk polymer as a product of nearby checks, up
to phase. Assumption~\ref{ass:logarithmic-structure}(ii) controls how far
these checks can lie from the polymer. This is what allows us to count
polymers with a negative linking sign.}

Therefore, as the cluster expansion is applicable, one could use the above expansion as an alternative approach to prove ground state stability (including topological order) of the ground state sector. 
A related construction, but grouping topologically
    inseparable polymers, was outlined for nonabelian lattice gauge
    models in Appendix~B of \cite{Borgs1988}.

\subsubsection{Incorporating the temporal boundary}
\begin{figure}[H]
 \caption{Boundary excitations in the toric code. The \emph{syndrome} at
 a given time is the set $S$ of excited checks. Both panels show one
 defect species and a history with the same syndrome throughout
 $[0,\beta]$. Each dotted line follows one excited check through
 imaginary time. Fix the marked check $x$ and count the possible
 configurations containing it. To connect this to polymers and the Koteck\'y--Preiss
criterion, it is important to note that only a single polymer $\gamma'$ is drawn in both panels. Indeed, even though the two dotted lines in the first panels are disconnected, we cannot view them as separate polymers since they cannot exist by themselves. The polymer $\gamma$ is not shown on the figure, but we imagine it to be fixed around the fixed check $x$.}
 \label{fig:boundary-polymers}
 \medskip
 \textbf{Two dimensions}\par
 \begin{minipage}[c]{.50\linewidth}
 \includegraphics[page=1,width=\linewidth]{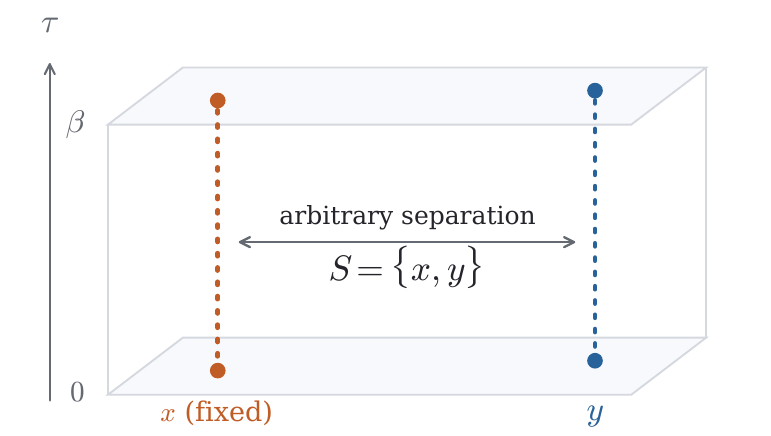}
 \end{minipage}\hfill
 \begin{minipage}[c]{.46\linewidth}\small
 A pair of point defects costs two units of energy, however far apart
 the defects lie. With $x$ fixed, its partner $y$ can lie anywhere.
 There are of order $N$ choices, each with weight $e^{-2\beta}$.
 The resulting contribution grows with system size at fixed $\beta$.
 \end{minipage}
 \par\medskip
 \textbf{Four dimensions}\par
 \begin{minipage}[c]{.50\linewidth}
 \includegraphics[page=2,width=\linewidth]{boundary_polymer_comparison.pdf}
 \end{minipage}\hfill
 \begin{minipage}[c]{.46\linewidth}\small
 The excited checks form loops. The blue outline shows the same loop
 at times $0$ and $\beta$. A connected loop of $m$ checks containing
 $x$ has weight $e^{-\beta m}$, and there are at most $C^m$ such
 loops, with $C$ independent of system size.
 \end{minipage}
\end{figure}

So far we have considered bulk polymers. However, at any nonzero temperature we must
also sum over the excited checks present at the temporal boundary,  which manisfest themselves in polymers touching the temporal boundary. Already in the absence of any perturbation,  the counting of these polymers
 differs between the two- and four-dimensional toric codes, as we illustrate in
Figure~\ref{fig:boundary-polymers}.

In two dimensions the energy of the pair gives no control over the
choice of its partner. In four dimensions the total weight at fixed
$x$ and $m$ is bounded by $(C e^{-\beta})^m$. For sufficiently
large $\beta$ this is summable in $m$, uniformly in the system size.

{\color{black}To avoid the situation occurring in the two-dimensional toric code,} we demand that every connected component of an admissible syndrome with at most $R_N$ {\color{black}(introduced in Section~\ref{subsec:intro-motivation})}
checks is itself admissible (Assumption~\ref{ass:logarithmic-structure}(i)), thus ruling out the syndrome with 2 disconnected checks in the upper panel 1 of Figure \ref{fig:boundary-polymers}.

\subsubsection{Polymers with a nontrivial action on the codespace $\mathrm{Ran}P$}
There remains the issue of polymers for which $Q_\gamma$
acts nontrivially on $P$, in the sense that \eqref{eq: trivial action on codespace} does not hold.
In code language, this means that $Q_\gamma$ is a \emph{logical}.  As already indicated, such polymers are not included in the analysis above because, if both $Q_\gamma, Q_{\gamma'}$ are logicals, then $L(\gamma,\gamma')=+1$ does not imply the factorization \eqref{eq: factorization}.
For this reason, we have not found any meaningful way to include such logical $Q_\gamma$ in the cluster expansion. Instead, we treat them separately, as we will explain now.  In essence, the possibility of doing this hinges on the fact that such polymers are necessarily "large", concretely: larger than the scale $R_N$, and they have a small weight $|Z_{{\color{black}\beta}}(\Psi)|$, namely 
$$|Z_{{\color{black}\beta}}(\Psi)| \leq \tau^{cR_N}, \qquad \text{where} \quad \tau={\color{black}\max\{\varepsilon,e^{-\beta}\}} $$  and ${\color{black}\varepsilon}$ is the strength of the perturbation.
We have used the notation $\Psi$ for large polymers and we keep $\gamma$ for small polymers.

We fix a family $\underline\Psi=(\Psi_1,\ldots,\Psi_m)$
of large polymers and first sum over the small polymers.
The background $\underline\Psi$ modifies the contribution of each small
polymer $\graphedit{\gamma}$ to
\[
 Z_{{\color{black}\beta,}\underline\Psi}(\graphedit{\gamma})
 := Z_{{\color{black}\beta}}(\graphedit{\gamma})\prod_{a=1}^m \bigl[1+\eta(\graphedit{\gamma},\Psi_a)\bigr].
\]
but it does not modify the interactions \eqref{eq:intro-polymer-pair-product} between small polymers.
Thus, writing $\underline{\graphedit{\gamma}}=(\graphedit{\gamma}_1,\ldots,\graphedit{\gamma}_k)$, we have
\[
 Z_{{\color{black}\beta}}(\underline\Psi,\underline{\graphedit{\gamma}})
 = Z_{{\color{black}\beta}}(\underline\Psi)
   \prod_{i=1}^k Z_{{\color{black}\beta,}\underline\Psi}(\graphedit{\gamma}_i)
   \prod_{i<j}\bigl[1+\eta(\graphedit{\gamma}_i,\graphedit{\gamma}_j)\bigr].
\]
Integrating over the small polymers while keeping $\underline{\Psi}$ fixed, gives
\[
 {\color{black}Z_{\beta,\rm sm}(\underline\Psi)=}\graphedit{e^{{\color{black}-F_{\beta,\rm sm}(\underline\Psi)}}}
 \equiv \sum_{k=0}^{\infty}\frac{1}{k!}\int\limits_{\substack{\graphedit{(\gamma_1,\ldots,\gamma_k)}\\\graphedit{\text{small and compatible}}}}
   \prod_{i=1}^k \bigl[d\graphedit{\gamma}_i\,Z_{{\color{black}\beta,}\underline\Psi}(\graphedit{\gamma}_i)\bigr]
   \prod_{i<j}\bigl[1+\eta(\graphedit{\gamma}_i,\graphedit{\gamma}_j)\bigr].
\]
Since $|1+\eta|\leq 1$, the polymer representation on the right-hand side  satisfies the same
Koteck\'y--Preiss bound as in the absence of large polymers. Hence \graphedit{${\color{black}F_{\beta,\rm sm}(\underline\Psi)}$} {\color{black}admits a convergent expansion in clusters} of small polymers.  The full $Z_{{\color{black}\beta}}$ is then given by
\graphedit{\[
\begin{aligned}
 \frac{Z_{{\color{black}\beta}}}{\operatorname{Tr}P}
 &=\sum_{m=0}^{\infty}\frac{1}{m!}
   \int\limits_{\substack{(\Psi_1,\ldots,\Psi_m)\\\text{large and compatible}}}
   d\Psi_1\cdots d\Psi_m\,Z_{{\color{black}\beta}}(\underline\Psi)\,e^{{\color{black}-F_{\beta,\rm sm}(\underline\Psi)}}   
\end{aligned}
\]}
Because the weight of a large polymer is very small, we can approximate the sum on the right-hand side by its $m=0$ term, obtaining 


\[
 \frac{Z_\beta}{\operatorname{Tr}P}
 = e^{{\color{black}-F_{\beta,\rm sm}(\emptyset)}}
   \Bigl[1+O\!\left(N(1+\beta)\tau^{cR_N}\right)\Bigr],
 \qquad \tau=\max\{\varepsilon,e^{-\beta}\}.
\]
provided that 
\begin{equation}\label{eq: weird bound}
 N(1+\beta)\tau^{cR_N} \ll 1,    
\end{equation}
{\color{black}where} the entropy factor $N(1+\beta)$ {\color{black}bounds} the spacetime volume. It originates from integration over the positions of large polymers.

\noindent\begin{minipage}[c]{.51\linewidth}
\setlength{\parskip}{5pt}
\graphedit{\textcolor{black}{The free energy $F_{\beta,\rm sm}(\emptyset)$ can be seen as the free energy of a low-density gas, without any large polymers disturbing it.} The error term collects all configurations containing at least one
large polymer, such as the one in Figure~\ref{fig:winding-polymer}.}

\end{minipage}\hfill
\begin{minipage}[c]{.46\linewidth}
\centering
\begin{tikzpicture}[x=.64cm,y=.67cm,font=\scriptsize,draw=black!85]
  \draw[black!55,line width=.35pt] (0,0) rectangle (10,4);
  \node[left] at (0,0) {$0$};
  \node[left] at (0,4) {$\beta$};
  \draw[->,thin] (-.52,1.35) -- (-.52,2.65) node[midway,left] {$\tau$};
  \node[below] at (5,0) {space (schematic)};
  \foreach \a/\b/\h in {0/1.35/1.95,1.35/2.5/2.60,2.5/2.12/1.48,
    2.12/3.95/1.07,3.95/5.05/2.18,5.05/4.68/2.88,4.68/6.4/3.10,
    6.4/7.42/1.57,7.42/8.52/2.30,8.52/9.18/1.22,9.18/10/1.95}
    \draw[line width=1.1pt] (\a,\h)--(\b,\h);
  \foreach \x/\a/\b in {1.35/1.95/2.60,2.5/2.60/1.48,2.12/1.48/1.07,
    3.95/1.07/2.18,5.05/2.18/2.88,4.68/2.88/3.10,6.4/3.10/1.57,
    7.42/1.57/2.30,8.52/2.30/1.22,9.18/1.22/1.95}
    \draw[densely dotted,line width=.85pt] (\x,\a)--(\x,\b);
  \node[above] at (5.65,3.10) {$\Psi$};
  \foreach \x/\y/\w/\h in {.36/.37/.43/.32,1.40/.70/.27/.26,
    2.94/.34/.49/.36,4.53/.54/.35/.46,5.55/1.31/.36/.32,
    6.90/.45/.49/.31,8.23/.43/.29/.24,9.34/.61/.31/.37,
    .46/2.93/.54/.32,1.92/3.44/.36/.21,2.94/2.04/.49/.31,
    3.61/3.17/.37/.36,6.86/3.37/.42/.27,7.64/2.72/.32/.35,
    8.82/3.28/.49/.31,9.34/2.48/.30/.24}
  {
    \draw[line width=.68pt] (\x-.065,\y)--(\x+\w+.025,\y)
      (\x-.025,\y+\h)--(\x+\w+.065,\y+\h);
    \draw[densely dotted,line width=.43pt] (\x,\y)--(\x,\y+\h)
      (\x+\w,\y)--(\x+\w,\y+\h);
  }
\end{tikzpicture}

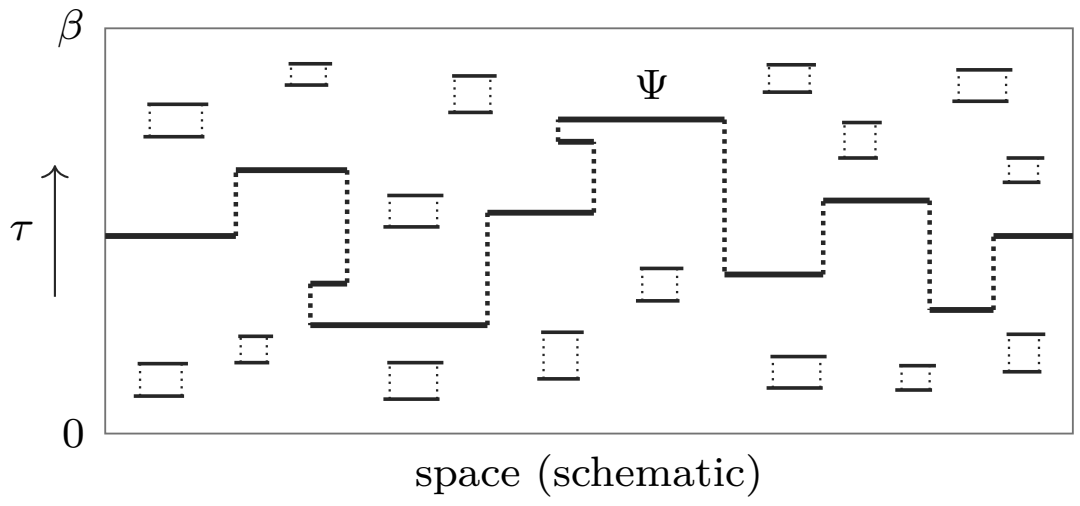
\captionof{figure}{\small \graphedit{The large polymer $\Psi$ winds once around the periodic
spatial direction. For a fixed $\Psi$, the gas of small polymers can still
be summed by a convergent cluster expansion.}}
\label{fig:winding-polymer}
\end{minipage}

\subsubsection{Expectation values  of observables}
Although we have focused, up to now, on the partition function $Z_{{\color{black}\beta}}$, the same expansion yields convergent expansions for expectation values of  observables. In particular, provided that \eqref{eq: weird bound} holds, we get, for a local observable $O$, 
\begin{equation}\label{eq: closeness}
   | \Tr(\rho_\beta O)-  \Tr(\rho^{(0)}_\beta O) | \leq C(O) \varepsilon.
\end{equation}
where $\rho^{(0)}_\beta$ is the Gibbs state of the unperturbed code. {\color{black}This is the content of Proposition~\ref{prop:local-observables}(i).}

We illustrate this in Figure~\ref{fig:local-observable-polymers}.

\noindent\begin{minipage}{\linewidth}

\par\medskip
\centering
\begin{tikzpicture}[x=.79cm,y=.79cm,font=\scriptsize]
        \def\smallpoly#1/#2/#3/#4;{%
          \draw[line width=.64pt] (#1-.05,#2)--(#1+#3+.03,#2)
            (#1-.02,#2+#4)--(#1+#3+.055,#2+#4);
          \draw[densely dotted,line width=.42pt] (#1,#2)--(#1,#2+#4)
            (#1+#3,#2)--(#1+#3,#2+#4);}
  \foreach \panel/\offset/\letter in {1/0/a,2/6.55/b,3/13.10/c}{
    \begin{scope}[shift={(\offset,0)}]
      \draw[black!55,line width=.35pt] (0,0) rectangle (6,4);
      \node[anchor=south west,inner sep=0pt] at (0,4.12) {(\letter)};
      \ifnum\panel=1
        \node[left] at (0,4) {$\beta$};
        \node[left] at (0,0) {$0$};
        \foreach \a/\b/\h in {0/1.26/1.13,1.26/1.94/1.76,1.94/1.73/2.39,
          1.73/2.70/2.83,2.70/3.51/3.24,3.51/4.00/3.69,
          4.00/4.57/.39,4.57/5.15/.76,5.15/6/1.13}
          \draw[line width=1.05pt] (\a,\h)--(\b,\h);
        \foreach \x/\a/\b in {1.26/1.13/1.76,1.94/1.76/2.39,
          1.73/2.39/2.83,2.70/2.83/3.24,3.51/3.24/3.69,4.00/3.69/4,
          4.00/0/.39,4.57/.39/.76,5.15/.76/1.13}
          \draw[densely dotted,line width=.82pt] (\x,\a)--(\x,\b);
      \fi
      \foreach \x in {.69,5.50}
        \draw[black!75,densely dotted,line width=.49pt] (\x,0)--(\x,4);
      \ifnum\panel<3
        \foreach \p in {.16/2.58/.29/.24,.96/.39/.47/.23,1.10/3.30/.40/.36,
           2.26/.84/.32/.35,2.76/1.32/.40/.21,3.57/2.36/.48/.27,
           4.47/3.20/.41/.28,4.74/1.82/.34/.22,5.03/2.64/.28/.29}
          {\expandafter\smallpoly\p;}
        \ifnum\panel=1
          \foreach \p in {1.49/1.07/.28/.23,2.14/3.15/.32/.24,4.69/.17/.33/.23}
            {\expandafter\smallpoly\p;}
        \else
          \foreach \p in {1.39/1.39/.38/.26,2.04/2.74/.41/.23,4.47/.48/.34/.27}
            {\expandafter\smallpoly\p;}
        \fi
      \fi
      \filldraw[fill=white,draw=black,line width=.75pt]
        (3,2.38)--(3.42,2)--(3,1.62)--(2.58,2)--cycle;
      \node[inner sep=0pt] at (3,2) {$O$};
    \end{scope}
  }
\end{tikzpicture}
\par\smallskip
\begin{minipage}[t]{.309\linewidth}\small\raggedright
\textcolor{black}{Contribution to $\Tr(\rho_\beta O)$ containing a large polymer $\Psi$.}
\end{minipage}\hfill
\begin{minipage}[t]{.309\linewidth}\small\raggedright
\textcolor{black}{Contribution to $\Tr(\rho_\beta O)$ containing only small polymers.}
\end{minipage}\hfill
\begin{minipage}[t]{.309\linewidth}\small\raggedright
\textcolor{black}{Contribution containing no bulk polymers. Hence, this is also a contribution to $\Tr(\rho^{(0)}_\beta O)$.}
\end{minipage}
\captionof{figure}{\small\graphedit{A local observable $O$ at time $\beta/2$ (diamond).}}
\label{fig:local-observable-polymers}
\end{minipage}

Panel $(c)$ of Figure~\ref{fig:local-observable-polymers} shows a contribution to the expansion for $\Tr(\rho^{(0)}_\beta O)$, i.e.\ no perturbation or, equivalently, no horizontal bars in the polymer representation. Panel $(b)$ shows a contribution to the expansion for $\Tr(\rho_\beta O)$ where there are only small polymers, i.e.\ $\underline{\Psi}=\emptyset$.  The corresponding expectation values are close to each other, as in \eqref{eq: closeness}: the difference originates only from {\color{black}occurrences in which} a polymer touches the spacetime location of the observable (the diamond in the middle). The convergent expansion for $F_{\textcolor{black}{\beta,\rm sm}}(\emptyset)$ is a standard tool to obtain this closeness.
Panel $(a)$ of Figure~\ref{fig:local-observable-polymers} shows a contribution with a large polymer $\Psi$. Discarding such contributions leads to the condition that \eqref{eq: weird bound} holds. As the figure shows, the condition \eqref{eq: weird bound} is not really necessary. It suffices that large polymers stay far away from the diamond so that they do not disturb the polymer gas around the diamond. This observation should allow to drop the condition \eqref{eq: weird bound} for most of our results, but we have not pursued this extension here. 
Similar considerations give exponential decay of correlations{\color{black}, see Proposition~\ref{prop:local-observables}(ii)}.

\subsubsection{Probability of large syndrome compoments}

In fact, our most important technical result, Theorem~\ref{thm:large-component-bound},  is about a non-local observable, namely the occurence of syndromes with large connected components. 
Provided \eqref{eq: weird bound} holds, we have
\begin{equation}\label{eq: pr bound}
  \langle I-P_r\rangle_\beta
  \leq {CN}\,\tau^{c(r+1)},\qquad r=0,1,2,\ldots .
\end{equation}
 where $\langle I-P_r\rangle_\beta$ is the probability that a measured syndrome has a connected component larger than $r$, with $r\leq R_N$. 
This is derived in a rather direct way from the spacetime polymer representation. Polymers contributing to $\langle I-P_r\rangle_\beta$ must have a spatial extent of at least $r$ at some fixed time $\tau$, for example, at $\tau=\beta/2$, just as in Figure \ref{fig:local-observable-polymers}.  
 We can mark this polymer and sum over all the others as before.

\textcolor{black}{
The estimate \eqref{eq: pr bound} is the crucial ingredient for our main results, discussed in Section~\ref{subsec:intro-motivation}. It allows us to approximate the dressed logical operators $\overline L$ by operators supported near the corresponding bare logicals. These local approximations enter the proof of Theorem~\ref{thm:emergent-symmetry}. For Theorem~\ref{thm:thermal-preparation-stability}, the point is that syndromes whose connected components have size at most $r$ can be corrected in depth $O(r+1)$. A shallow preparation of the Gibbs state would therefore also give a shallow preparation of the maximally mixed code state.}

\subsection[Outline of the paper]{\textcolor{black}{Outline of the paper}}
{\color{black}
The formal development is self-contained and can be read independently of Section~\ref{sec:intro}.
Section~\ref{sec:unperturbed-model} defines the unperturbed stabilizer Hamiltonian and states the coding-theoretic assumptions.
Section~\ref{sec:model-results} introduces the perturbation and states our results.
Section~\ref{sec:examples} gives examples, including products of graphs and the four-dimensional toric code.
Section~\ref{sec:proof-preliminaries} formulates Assumption~\ref{ass:logarithmic-structure} in the language of quantum many-body systems. Under Assumption~\ref{ass:uniform-geometry}, we show that the coding-theoretic Assumption~\ref{ass:coding-structure} implies Assumption~\ref{ass:logarithmic-structure} at the same scale $R_N$, so the proofs can use the weaker hypothesis directly.

\textcolor{black}{Section~\ref{sec:polymer-representation} derives the polymer representation of the partition function.} \textcolor{black}{Section~\ref{sec:small-polymer-kp} verifies the Koteck\'y--Preiss criterion for the small polymers in a fixed background. Section~\ref{sec:proof-large-component-bound} bounds the contribution of large polymers and uses the expansion to estimate the probability of large syndrome components and to control local observables.}
Section~\ref{sec:proofs-dressed-logicals} uses the syndrome bound to prove approximate conservation of the dressed logicals.
Section~\ref{sec:proof-preparation-complexity} uses it to transfer a preparation-depth lower bound from the code state to the Gibbs state.}

\emph{Note Added.}--- \graphedit{Chao Yin, Yaodong Li, Vedika Khemani, and Tibor Rakovszky independently developed a similar spacetime cluster expansion for stabilizer codes \cite{YinLiKhemaniRakovszky2026}.}  As this work was being finalized, a separate related paper appeared on the stability of the 4d toric code \cite{liu2026robustquantummemorythermal}.  One of us has also developed a different method to establish the protection of logical information in certain quantum LDPC codes without soundness \cite{lucas26}.

\section{The unperturbed model}\label{sec:unperturbed-model}

\subsection{Pauli stabilizer codes}
\subsubsection{Algebraic formulation}
Consider a family of finite systems with qubit set $\Xsp$, check-label set
$\Xch$, and Hilbert space
\begin{equation}
 \mathcal H=\bigotimes_{u\in\Xsp}\mathbb C^2,
 \qquad n=|\Xsp|,\qquad N=|\Xch|.
\end{equation}
A Pauli string is a tensor product of single-qubit Pauli matrices and
identities, possibly multiplied by a unit phase. Its support is the set of
qubits on which it acts nontrivially. For each $x\in\Xch$, let $C_x$ be a
Hermitian Pauli string such that
\begin{equation} \label{eq:checks_commute}
[C_x,C_y]=0\quad\text{for all }x,y\in\Xch.
\end{equation}
We assume that the common $+1$ eigenspace is nonzero and has dimension $2^k$; note that $k$ is always an integer for Pauli stabilizer codes, which  counts the number of logical qubits in the codespace.  Its projector is
\begin{equation}
 P=\prod_{x\in\Xch}\frac{1+C_x}{2}\ne0.
\end{equation}
The subspace $P\mathcal H$ is the code space, and
$\Stab=\langle C_x:x\in\Xch\rangle$ is the stabilizer group\graphedit{~\cite{Gottesman1997,CalderbankEtAl1998}}. 

 Redundant checks are allowed; namely, some $C_x$ may be products of other generators.   In fact, the existence of redundant checks will be extremely important in this paper.  Given a set of redundant checks $C_1C_2\cdots C_p = I$, we may elect to define $\lbrace 1,\ldots, p\rbrace$ (the set of syndrome labels whose product is trivial) as a metacheck\graphedit{~\cite{Campbell2019}}.   In what follows, we label $\mathsf{M}$ as a set of metachecks, which need not be complete.

From a physics perspective, it is natural to associate a frustration-free commuting Hamiltonian to every Pauli stabilizer code.  The unperturbed Hamiltonian is taken to be
\begin{equation}\label{eq:H0}
 \boxed{H_0=\frac12\sum_{x\in\Xch}(1-C_x).}
\end{equation}
Thus each violated check contributes one unit of energy.  

For a Pauli string $Q$, define its syndrome change by
\begin{equation}\label{eq:syndrome-change}
 S(Q)=\{x\in\Xch:C_xQ=-QC_x\}.
\end{equation}
Since every pair of Pauli strings commutes or anticommutes,
\begin{equation}
 S(QQ')=S(Q)\triangle S(Q'),
\end{equation}
where $\triangle$ denotes symmetric difference.

Subsets $S\subset\Xch$ are called \emph{syndromes}. For any syndrome $S$, let
\begin{equation}
 P_S=\prod_{x\notin S}\frac{1+C_x}{2}
     \prod_{x\in S}\frac{1-C_x}{2}.
\end{equation}
A syndrome $S$ is admissible if $P_S\ne0$; write
$\Scal$ for the set of admissible syndromes. Stabilizer relations may render some $S$ nonadmissible, {e.g.\ for $C_1=Z_1Z_2$, $C_2=Z_2Z_3$, $C_3=Z_1Z_3$, a syndrome violating exactly one check is nonadmissible, since $C_1C_2C_3=I$.} The admissible syndromes form a group under symmetric
difference, and
\begin{equation}\label{eq:syndrome-energy}
 P_\varnothing=P,\qquad
 \sum_{S\in\Scal}P_S=1,\qquad H_0P_S=|S|P_S.
\end{equation}
In particular, $S(K)=\varnothing$ means that the Pauli $K$ preserves every
syndrome sector, including the code space.
{If, in addition, $K$ is not proportional to a stabilizer,
we call $K$ a nontrivial logical Pauli. The code distance $d$ is the
minimum Pauli weight of such an operator.}

\subsubsection{Homological formulation}
For many purposes, it is conceptually cleaner to formulate the construction above using chain complexes over $\mathbb{F}_2$ instead of subgroups of the Pauli group.   We now review this perspective as well.  Consider the group homomorphism $\varphi : \mathcal{P}_n \rightarrow \mathbb{F}_2^{2n}$ defined via the following action on the generators of $\mathcal{P}_n$:  $\varphi(\omega I)=0$ for any phase $\omega$,  $\varphi(X_i) = e_i$, and $\varphi(Z_i)=e_{n+i}$.  Define the symplectic form as a block matrix \[
    J := \left(\begin{array}{cc} 0 &\ I \\ I &\ 0 \end{array}\right).
\]
In what follows, we regard vectors in $\mathbb{F}_2^{2n}$ as column vectors.

Now, define a parity-check matrix $\mathsf{H}$ as follows:  for every $x \in X_{\mathrm{chk}}$, add a row to $\mathsf{H}$ corresponding to $\varphi(C_x)$.  The commutation in \eqref{eq:checks_commute} is equiavlent to 
\[
\mathsf{H}J\mathsf{H}^{\mathsf{T}} = 0.
\]
Similarly, we may collect each of the $N_{\mathsf{M}}$ metachecks into a matrix $M\in \mathbb{F}_2^{N_{\mathsf{M}}\times N}$ obeying \[
M \mathsf{H} = 0.
\]
It is then instructive to define the following chain complex:
\begin{equation}
\mathbb{F}_2^{{N_{\mathsf M}}}
\xrightarrow{\,M^{\mathsf T}\,}
\mathbb{F}_2^N
\xrightarrow{\,\mathsf{H}^{\mathsf T}\,}
\mathbb{F}_2^{2n}
\xrightarrow{\,\mathsf{H}J\,}
\mathbb{F}_2^N
\xrightarrow{\,M\,}
\mathbb{F}_2^{{N_{\mathsf M}}}.
\label{eq:stabilizer-chain-complex}
\end{equation}
For CSS codes\graphedit{~\cite{CalderbankShor1996,Steane1996}} where all $C_x$ are products of only Pauli $X$ or Pauli $Z$ matrices, one can instead write $M_X^{\mathsf{T}}$, $H_X^{\mathsf{T}}$, $H_Z$ and $M_Z$ as the four boundary maps from left to right.  We can keep the discussion general in this paper without loss of generality.   

The key reason to introduce \eqref{eq:stabilizer-chain-complex} is that it will make certain definitions we find useful below extremely transparent.
We write $|\cdot|$ for Hamming weight on check vectors
(the number of entries equal to $1$) and for Pauli weight on Pauli
vectors, i.e.\  for $x\in\mathbb F_2^{2n}$,
\[
 |x|:=\bigl|\{1\leq i\leq n:(x_i,x_{n+i})\neq(0,0)\}\bigr|.
\]
In this notation, the code distance is
\[
 d:=\min_{x\in\ker(\mathsf HJ)\setminus\operatorname{im}(\mathsf H^{\mathsf T})}|x|.
\]
Similarly, we may define a metacheck distance as the size of the smallest trivial syndrome redundancy that cannot be caused by a physical error: \[
d_{\mathsf{M}} := \min_{x\in \ker (M)\setminus \mathrm{im}(\mathsf{H})}|x|.
\]
{In both definitions, $\min\varnothing:=\infty$.}
Strictly speaking, an error $e$ causes a syndrome $\mathsf{H}Je$, but $J$ is invertible so $\mathrm{im}(\mathsf{H}) = \mathrm{im}(\mathsf{H}J)$.

\subsection{Syndromes and assumptions on the model}
\label{sec:model-assumptions}

\subsubsection{Admissible and indecomposable syndromes}
\label{subsec:syndrome-classes}

Let $\mathsf M$ be the chosen family of metachecks introduced above.
Define $G$ to be the simple undirected graph with vertex set
$\Xsp\sqcup\Xch$ and precisely the following edges:
\begin{enumerate}[label=\textup{(\roman*)}]
\item A qubit $u\in\Xsp$ and a check $x\in\Xch$ are adjacent
if and only if $u\in\supp C_x$.
\item Distinct qubits $u,v\in\Xsp$ are adjacent if and only if
there exists a check $x$ with $u,v\in\supp C_x$.
\item Distinct checks $x,y\in\Xch$ are adjacent if and only if
$\supp C_x\cap\supp C_y\ne\varnothing$, or there exists
$M\in\mathsf M$ with $x,y\in M$.
\end{enumerate}
Metachecks specify edges between checks; they are not additional
vertices of $G$. We assume that $G$ is connected.

Write $G_{\mathrm{spin}}:=G[\Xsp]$ and
$G_{\mathrm{chk}}:=G[\Xch]$ for the induced graphs on the two
vertex classes. Connectedness of a qubit subset refers to its
induced subgraph in $G_{\mathrm{spin}}$; connectedness and
nonadjacency of syndromes refer to $G_{\mathrm{chk}}$.
For $S\subset\Xch$, let $\operatorname{Comp}(S)$ be the connected
components of $G_{\mathrm{chk}}[S]$. Two subsets of checks are
nonadjacent if no edge of $G_{\mathrm{chk}}$ joins them.

Unless another graph is explicitly specified, distances, balls,
and diameters refer to the full graph $G$. Thus $d_G(z,z')$ is
the length of a shortest path in $G$ connecting $z$ and $z'$, and, for $t\geq0$,
\[
 B_G(z,t):=\{y\in\Xsp\sqcup\Xch:d_G(z,y)\leq t\},
 \qquad B_G(A,t):=\bigcup_{z\in A}B_G(z,t).
\]
Here $A$ is any subset of the vertex set. On check vertices, the distances in $G$ and $G_{\mathrm{chk}}$ coincide.

Recall that $P_S$ is the joint check-eigenspace projector with
violated checks precisely in $S$. The set of admissible syndromes is
\[
    \mathcal S
    :=
    \bigl\{
        S \subset X_{\mathrm{chk}} : P_S \neq 0
    \bigr\}.
\]
It contains $\varnothing$ and is closed under symmetric difference.

A nonempty admissible syndrome $S$ is \emph{indecomposable}
if there do not exist nonempty admissible syndromes $S_1,S_2$
such that
\[
    S = S_1 \sqcup S_2
\]
and $S_1,S_2$ are nonadjacent. Define
\begin{align*}
    \mathcal S_{\mathrm{in}}
    &:=
    \bigl\{
        S \in \mathcal S \setminus \{\varnothing\}
        : S \text{ is indecomposable}
    \bigr\},\\
    \mathcal S_{\mathrm{con}}
    &:=
    \bigl\{
        S \in \mathcal S_{\mathrm{in}}
        : G_{\mathrm{chk}}[S] \text{ is connected}
    \bigr\},\\
    \mathcal S_{\mathrm{dis}}
    &:=
    \mathcal S_{\mathrm{in}}
    \setminus \mathcal S_{\mathrm{con}}.
\end{align*}

Every nonempty connected admissible syndrome is indecomposable.
A connected component of an admissible syndrome, however, need
not itself be admissible.

Every admissible syndrome admits a decomposition into pairwise
disjoint, nonadjacent indecomposable admissible syndromes.
Indeed, repeatedly split any decomposable \graphedit{syndrome}; the procedure
terminates because the syndrome is finite.
We do not assume that this decomposition is unique.

\subsubsection{Geometry and bounded incidence}
\label{subsec:uniform-geometry}
\begin{figure}[t]
    \centering
    \includegraphics[width=0.5\linewidth]{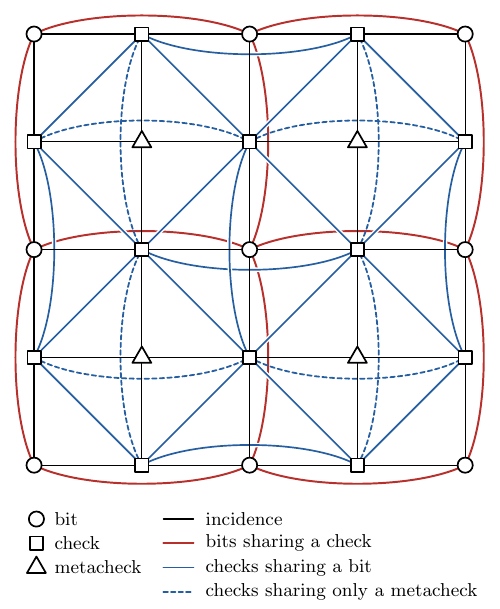}
    \caption{{The graph $G$ associated to} the 2d Ising model on a $3\times 3$ square lattice: spins are on vertices of a 2d square lattice; checks are on edges; metachecks are on plaquettes.  Edges added to $G_{\mathrm{spin}}$ are red; edges added to $G_{\mathrm{chk}}$ are blue.}
    \label{fig:tanner}
\end{figure}

To illustrate the definitions above more clearly, let us consider the 2d Ising model as a code with stabilizers $Z_iZ_j$ for any vertices $i,j$ adjacent on a 2d square lattice.   {The product of the four checks on the edges surrounding a plaquette is the identity, giving a metacheck.
The structure of the graph $G$ in this example is  illustrated in Figure~\ref{fig:tanner}.}

We will now state some assumptions. 
All structural constants below are independent of the system size parameters $n,N$.

\begin{assumptionframe}
\begin{assumption}[LDPC code]
\label{ass:uniform-geometry}
Every check has nonempty support, and every qubit
belongs to the support of at least one check.
Furthermore, there is a uniform integer $\Delta\geq3$ such that
\begin{equation}
    \sup_{x \in X_{\mathrm{chk}}}
        |\operatorname{supp} C_x|
    \leq \Delta,
    \qquad
    \sup_{u \in X_{\mathrm{spin}}}
        \bigl|
            \{x \in X_{\mathrm{chk}}
              : u \in \operatorname{supp} C_x\}
        \bigr|
    \leq \Delta.
    \label{eq:uniform-incidence}
\end{equation}

The resulting stabilizer code is known as a quantum low-density
parity-check (LDPC) code. 
Taking the degree upper bound $\Delta\geq3$
is harmless, even when the actual maximum degree is smaller.
An immediate consequence of the above assumption is that
$$\Delta^{-1}n\leq N\leq\Delta n,$$
so both $n$ and $N$ can be thought of as  the "system size".
 Let $\mathsf{M}$ be the chosen set of metachecks for the code.  (We will prove that this needs to be non-empty for a future assumption to be valid.)  We demand that: \[
\sup_{M\in \mathsf{M}} |M| \le \Delta_{\mathsf{M}} , \qquad {\sup_{x \in X_{\mathrm{chk}}}| \lbrace M\in \mathsf{M} : x\in M \rbrace |} \le \Delta_{\mathsf{M}}.
\]
{Here $\Delta_{\mathsf M}$ is a uniform constant.}
That is, each metacheck is also a collection of {at most $\Delta_{\mathsf{M}}$ checks}, and each check can only be contained in at most $\Delta_{\mathsf{M}}$ metachecks.
\end{assumption}
\end{assumptionframe}

\subsubsection{{Coding-theoretic assumptions}}

Another definition that we will find useful below is that of soundness\graphedit{~\cite{Campbell2019}}.  We say that a code with parity-check matrix ${\mathsf H}$ has $(d_s,f)$-soundness if every {admissible} syndrome $s\in {\operatorname{im}(\mathsf H)}$ with $|s| \le d_s$ can be written as $s = \mathsf{H}Je$ for an error $e$ with Pauli weight ${|e|} \le f(|s|)$.   In this paper, we will be most interested in quadratic soundness:  $f(x) = Ax^2$.   {We say that the code has $(d_s,f)$-check soundness\graphedit{~\cite{YinLucas2025}} if,
for every $x\in\operatorname{im}(\mathsf H^{\mathsf T})$ with
$|x|\leq d_s$,
\[
 \min_{\substack{a\in\mathbb F_2^N\\
                 \mathsf H^{\mathsf T}a=x}}
 |a|\leq f(|x|).
\]}

\begin{assumptionframe}
\begin{assumption}[{Coding-theoretic  structure}]
\label{ass:coding-structure}
There are uniform constants {$A_{\log},A_{\mathrm{err}},A_{\mathrm{chk}}>0$} and
$R_{\mathrm{mic}}\geq1$, and an $N$-dependent scale $R_N$ such that
\begin{equation}
    R_N
    \geq
    \max\bigl\{
        R_{\mathrm{mic}},
        A_{\log}\log(N+2)
    \bigr\},
    \label{eq:common-logarithmic-scale}
\end{equation}
and the following identities hold:
\begin{enumerate}
\item The distances $d_{\mathsf M}>R_N$ and $d\geq R_N$.
\item  The check matrix ${\mathsf H}$ is {$(R_N,f_{\mathrm{err}})$-sound with $f_{\mathrm{err}}(x)\leq A_{\mathrm{err}}x^2$.}
\item {The code has
$(R_N,f_{\mathrm{chk}})$-check soundness, with
$f_{\mathrm{chk}}(m)\leq A_{\mathrm{chk}}m^2$.}
\item No nontrivial logical Pauli is supported in a ball $B_G$ of radius $R_N$. 
\end{enumerate}
\end{assumption}
\end{assumptionframe}
Before proceeding, we make a few remarks on these assumptions.

\begin{remark}[The code-distance condition is redundant]
The bound $d\geq R_N$ follows already from the exclusion of
nontrivial logical Paulis in balls of radius $R_N$.
Indeed, let $Q$ have empty syndrome and weight less than $R_N$,
and decompose its support into connected components in
$G_{\mathrm{spin}}$.
No check meets two distinct components, so the restriction of
$Q$ to each component separately has empty syndrome; moreover,
each component lies in a $G$-ball of radius less than $R_N$.
Each restriction is therefore a stabilizer up to phase, and
so is $Q$, proving the claim.
\end{remark}

\begin{remark}[Independent checks]
Our assumptions exclude codes
with $k>0$ whose chosen checks are independent, i.e.\ there are no metachecks.
Indeed, independence makes every singleton syndrome admissible,
and soundness provides, for each check $x$, a Pauli $E_x$ with
$S(E_x)=\{x\}$ and $|\operatorname{supp}E_x|\leq A_{\mathrm{err}}$.
For any single-qubit Pauli $Q$, the operator
\[
 Q\prod_{x\in S(Q)}E_x
\]
has empty syndrome and weight at most
$1+\Delta A_{\mathrm{err}}<d$ for sufficiently large $N$,
and hence is a stabilizer up to phase.
Thus the entire $2n$-dimensional Pauli space modulo phase is
spanned by the $N$ checks and the $N$ operators $E_x$, giving
$2n\leq 2N=2(n-k)$ and therefore $k=0$.
This observation tells us that the results in this paper cannot be applied to any of the topological quantum spin glasses {\cite{Hong:2024vlr,PlackeRakovszkyBreuckmannKhemani2024}} which  have no redundant checks.   It would be interesting to extend the method to this setting in future work.

\end{remark}

\begin{remark}[Two- and four-dimensional toric codes]
\graphedit{In the language of Assumption~\ref{ass:coding-structure}(2),
the separated defects in Figure~\ref{fig:boundary-polymers} rule out a
uniform bound on $f_{\mathrm{err}}(2)$ in two dimensions. In four
dimensions, a loop syndrome of length $m\leq cL$ can be filled by a Pauli
error of weight $O(m^2)$, giving precisely quadratic error
soundness~\cite{Campbell2019,HiggottBreuckmann2023SingleShot}. See
Section~\ref{subsec:toric-codes} for the local structure of the
four-dimensional code.}
\end{remark}

\section{The model and results }\label{sec:model-results}

Let $\Qcal$ be the set of nonidentity Hermitian Pauli strings
{with the canonical phase convention
\[
 \Qcal:=\{I,X,Y,Z\}^{\otimes n}\setminus\{I^{\otimes n}\}.
\]}
We consider
\begin{equation}\label{eq:perturbed-H}
 H=H_0-V,
 \qquad
 V=\sum_{Q\in\Qcal}v(Q)Q,
 \qquad v(Q)\in\mathbb R.
\end{equation}

Note that, unlike in the previous sections, we do not impose any constraints on $Q\in\Qcal$ related to the syndrome $S(Q)$. 

For each $Q\in\Qcal$, define its {\color{black}\emph{connected carrier size}} by
\begin{equation}\label{eq:geometric-size}
 \ell(Q):=
 \min\bigl\{
 |A|:
 A\subset \Xsp\sqcup\Xch,\;
 G[A]\text{ is connected},\;
 \supp Q\subset A
 \bigr\}.
\end{equation}
The set $A$ may contain both qubits and checks, and $|A|$ counts all its
vertices. Thus $\ell(Q)$ measures the size of a connected region containing
the support, including the connections between disconnected pieces. 

We impose the pointwise decay assumption
\begin{assumptionframe}
\begin{assumption} \label{ass:perturbation}
\begin{equation}\label{eq:perturbation-decay}
 |v(Q)|\le \varepsilon^{\ell(Q)}
 \qquad(Q\in\Qcal),
\end{equation}
where $\varepsilon>0$ is sufficiently small, uniformly in the system size. 
\end{assumption}
\end{assumptionframe}

In the remainder of the paper, we assume Assumptions~\ref{ass:uniform-geometry},
\ref{ass:coding-structure} and \ref{ass:perturbation}, unless otherwise specified.

For $\beta>0$, define
\[
    Z_\beta:=\operatorname{Tr}_{\mathcal H}\e^{-\beta H},
    \qquad
    \rho_\beta:=Z_\beta^{-1}\e^{-\beta H},
    \qquad
    \tau:=\max\{\e^{-\beta},\varepsilon\}.
\]
We set $\langle O\rangle_\beta:=\operatorname{Tr}(\rho_\beta O)$.

Throughout the results below, we assume {$\varepsilon>0$ and}
\begingroup
\begin{equation}
    \tau\leq\tau_0,\qquad
    C_{\mathrm{bg}}N(1+\beta)\,
    \tau^{c_{\mathrm{bg}}R_N}\leq\frac14.
    \label{eq:preparation-background-condition}
\end{equation}
\endgroup
where $\tau=\max\{\e^{-\beta},\varepsilon\}$.
Here $0<\tau_0<1$ and $c_{\mathrm{bg}},C_{\mathrm{bg}}>0$
depend only on the uniform structural constants and are chosen once for
all the results below.  These choices are uniform in $N$ and in
every scale $R_N$ satisfying Assumption~\ref{ass:coding-structure}.
\graphedit{The temperature can be held fixed as $N$ grows. Indeed,
$R_N\geq A_{\log}\log(N+2)$, so choosing $\tau$ sufficiently small gives
$\tau^{c_{\mathrm{bg}}R_N}\leq (N+2)^{-2}$. The second inequality
in~\eqref{eq:preparation-background-condition} then has left-hand side
at most $C_{\mathrm{bg}}(1+\beta)/(N+2)$. Thus for any sufficiently
large fixed $\beta$ the condition holds for all sufficiently large $N$,
with the same threshold on $\varepsilon$.}

\subsection{Emergent higher-form symmetry}

\begingroup

We now describe an emergent symmetry~\cite{PaceWen2023}
through the dressed logical algebra~\cite{AlickiEtAl2010,BombinEtAl2013}.  Given that in the homological picture, the codes to which our theorem applies have both checks and metachecks, for CSS codes it may make sense to call each of these symmetries 2-form symmetries, based on the fact that each symmetry will be associted to the second homology/cohomology group of the CSS chain complex.  With that said, we stress that the results below are not restricted to codes which are geometrically local in four spatial dimensions.

Let $P\mathcal H\subset\mathcal H$ be the
code space, and consider the encoding isometry
\begin{equation}
    \mathcal E:P\mathcal H\longrightarrow\mathcal H,
\end{equation}
which acts by inclusion.
Let $\mathcal H_{\mathrm{syn}}:=\mathbb C^{\mathcal S}$, with
orthonormal basis $\{|S\rangle:S\in\mathcal S\}$, and define
\begin{equation}
    U:P\mathcal H\otimes\mathcal H_{\mathrm{syn}}
      \longrightarrow\mathcal H,
    \qquad
    U\bigl(|\phi\rangle\otimes|S\rangle\bigr)
    :=Q_S\mathcal E|\phi\rangle,
\end{equation}
where $(Q_S)_{S\in\mathcal S}$ is a family of Pauli strings chosen
such that $S(Q_S)=S$ and $Q_\emptyset=I$.
This construction works for any such choice. Later, we will fix
representatives with the locality properties needed for the theorem;
see \graphedit{Section~\ref{subsec:syndrome-decomposition}}.
The map $U$ is unitary: each $Q_S$ maps the code space unitarily
onto $P_S\mathcal H$, and these syndrome sectors form an orthogonal
decomposition of $\mathcal H$.

Let $L\in\mathcal B(\mathcal H)$ commute with all checks, or
equivalently be a linear combination of Pauli strings with empty
syndrome. We regard $L$ as a physical representative of its logical
action $\mathcal E^\dagger L\mathcal E$ on the code space.
We define the dressed logical $\overline L$ by
\begin{equation}\label{eq: definition dressed logical}
    U^\dagger\overline L U
    =\mathcal E^\dagger L\mathcal E\otimes I.
\end{equation}
Thus $\overline L$ depends only on the action of $L$ on the code
space. Equation~\eqref{eq: definition dressed logical} gives a
unital isomorphism of $C^*$ algebras
\[
    \mathcal E^\dagger L\mathcal E\longmapsto\overline L
\]
from $\mathcal B(P\mathcal H)$ onto the dressed logical algebra.
Hence the dressed logical algebra encodes the same information
as the logical algebra on the code space.

Physically, $\overline L$ tracks the logical information together
with the syndrome (``Pauli frame tracking'' in error correction):
in syndrome sector $S$, it reads the logical observable after
applying the correction $Q_S^\dagger$.
Equivalently, the dressed logical has the explicit expression\graphedit{~\cite{BombinEtAl2013,BrownEtAl2016}}
\begin{equation}\label{eq:define_dressed_logical}
    \overline L
    =\sum_{S\in\mathcal S}
       P_TQ_TLQ_S^\dagger P_S.
\end{equation}

Every dressed logical commutes with $H_0$. The theorem below shows
that, for a suitable choice of representatives, these operators
remain approximately conserved under the perturbed dynamics,
in the low-temperature Gibbs state.

\endgroup

\begin{theorem}[Emergent symmetry]\label{thm:emergent-symmetry}
{There exists a choice of syndrome representatives $(Q_S)_{S \in \mathcal S}$, and constants $C',c'>0$
depending only on the uniform structural constants, such that every
Hermitian dressed logical $\overline L$ satisfying $\overline L^2=I$
obeys
\begin{equation}
    \left|\operatorname{Tr}\!\left(
    \rho_\beta\overline L(t)\overline L\right)-1\right|
    \leq C'|t|N^{3/2}\tau^{c'R_N}
\end{equation}
for every $t\in\mathbb R$, where
$\overline L(t):=\e^{itH}\overline L\e^{-itH}$.}
\end{theorem}
Since $R_N$ is at least of order $\log N$, the factor multiplying $|t|$ on the right hand side \graphedit{decays with $N$} if $\tau$ is sufficiently small. Therefore, the dressed logical operators are approximately invariant under the dynamics, and logical information is recoverable after unitary time evolution.
One of us has also demonstrated a similar result \cite{lucas26} for codes with linear confinement\graphedit{~\cite{Hong:2024vlr}}, but which do not need soundness, such as the hypergraph product of random classical LDPC codes\graphedit{~\cite{TillichZemor2014}}.
    
\begin{wrapfigure}{r}{.46\linewidth}
 \centering
 \includegraphics[width=\linewidth]{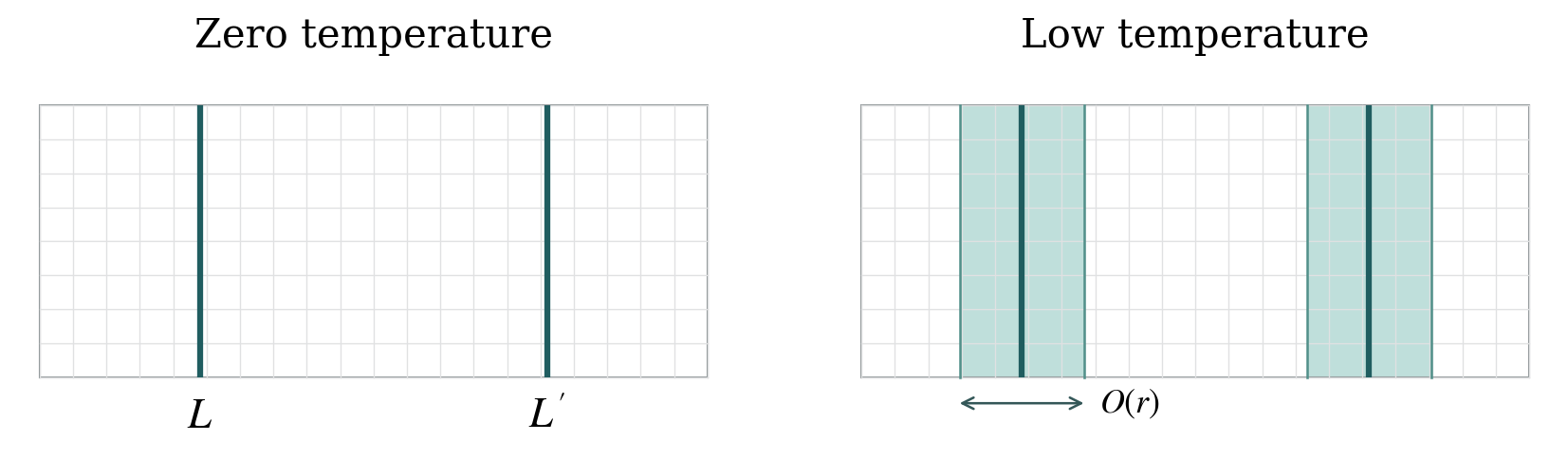}
 \caption{\small Two logical sheets in a schematic slice through the
 four-dimensional torus. The shaded bands are the neighborhoods used
 to correct the sheet measurements.}
 \label{fig:logical-supports}
\end{wrapfigure}
To see how dressed logicals can reveal quantum order at positive
temperature, consider two parallel, widely separated sheets in the
4D toric code (Figure~\ref{fig:logical-supports}). They support
representatives $L,L'$ of the same logical Pauli, so measuring either
sheet gives the same outcome in the code space. At positive temperature,
one can correct the sign of each measurement using the syndrome in a
neighborhood of its sheet. If every connected component of the syndrome
has size at most $r$, a neighborhood of width $O(r)$ suffices, and both
measurements read the same dressed logical $\overline L$. Thus the two
outcomes can disagree only if the syndrome contains a component larger
than $r$. Theorem~\ref{thm:large-component-bound} bounds the probability
of this event. In this sense, the same logical information can still be
read in two distant regions. We next turn to what survives at positive
temperature of the obstruction to preparing the code state by a shallow
circuit.


\begingroup

\subsection{Lower bounds on preparation complexity}
\label{subsec:thermal-preparation-stability}

Write $\rho_{\mathrm g}:=P/\operatorname{Tr}P$ for the maximally mixed
state on the code space, and $\rho_\beta$ for the Gibbs state of $H$.
\graphedit{For preparation-depth bounds see~\cite{BravyiHastingsVerstraete2006,KoenigPastawski2014}.} Set
\[
 D_{\mathrm{tr}}(\rho,\sigma):=\tfrac12\|\rho-\sigma\|_1.
\]
\begingroup
Fix a gate range $a\geq1$, independently of system size. At each
vertex $v$ of $G$, attach an arbitrary finite-dimensional auxiliary
register $\mathcal A_v$. The local register $\mathcal K_v$ consists
of $\mathbb C^2\otimes\mathcal A_v$ at a spin vertex and
$\mathcal A_v$ at a check vertex. A preparation circuit starts from
an arbitrary product state $\bigotimes_v\omega_v$ on these registers.
Each layer is a tensor product of completely positive
trace-preserving maps acting on pairwise disjoint vertex sets
$B$, each satisfying $\diam_G B\leq a$, and the identity on the
remaining registers. \graphedit{Finally we trace out the auxiliaries; cf.~\cite{Hastings2011Thermal,SangZouHsieh2024}.} Thus a depth-$m$
output has the form
\[
 \operatorname{Tr}_{\mathrm{aux}}
 \left[\Phi_m\circ\cdots\circ\Phi_1
 \left(\bigotimes_v\omega_v\right)\right].
\]

For $D\geq0$, let $\mathfrak C_a(D)$ be the trace-norm closure of
the convex hull of all such outputs with $m\leq\lfloor D\rfloor$,
allowing all choices of auxiliary registers and product inputs. The convex hull permits shared classical randomness at no depth cost.
\endgroup

\graphedit{Write $D_{\mathrm{tr}}(\rho,\mathcal C)
:=\inf_{\sigma\in\mathcal C}D_{\mathrm{tr}}(\rho,\sigma)$.}

\begin{theorem}[Transfer of a code-state preparation-depth obstruction]
\label{thm:thermal-preparation-stability}
\graphedit{Fix $c>0$. Under the standing assumptions~\eqref{eq:preparation-background-condition},
for sufficiently small $\tau$ and sufficiently large $N$,
\begin{equation}
 D_{\mathrm{tr}}\bigl(\rho_\beta,\mathfrak C_a(D-cR_N)\bigr)
 \geq D_{\mathrm{tr}}\bigl(\rho_{\mathrm g},\mathfrak C_a(D)\bigr)
       -\frac{C}{N},\qquad D\geq cR_N.
 \label{eq:thermal-preparation-transfer}
\end{equation}
The constant $C$ and the thresholds depend only on $c$, the gate range
$a$, and the uniform structural constants.}
\end{theorem}

\graphedit{To express stability under a weak perturbation at the same
temperature, one may replace $\rho_{\mathrm g}$ in
\eqref{eq:thermal-preparation-transfer} by the unperturbed Gibbs state
$\rho_\beta^{(0)}:=\e^{-\beta H_0}/\Tr(\e^{-\beta H_0})$. The same
inequality holds. Indeed, the two reference states are easily converted
into one another in our preparation model. Applied at $V=0$, the recovery
in the proof of Theorem~\ref{thm:thermal-preparation-stability} takes
$\rho_\beta^{(0)}$ to $\rho_{\mathrm g}$ in depth $O(\log N)$ with
trace-distance error $O(1/N)$, by Theorem~\ref{thm:large-component-bound}.
Conversely, starting from $\rho_{\mathrm g}$, one samples an admissible
syndrome $S$ with probability proportional to $\e^{-\beta|S|}$ using
shared randomness. Applying a Pauli with syndrome $S$ takes one layer
of on-site gates and gives $\rho_\beta^{(0)}$ exactly after averaging.}

\graphedit{Our assumptions alone give no preparation-depth obstruction for
$\rho_{\mathrm g}$. For example, the checks $Z_i$ and $Z_iZ_{i+1}$ on a
chain, with the latter redundant, have a product ground state. Whether
the presence of a logical qubit suffices for a lower bound strong enough
to survive the depth loss $cR_N$ in~\eqref{eq:thermal-preparation-transfer} is a separate question.}

\graphedit{For the periodic toric codes of Section~\ref{subsec:toric-codes},
including the four-dimensional toric code, we establish a ground-state
preparation-depth lower bound linear in the side length $L$ at fixed gate
range. Since $R_N$ is proportional to $L$, choosing $c$ small enough in
Theorem~\ref{thm:thermal-preparation-stability} gives a linear lower bound
also for $\rho_\beta$. For the more general chain complexes and graph
products, Sections~\ref{sec:Chain} and~\ref{subsec:graph-products}
establish criteria for the local-structure assumptions.}

\endgroup

\subsection{Large connected components of the syndrome}
\label{sec:large-syndrome-components}

\graphedit{The next theorem bounds the probability that a syndrome sampled
from the Gibbs state contains a large connected component. It is a crucial
ingredient in the proofs of Theorems~\ref{thm:emergent-symmetry}
and~\ref{thm:thermal-preparation-stability}, and its proof occupies the
bulk of the paper.}

For an integer $r\geq0$, let
\[
    P_r:=
    \sum_{\substack{
        S\in\Scal\\
        |C|\leq r\ \text{for every }C\in\operatorname{Comp}(S)
    }}
    P_S.
\]
Thus $ \langle I-P_r\rangle_{\beta}$ is the probability that the measured syndrome
has a connected component containing more than $r$ checks.

\begin{theorem}[Large-component bound]
\label{thm:large-component-bound}

Under the standing assumptions~\eqref{eq:preparation-background-condition},
for every integer $r\geq0$,
\begin{equation}
 \langle I-P_r\rangle_\beta
 \leq \frac{CN}{r+1}\,\tau^{c(r+1)},
 \label{eq:large-component-bound}
\end{equation}
where $c,C>0$ depend only on the uniform structural constants.
\end{theorem}

\subsection{Local observables and decay of correlations}
\label{subsec:local-observable-results}

\graphedit{The following proposition gives a weak form of stability typical
of a convergent cluster expansion. A weak perturbation changes local
expectations only slightly, and connected correlations decay with distance
up to a finite-size correction. The proofs of our other results are
independent of this proposition.}

\begin{proposition}[Local expectations and correlations]
\label{prop:local-observables}
Under the standing assumptions~\eqref{eq:preparation-background-condition},
there are structural constants $c,C>0$ such that the following hold.
Let $O,O'$ have supports $A,B$, respectively, each contained in a ball
of radius $r\leq R_N$.
\begin{enumerate}[label=\textup{(\roman*)}]
\item If $CN(1+\beta)e^{-cR_N}\leq1$, then
\begin{equation}
 |\langle O\rangle_\beta-\langle O\rangle_{\beta,0}|
 \leq C_r\|O\|\varepsilon ,
 \label{eq:locobs-one}
\end{equation}
where $\langle\cdot\rangle_{\beta,0}$ denotes the Gibbs expectation for $H_0$.
\item For all parameters satisfying the standing assumptions,
\begin{equation}
 \big|\langle OO'\rangle_\beta-
        \langle O\rangle_\beta\langle O'\rangle_\beta\big|
 \leq C_r\|O\|\,\|O'\|
 \bigl(e^{-c d_G(A,B)}+N(1+\beta)e^{-cR_N}\bigr).
 \label{eq:locobs-two}
\end{equation}
\end{enumerate}
The constant $C_r$ depends only on $r$ and the structural constants.
\end{proposition}

The two parts are proved in Sections~\ref{subsec:locobs-one}
and~\ref{subsec:locobs-two}, respectively.

\section{Examples}
\label{sec:examples}

We describe several families satisfying our Assumptions~\ref{ass:uniform-geometry}
and~\ref{ass:logarithmic-structure}. We start with CSS codes defined using chain complexes $C_{\bullet }$, and give a condition for the chain complex to define a code that satisfies Assumptions~\ref{ass:uniform-geometry}
and~\ref{ass:logarithmic-structure}. This condition roughly translates to local vanishing of the (co)homology groups, up to size $R_N$.

We then move on to tensor products of graph chain complexes, following the homological product framework \cite{BravyiHastings2014Homological,ZengPryadko2019HigherDimensional}. We prove that the local (co)homology groups of these products vanish if every graph has non-trivial loops only of size $R_N$ or larger. We lastly specify these graphs to be $\mathbb Z/L\mathbb Z$, in which case the corresponding codes are the toric codes, in particular the 4D toric code. 

All constants are uniform in the system size, and the logarithmic lower bound on $R_N$ is understood for sufficiently large members of each family. 

\subsection{CSS codes from chain complexes}\label{sec:Chain}

We use the standard construction of CSS codes from based chain complexes;
see \cite[Sec.~II.A]{BravyiHastings2014Homological},
\cite[Sec.~II]{BreuckmannEberhardt2021Balanced}, and
\cite{ZengPryadko2019HigherDimensional}.
Its toric-code realization goes back to
\cite[Sec.~9.4]{Kitaev1997QuantumComputations}.
Let $C_\bullet=(C_j,\partial_j)$ be a finite chain complex over
$\mathbb F_2$, with fixed bases $X_j$. Write $C^j=C_j^*$,
$X^j=\{x^*:x\in X_j\}$, and
$\delta^j=\partial_{j+1}^*:C^j\to C^{j+1}$.

Fix $p\ge2$. The associated CSS code has
\[
  X_{\mathrm{spin}}=X_p,
  \qquad
  X_{\mathrm{chk}}=X^{p-1}\sqcup X_{p+1},
  \qquad
  n=|X_p|,
  \qquad
  N=|X_{p-1}|+|X_{p+1}|.
\]
To each basis vector $f\in X_p$ we associate the Pauli operator $Z_f$,
and to its dual basis vector $f^*\in X^p$ the Pauli operator $X_f$,
both acting on qubit $f$. We extend these assignments multiplicatively:
for $a\in C^p$ and $b=\sum_{f\in X_p}b_f f\in C_p$, define
\[
  X(a):=\prod_{f\in X_p}X_f^{a(f)},
  \qquad
  Z(b):=\prod_{f\in X_p}Z_f^{b_f}.
\]
The checks are
\[
  C_x:=X(\delta^{p-1}x)
  \quad (x\in X^{p-1}),
  \qquad
  C_y:=Z(\partial_{p+1}y)
  \quad (y\in X_{p+1}).
\]
These checks commute since $\partial_p\partial_{p+1}=0$.

We choose the metachecks induced by the adjacent differentials,
as in \cite[Sec.~VII]{HiggottBreuckmann2023SingleShot}:
\[
  m_u^X:=\operatorname{supp}(\delta^{p-2}u)
  \quad (u\in X^{p-2}),
  \qquad
  m_v^Z:=\operatorname{supp}(\partial_{p+2}v)
  \quad (v\in X_{p+2}),
\]
with supports taken in $X^{p-1}$ and $X_{p+1}$, respectively. We set
\[
  \mathsf M
  :=
  \{m_u^X:u\in X^{p-2}\}
  \cup
  \{m_v^Z:v\in X_{p+2}\}.
\]
The chain-complex identities give
$\prod_{x\in m}C_x=I$ for every $m\in\mathsf M$.

We identify a syndrome with a pair
$(s_X,s_Z)\in C_{p-1}\oplus C^{p+1}$, recording violations of
the $X$- and $Z$-checks, respectively. For a Pauli
$Q=\omega X(a)Z(b)$, with $\omega\in\{\pm1,\pm i\}$, we have
\begin{equation}
  s_X(Q)=\partial_p b,
  \qquad
  s_Z(Q)=\delta^p a.
  \label{eq:cellular-syndrome}
\end{equation}
The admissible syndrome space is therefore
$\operatorname{im}\partial_p\oplus\operatorname{im}\delta^p$,
whereas the chosen metacheck constraints are
\begin{equation}
  \partial_{p-1}s_X=0,
  \qquad
  \delta^{p+1}s_Z=0.
  \label{eq:cellular-metachecks}
\end{equation}
see for example \cite[Sec.~VII]{HiggottBreuckmann2023SingleShot}. Hence a syndrome satisfying every metacheck is admissible if and only if
both $[s_X]\in H_{p-1}(C_\bullet)$ and
$[s_Z]\in H^{p+1}(C^\bullet)$ vanish, where
\[
  H_{p-1}(C_\bullet)
  :=\frac{\ker\partial_{p-1}}{\operatorname{im}\partial_p},
  \qquad
  H^{p+1}(C^\bullet)
  :=\frac{\ker\delta^{p+1}}{\operatorname{im}\delta^p}.
\]

\begin{lemma}[Bounded incidence]
\label{lem:cellular-incidence}
Consider a family of the CSS codes above. Assume every check has
nonempty support and every qubit belongs to at least one check.
Suppose there is a uniform integer $\Delta_0\ge1$ such that each
row and each column of $\partial_j$, for $p-1\le j\le p+2$,
contains at most $\Delta_0$ nonzero entries.
Then Assumption~\ref{ass:uniform-geometry} holds with
\[
  \Delta=\max\{3,2\Delta_0\}.
\]
Moreover, every chosen metacheck contains at most $\Delta_0$
checks, and every check belongs to at most $\Delta_0$ chosen
metachecks. Thus one may take $\Delta_{\mathsf M}=\Delta_0$.
\end{lemma}

\begin{proof}
Each $X$-check acts on the qubits listed in a row of $\partial_p$,
and each $Z$-check on those listed in a column of $\partial_{p+1}$.
Thus every check acts on at most $\Delta_0$ qubits.

Conversely, the $X$-checks containing a fixed qubit are listed in
the corresponding column of $\partial_p$, and the $Z$-checks in
the corresponding row of $\partial_{p+1}$. A qubit therefore
belongs to at most $\Delta_0$ checks of each type, hence at most
$2\Delta_0$ checks in total. Together with the assumed nonempty
supports and absence of unchecked qubits, this proves Assumption~\ref{ass:uniform-geometry}.

The same counting applies to the metachecks: the $X$-metachecks
are rows of $\partial_{p-1}$ and the $Z$-metachecks are columns
of $\partial_{p+2}$. These bounds give at most $\Delta_0$ checks
per metacheck. The corresponding column and row bounds give at
most $\Delta_0$ metachecks per check.
\end{proof}

The following lemma gives sufficient conditions on $C_\bullet$
for Assumption~\ref{ass:logarithmic-structure} to hold. We consider subcomplexes
$U_\bullet\subseteq C_\bullet$ spanned by subsets of the chosen
bases $X_j$. To compare these subcomplexes with balls in $G$, define
\[
  U_G:=\bigsqcup_{j=p-1}^{p+1}(X_j\cap U_j)\subseteq V(G),
\]
using the identification of $X_{p-1}$ with $X^{p-1}$.

We define the \emph{boundary} of $U_\bullet$ relative to $C_\bullet$ by
\[
  \partial U_\bullet
  :=U_\bullet\cap\overline{C_\bullet\setminus U_\bullet}.
\]
Here $\overline{C_\bullet\setminus U_\bullet}$ is constructed
by starting with all chosen basis vectors outside $U_\bullet$
and repeatedly adjoining every basis vector appearing in the
boundary of an included vector. Its degree-$j$ space is the
linear span of the resulting degree-$j$ basis vectors.
Thus it is the smallest subcomplex spanned by chosen basis vectors
that contains all basis vectors outside $U_\bullet$.
We write $(\partial U_\bullet)_G$ for the vertex set associated
with this boundary subcomplex by the same rule as $U_G$.

Following the usual relative cochain construction
\cite[Sec.~3.1]{Hatcher2002}, define
\[
  C^j(U_\bullet,\partial U_\bullet)
  :=\operatorname{Hom}\bigl(U_j/(\partial U)_j,\mathbb F_2\bigr).
\]
The reason to look at $C^j(U_\bullet,\partial U_\bullet)$ instead of simply at $C^j(U_\bullet)$ is that cochains in $C^j(U_\bullet,\partial U_\bullet)$ vanish at the boundary, hence can be extended by zero to obtain a cochain of $C^j$, in a way that commutes with the coboundary operators. In more precise language, the embedding
\[
  C^\bullet(U_\bullet,\partial U_\bullet)\hookrightarrow C^\bullet
\]
is a cochain map.

\begin{lemma}[Local homology and cohomology]
\label{lem:local-homology}
Assume the hypotheses of Lemma~\ref{lem:cellular-incidence} and let
$R_N\ge\max\{R_{\mathrm{mic}},A_{\log}\log(N+2)\}$, with uniform
constants $R_{\mathrm{mic}}\ge1$ and $A_{\log}>0$.
Suppose that, for every $z\in V(G)$ and $0\le r\le R_N$, there is a based subcomplex $U_\bullet\subseteq C_\bullet$ for which
\begin{equation}
  B_G(z,r)\subseteq U_G\setminus(\partial U_\bullet)_G
  \subseteq U_G\subseteq B_G(z,\lambda r+r_0),
  \label{eq:cellular-neighborhoods}
\end{equation}
and that
\begin{equation}
  H_{p-1}(U_\bullet)=H_p(U_\bullet)=0,
  \qquad
  H^p(U_\bullet,\partial U_\bullet)
  =H^{p+1}(U_\bullet,\partial U_\bullet)=0,
  \label{eq:cellular-vanishing}
\end{equation}

for uniform constants $\lambda\ge1$ and $r_0\ge0$.
Then Assumption~\ref{ass:logarithmic-structure} holds at scale $R_N$.
\end{lemma}

\begin{proof}
We identify chains in $U_\bullet$ with their images in $C_\bullet$
and relative cochains with their extensions by zero. Both
identifications commute with the corresponding differentials.

\emph{Syndrome components and representatives.}
Let $T$ be a connected component of an admissible syndrome $S$,
with $|T|\le R_N$. Write $t_X\in C_{p-1}$ and $t_Z\in C^{p+1}$
for the indicator vectors of its $X$-check and $Z$-check parts,
respectively.

The checks in a metacheck are pairwise adjacent in $G$, so each
metacheck $m$ meets at most one connected component of $S$.
Consequently, $m\cap T$ is either empty or equal to $m\cap S$.
Since $S$ is admissible, both possibilities give an even
cardinality. By the definitions of the metachecks, we conclude by \eqref{eq:cellular-metachecks} that
\[
  \partial_{p-1}t_X=0,
  \qquad
  \delta^{p+1}t_Z=0.
\]
Choose $z\in T$. Connectedness gives $T\subseteq B_G(z,|T|)$.
The conditions of the lemma supply us now with a subcomplex $U_\bullet$, such that $t_X$ is a cycle in
$U_{p-1}$ and $t_Z$ is a cocycle in
$C^{p+1}(U_\bullet,\partial U_\bullet)$, since their supports lie
in $U_G\setminus(\partial U_\bullet)_G$.
The vanishing of $H_{p-1}(U_\bullet)$ and
$H^{p+1}(U_\bullet,\partial U_\bullet)$ gives
$
  b_T\in U_p,
  $ and $
  a_T\in C^p(U_\bullet,\partial U_\bullet)$
  such that
\[
  \partial_p b_T=t_X,
  \qquad
  \delta^p a_T=t_Z.
\]
By \eqref{eq:cellular-syndrome}, the operator $X(a_T)Z(b_T)$ has
syndrome $T$. Choose its phase to obtain a Hermitian Pauli $Q_T$.
The neighbourhood condition gives
\[
  \operatorname{supp}Q_T
  \subseteq B_G(z,\lambda|T|+r_0)\cap X_{\mathrm{spin}}
  \subseteq B_G(T,(\lambda+r_0)|T|)\cap X_{\mathrm{spin}}.
\]

In particular, $T$ is admissible. If $S$ were disconnected and
indecomposable, it would split into $T$ and $S\setminus T$, two
nonempty, nonadjacent admissible syndromes.
This proves the componentwise syndrome condition. Consequently,
every indecomposable admissible syndrome of size at most $R_N$
is connected, and the same construction supplies its localized
representative with $K_1=\lambda+r_0$.

\emph{Local stabilizer generation.}
Let $K=\omega X(a)Z(b)$ have zero syndrome and support in
$B_G(z,r)$, where $0\le r\le R_N$. For the corresponding subcomplex,
$b$ is a cycle in $U_p$ and $a$ is a cocycle in
$C^p(U_\bullet,\partial U_\bullet)$. The vanishing of the two
degree-$p$ groups gives
\[
  b=\partial_{p+1}c,
  \qquad
  a=\delta^{p-1}u,
  \qquad
  c\in U_{p+1},
  \quad
  u\in C^{p-1}(U_\bullet,\partial U_\bullet).
\]
Thus $K$ is, up to phase, the product of the checks indexed by
$D_K = \operatorname{supp}u\sqcup\operatorname{supp}c$. These labels lie
in $U_G$, so
\[
  K=\omega_K\prod_{x\in D_K}C_x,
  \qquad
  D_K\subseteq B_G(z,\lambda r+r_0)\cap X_{\mathrm{chk}}.
\]
Taking $r=R_N$ proves exact LTQO.

We now obtain the required localization when
$|\operatorname{supp}K|\le R_N$. Write
$K=\prod_i K_i$, where the supports of the $K_i$ are the connected
components of $\operatorname{supp}K$ in $G_{\mathrm{spin}}$.
Each check meets at most one of these components, because the
qubits in its support are pairwise adjacent. Since $K$ has zero
syndrome, so does each $K_i$.

Choose $z_i\in\operatorname{supp}K_i$. Connectedness gives
\[
  \operatorname{supp}K_i
  \subseteq B_G(z_i,|\operatorname{supp}K_i|),
  \qquad
  |\operatorname{supp}K_i|\le |\operatorname{supp}K|\le R_N.
\]
The preceding argument therefore gives
\[
  K_i=\omega_i\prod_{x\in D_i}C_x,
  \qquad
  D_i\subseteq
  B_G(z_i,\lambda|\operatorname{supp}K_i|+r_0)
  \cap X_{\mathrm{chk}}.
\]
Multiplying these expressions and cancelling repeated checks yields
$K=\omega_K\prod_{x\in D_K}C_x$ with 
\[
  D_K\subseteq\bigcup_i D_i
  \subseteq
  B_G(\operatorname{supp}K,\lambda |\operatorname{supp} K|+r_0)\cap X_{\mathrm{chk}}.
\]
For scalar $K$, take $D_K=\emptyset$.
This proves localized generation with $c_{\mathrm{LT}}=\lambda$
and $r_{\mathrm{col}}=r_0$.
\end{proof}
\subsection{Products of graphs}
\label{subsec:graph-products}

Fix integers $D,p$ with $2\le p\le D-2$. Let
$\Gamma_i=(V_i,E_i)$, for $1\le i\le D$, be finite connected simple graphs. Regard each graph as a
one-dimensional cell complex, with chain complex
\[
  K^{(i)}_\bullet:
  \qquad
  0\longrightarrow\mathbb F_2^{E_i}
  \xrightarrow{\partial^{(i)}}\mathbb F_2^{V_i}
  \longrightarrow0,
  \qquad
  \partial^{(i)}\{u,v\}=u+v.
\]
We take the tensor product complex
$C_\bullet:=K^{(1)}_\bullet\otimes\cdots\otimes K^{(D)}_\bullet$,
as in \cite[Sec.~II.B]{BravyiHastings2014Homological} and
\cite[Sec.~II.D]{BreuckmannEberhardt2021Balanced}. Explicitly,
\[
  C_j=
  \bigoplus_{\substack{\varepsilon\in\{0,1\}^D\\
                      \varepsilon_1+\cdots+\varepsilon_D=j}}
  K^{(1)}_{\varepsilon_1}\otimes\cdots\otimes K^{(D)}_{\varepsilon_D},
\]
and, on homogeneous tensors,
\[
  \partial(c_1\otimes\cdots\otimes c_D)
  =\sum_{i=1}^D
    c_1\otimes\cdots\otimes\partial^{(i)}c_i
    \otimes\cdots\otimes c_D.
\]

The terms in $\partial$ acting on different factors cancel in pairs when the
boundary is applied twice, so $\partial^2=0$. This is the cellular chain complex of the product cell complex $\Gamma_1\times\cdots\times\Gamma_D$; see
\cite[Prop.~3B.1]{Hatcher2002}.

The tensor bases give
\[
  X_j=
  \bigsqcup_{\substack{I\subseteq\{1,\ldots,D\}\\|I|=j}}
  \left(\prod_{i\in I}E_i\times\prod_{i\notin I}V_i\right).
\]
Thus a basis element has one coordinate in each factor: exactly
$j$ coordinates are edges and the remaining coordinates are vertices.

We apply the construction of Section~\ref{sec:Chain} in degree
$p$, using the segment
\[
  C_{p+2}\xrightarrow{\partial_{p+2}}C_{p+1}
  \xrightarrow{\partial_{p+1}}C_p
  \xrightarrow{\partial_p}C_{p-1}
  \xrightarrow{\partial_{p-1}}C_{p-2}.
\]
There is one qubit for each element of $X_p$, the checks are
indexed by $X^{p-1}\sqcup X_{p+1}$, and the natural metachecks
by $X^{p-2}\sqcup X_{p+2}$. These codes are special cases of
higher-dimensional hypergraph-product codes
\cite{ZengPryadko2019HigherDimensional,HiggottBreuckmann2023SingleShot}.

\begin{lemma}[Bounded incidence for graph products]
\label{lem:graph-product-incidence}
Suppose that, for a uniform integer $q\ge2$,
\[
  1\le\deg_{\Gamma_i}(v)\le q
  \qquad(1\le i\le D,\ v\in V_i).
\]
Then Lemma~\ref{lem:cellular-incidence} applies to $C_\bullet$
with $\Delta_0=Dq$. In particular, Assumption~\ref{ass:uniform-geometry} holds, and the
chosen metachecks have uniformly bounded size and incidence.
\end{lemma}

\begin{proof}
A $j$-cell has $j$ edge coordinates, each of which can be replaced
by either endpoint. Thus every column of $\partial_j$ contains
exactly $2j$ nonzero entries. Conversely, a $(j-1)$-cell has
$D-j+1$ vertex coordinates. A $j$-cell containing it is obtained
by replacing one of these vertices by an incident edge, so every
row of $\partial_j$ contains at most $(D-j+1)q$ nonzero entries.
Since $q\ge2$, both bounds are at most $Dq$ for $1\le j\le D$.

There are no isolated vertices in the factor graphs, so every
$(p-1)$-cell has a $p$-dimensional coface. Hence every $X$-check
has nonempty support. Every $Z$-check acts on the $2(p+1)$ faces
of a $(p+1)$-cell, and every qubit belongs to the $X$-checks
associated with its $2p$ faces. Thus all hypotheses of
Lemma~\ref{lem:cellular-incidence} are satisfied.
\end{proof}

The \emph{girth} of a graph $\Gamma$, denoted by
$\operatorname{girth}(\Gamma)$, is the number of edges in its
shortest simple cycle. We set $\operatorname{girth}(\Gamma)=\infty$
if $\Gamma$ has no cycles. For the product above, write
\[
  g_N:=\min_{1\le i\le D}\{\operatorname{girth}(\Gamma_i), \operatorname{Diam}(\Gamma_i)\}.
\]

\begin{lemma}[Local vanishing for graph products]
\label{prop:graph-product-local-structure}
Suppose that, for uniform constants $q\ge2$ and $\gamma>0$,
\[
  \deg_{\Gamma_i}(v)\le q
  \qquad(1\le i\le D,\ v\in V_i),
  \qquad
  g_N\ge\gamma\log(N+2).
\]
Then, for sufficiently large $N$, the hypotheses of
Lemma~\ref{lem:local-homology} hold with $R_N=\frac{g_N}{16}$.
In particular, these codes satisfy Assumptions~\ref{ass:uniform-geometry}
and~\ref{ass:logarithmic-structure}.
The logarithmic lower bound holds with $A_{\log}=\gamma/16$.
\end{lemma}
\begin{proof}
Take $N$ sufficiently large that $g_N\ge16$. Each factor graph
is connected and has positive diameter, so it has no isolated
vertices. Lemma~\ref{lem:graph-product-incidence} therefore gives
Assumption~\ref{ass:uniform-geometry} and the metacheck bounds. It remains to construct
the neighbourhoods required by Lemma~\ref{lem:local-homology}.

Since graph distances are integer-valued, it suffices to treat
integer radii $0\le r\le R_N$. Fix $z\in V(G)$ and choose a
product vertex $v=(v_1,\ldots,v_D)$ of its underlying cell. Set
\[
  T_i:=\Gamma_i[B_{\Gamma_i}(v_i,r+3)],
\]
where the brackets denote the induced subgraph. Regard its chain
complex as a based subcomplex $T_{i,\bullet}\subseteq K^{(i)}_\bullet$
and put
\[
  U_\bullet:=T_{1,\bullet}\otimes\cdots\otimes T_{D,\bullet}.
\]

By the definition of the boundary relative to the ambient complex,
\begin{equation}
  \partial U_\bullet
  =\operatorname{span}\left\{\bigcup_i T_{1,\bullet}\otimes\cdots\otimes
    \partial T_{i,\bullet}\otimes\cdots\otimes T_{D,\bullet}\right\},
  \label{eq:graph-product-boundary}
\end{equation}
where the span and union are taken degreewise, and
$\partial T_{i,\bullet}$ is the boundary relative to
$K^{(i)}_\bullet$. Since $T_i$ is an induced subgraph, we have
\[
  (\partial T_{i,\bullet})_1=0,
  \qquad
  (\partial T_{i,\bullet})_0
  =\operatorname{span}_{\mathbb F_2}
    \bigl\{u\in V(T_i):
      \exists w\in V_i\setminus V(T_i),\ \{u,w\}\in E_i\bigr\}.
\]
Thus the boundary consists of the vertices of $T_i$ incident
to an edge leaving $T_i$. We denote this set of vertices by
$\partial T_i$.

Each $T_i$ is connected. If it contained a cycle, an edge outside a shortest-path
spanning tree would produce a cycle of length at most
\[
  2(r+3)+1\le g_N/8+7<g_N
  \le\operatorname{girth}(\Gamma_i),
\]
which is impossible. Hence $T_i$ is a tree. It is also a proper subtree:
otherwise $\operatorname{Diam}(\Gamma_i)\le2(r+3)<g_N$.
Since $\Gamma_i$ is connected, this implies $\partial T_i\ne\emptyset$.

Consequently, using the homology of a tree
\cite[Sec.~1.A]{Hatcher2002},
\[
  H_0(T_{i,\bullet})\cong\mathbb F_2,
  \qquad
  H_j(T_{i,\bullet})=0\quad(j>0).
\]

The K\"unneth formula over $\mathbb F_2$
\cite[Cor.~3B.7]{Hatcher2002} now gives
\[
  H_j(U_\bullet)
  \cong\bigoplus_{j_1+\cdots+j_D=j}
          \bigotimes_{i=1}^D H_{j_i}(T_{i,\bullet})
  =0\qquad(j>0).
\]
Moreover, a relative zero-cocycle is constant on $T_i$ and
vanishes on the nonempty set $\partial T_i$, hence is zero.
Since $T_i$ is one-dimensional, we obtain
\[
  H^j(T_{i,\bullet},\partial T_{i,\bullet})=0
  \qquad(j\ne1).
\]

Applying the relative K\"unneth formula
\cite[Sec.~3.B, p.~276]{Hatcher2002} therefore yields

\[
  H^j(U_\bullet,\partial U_\bullet)
  \cong\bigoplus_{j_1+\cdots+j_D=j}
          \bigotimes_{i=1}^D
          H^{j_i}(T_{i,\bullet},\partial T_{i,\bullet})
  =0\qquad(j\neq D).
\]
Since $2\le p\le D-2$, this proves
\[
  H_{p-1}(U_\bullet)=H_p(U_\bullet)=0,
  \qquad
  H^p(U_\bullet,\partial U_\bullet)
  =H^{p+1}(U_\bullet,\partial U_\bullet)=0.
\]

We lastly prove that
\[
  B_G(z,r)
  \subseteq U_G\setminus(\partial U_\bullet)_G
  \subseteq U_G
  \subseteq B_G(z,Dr+4D).
\]

If $w\in B_G(z,r)$, choose a path from $z$ to $w$ of length
at most $r$. Each step changes any given coordinate by at most
two vertex-edge incidence steps. Passing from the coordinate
cells $z_i,w_i$ to their vertices $v_i,a_i$ adds at most one
incidence step at each end. Consequently,
\[
  2d_{\Gamma_i}(v_i,a_i)\le 2r+2,
  \qquad\text{hence}\qquad
  d_{\Gamma_i}(v_i,a_i)\le r+1.
\]
Thus $w$ belongs to $U_G$, and none of its vertex coordinates
belongs to $\partial T_i$, whose vertices are at distance $r+3$
from $v_i$. This proves the first inclusion. For the last inclusion,
let $w\in U_G$ and choose a vertex $a_i$ of each coordinate
cell $w_i$. There is a path in $\Gamma_i$ from $v_i$ to $a_i$
of length at most $r+3$. Including the incidence steps from
$z_i$ to $v_i$ and from $a_i$ to $w_i$, this gives a coordinate
walk of at most $2(r+3)+2$ incidence steps.

Traverse these walks two steps at a time. Pairs within one
coordinate preserve the cell dimension and require at most one
edge of $G$. Pair the remaining dimension-increasing steps with
dimension-decreasing steps. At most two steps remain in the
same direction, and these also require at most one edge of $G$.
Thus the total number of edges needed is at most
\[
  \left\lceil\frac{D(2(r+3)+2)}{2}\right\rceil
  =Dr+4D.
\]
Hence $U_G\subseteq B_G(z,Dr+4D)$.
\end{proof}

\subsection{Toric codes}
\label{subsec:toric-codes}

Fix $D,p$ with $2\le p\le D-2$, and let $\Gamma_L$ be the cycle
graph on $\mathbb Z/L\mathbb Z$, with $L\ge3$ and edges
$\{a,a+1\}$, where addition is modulo $L$.
Taking $\Gamma_i=\Gamma_L$ for every $i$ gives
\[
  \mathcal X_L=\Gamma_L\times\cdots\times\Gamma_L,
\]
the periodic cubical cellulation of $(\mathbb R/L\mathbb Z)^D$.
Write $\mathcal X_{L,j}$ for its set of $j$-cells.
The degree-$p$ construction gives the $(D,p)$ toric code
\cite{Kitaev2003,ZengPryadko2019HigherDimensional}, with
qubits on $p$-cells, $X$-checks indexed by the dual basis of
$(p-1)$-cells, and $Z$-checks indexed by $(p+1)$-cells.
The natural metachecks come from $(p-2)$-cells and $(p+2)$-cells,
respectively. Since there are $\binom Dj L^D$ cells of dimension $j$,
\[
  n=\binom Dp L^D,
  \qquad
  N=\left[\binom D{p-1}+\binom D{p+1}\right]L^D.
\]

An $X$-check acts on $2(D-p+1)$ qubits, a $Z$-check on
$2(p+1)$ qubits, and each qubit belongs to $2D$ checks.
The sizes and incidences of the natural metachecks are also
bounded by $2D$. Thus we may take
\[
  \Delta=\Delta_{\mathsf M}=2D.
\]

Each factor graph has degree two, and
\[
  \operatorname{girth}(\Gamma_L)=L,
  \qquad
  \operatorname{Diam}(\Gamma_L)=\left\lfloor\frac L2\right\rfloor.
\]
Hence $g_N=\lfloor L/2\rfloor$. Since $N=\Theta(L^D)$, the
logarithmic lower bound in
Lemma~\ref{prop:graph-product-local-structure} holds for
sufficiently large $L$. The lemma therefore gives
Assumptions~\ref{ass:uniform-geometry}
and~\ref{ass:logarithmic-structure}
at the scale
\[
  R_N=\frac1{16}\left\lfloor\frac L2\right\rfloor.
\]
In particular, the locality scale grows linearly with $L$.

\paragraph{The four-dimensional toric code.}
For this realization, see \cite[Sec.~X]{DennisKitaevLandahlPreskill2002}
and \cite[Secs.~IV and VII]{HiggottBreuckmann2023SingleShot}.
For $D=4$ and $p=2$, there is one qubit on each plaquette
$f\in\mathcal X_{L,2}$. An edge $e$ carries an $X$-check acting
on the six plaquettes containing it, and a three-dimensional cube
$c$ carries a $Z$-check acting on its six boundary plaquettes:
\[
  A_e:=C_{e^*}
  =\prod_{\substack{f\in\mathcal X_{L,2}\\e\subset\partial f}}X_f,
  \qquad
  B_c:=C_c
  =\prod_{\substack{f\in\mathcal X_{L,2}\\f\subset\partial c}}Z_f.
\]
Every qubit belongs to four checks of each type, and
\[
  n=6L^4,\qquad N=8L^4,\qquad \Delta=\Delta_{\mathsf M}=8.
\]
The natural metachecks are
\[
  \prod_{e\ni v}A_e=I,
  \qquad
  \prod_{c\subset\partial h}B_c=I,
\]
for every vertex $v$ and every four-dimensional cube $h$.
Each relation involves eight checks. The first requires the
$X$-check syndrome to be a closed one-chain on the primal lattice;
the second imposes the same condition on the $Z$-check syndrome
viewed as a one-chain on the dual lattice.

\begin{remark}[\graphedit{Ground-state preparation with shared randomness}]
\graphedit{For the periodic toric codes above, there are constants
$c,\eta>0$, independent of the side length $L$, such that the maximally
mixed code state $\rho_{\mathrm g}=P/\operatorname{Tr}P$ satisfies
\[
  D_{\mathrm{tr}}\bigl(\rho_{\mathrm g},\mathfrak C_a(m)\bigr)
  \geq\eta \qquad\text{whenever } am\leq cL .
\]
Here $m$ is the circuit depth and $a$ the gate range. This is the
ground-state bound needed in Theorem~\ref{thm:thermal-preparation-stability}.}

\graphedit{First fix a single circuit. By K\"onig and Pastawski's
Theorem~2~\cite{KoenigPastawski2014}, its output $\omega$ from a product
input has trace distance at least $\epsilon>0$ from every state supported
on the code space, pure or mixed, when $am\leq cL$. To see why the theorem
applies, take an anticommuting pair of logical Pauli operators. In any code
state at least one of the two measurements has uncertainty bounded below.
That logical has two parallel representatives separated by a distance of
order $L$. Their outcomes agree on the code space, whereas a shallow
circuit gives independent outcomes because their past causal cones are
disjoint. The same argument includes the local auxiliary registers of
Section~\ref{subsec:thermal-preparation-stability}.}

\graphedit{Our preparation class also allows shared randomness to choose the
circuit. Averaging its outputs can decrease their distance to
$\rho_{\mathrm g}$, so we use a quantity that averages exactly, the
probability of being outside the code space. Write $q=\operatorname{Tr}(P\omega)$.
If $q>0$, projection and normalization give the code state $P\omega P/q$.
Applying the same projection to a purification of $\omega$ gives, after
normalization, a purification of $P\omega P/q$ with overlap $\sqrt q$
with the original one. Taking the partial trace can only decrease trace
distance~\cite[Chap.~3]{Watrous2018}, so
\[
 \epsilon\leq D_{\mathrm{tr}}(\omega,P\omega P/q)\leq\sqrt{1-q}.
\]
Thus every circuit output has probability at least $\epsilon^2$ outside
the code space, including when $q=0$. By linearity and continuity the
same holds for every $\sigma\in\mathfrak C_a(m)$. Measuring $\{P,I-P\}$
therefore distinguishes $\sigma$ from $\rho_{\mathrm g}$ with an outcome
probability difference of at least $\epsilon^2$, proving the claim with
$\eta=\epsilon^2$.}
\end{remark}

\section[Alternative Assumptions]{\graphedit{Alternative Assumptions}}
\label{sec:proof-preliminaries}

\graphedit{We give an alternative to Assumption~\ref{ass:coding-structure}
in the language of quantum many-body systems. It describes which excitations
can occur separately, how local operators act on the ground space~\cite{BravyiHastingsMichalakis2010}, and how
far from a small excitation one must act to create it. These are the
properties used in the proofs below. We state them as
Assumption~\ref{ass:logarithmic-structure} and show that the
coding-theoretic Assumption~\ref{ass:coding-structure} implies them at
the same scale $R_N$.}

\begin{lemma}[Locality in LDPC codes]\label{lem:LDPC}
Under Assumption~\ref{ass:uniform-geometry}, every Pauli string $Q$
satisfies
\begin{equation}
 |S(Q)|\leq \Delta|\supp Q|.
 \label{eq:syndrome-incidence}
\end{equation}
There is a structural constant $C>1$ such that
\begin{equation}
 |B_G(z,t)|\leq C^{t+1}\qquad(t\geq0)
 \label{eq:uniform-growth}
\end{equation}
for every vertex $z$. For every qubit $u$ and integer $h\geq1$,
at most $C^h$ Hermitian Pauli strings $Q$ have $u\in\supp Q$
and connected carrier size $\ell(Q)=h$.
\end{lemma}

\begin{proof}
Each qubit meets at most $\Delta$ checks, giving
\eqref{eq:syndrome-incidence}. Bounded incidence also bounds the degree
of $G$, so counting paths from $z$ gives \eqref{eq:uniform-growth}.
A spanning tree of any connected $h$-vertex carrier through $u$ can be
traversed in $2(h-1)$ steps starting at $u$. Bounded degree gives
exponentially many such walks at most, and each carrier permits at most
$2\cdot4^h$ Hermitian Pauli strings, including both signs.
\end{proof}

\subsection{From coding-theoretic assumptions to local structure}
\label{subsec:logarithmic-structure}

We state the local properties used in the proofs and show how they
follow from Assumption~\ref{ass:coding-structure}. When taking these
properties as hypotheses, we retain Assumption~\ref{ass:uniform-geometry}
and the scale condition~\eqref{eq:common-logarithmic-scale}.

\begingroup
\begin{assumptionframe}
\begin{assumptionprime}[Local structure at scale $R_N$]
\label{ass:logarithmic-structure}
There are uniform constants $K_1<\infty$, $c_{\mathrm{LT}}\geq1$
and $r_{\mathrm{col}}\geq0$ such that the following properties hold.

\begin{enumerate}
\item[\textup{(i)}]
\textbf{Componentwise syndrome condition.}
For every $S\in\mathcal S_{\mathrm{dis}}$,
\begin{equation}
    |C|>R_N
    \qquad
    \text{for every }C\in\operatorname{Comp}(S).
    \label{eq:componentwise-syndrome-condition}
\end{equation}
In particular, every indecomposable admissible syndrome of
size at most $R_N$ is connected.

\item[\textup{(ii)}]
\textbf{Local topological quantum order}
For every $z\in X_{\mathrm{spin}}\sqcup X_{\mathrm{chk}}$ and every Pauli string $K$ satisfying
\[
 S(K)=\varnothing,\qquad
 \operatorname{supp}K\subset B_G(z,R_N)\cap X_{\mathrm{spin}},
\]
$K$ is a stabilizer up to phase.
Thus there are $D_K\subset X_{\mathrm{chk}}$ and a unit phase
$\omega_K$ such that
\begin{equation}
 K=\omega_K\prod_{x\in D_K}C_x.
 \label{eq:common-scale-ltqo}
\end{equation}
Moreover, if
$|\operatorname{supp}K|\leq R_N$, then the generating set $D_K$ can be chosen so that
\begin{equation}
 D_K\subset
 B_G\bigl(\operatorname{supp}K,
 c_{\mathrm{LT}}|\operatorname{supp}K|+r_{\mathrm{col}}\bigr)
 \cap X_{\mathrm{chk}}.
 \label{eq:small-weight-local-generation}
\end{equation}

\item[\textup{(iii)}]
\textbf{Existence of localized syndrome representatives.}  
For every $S \in \mathcal S_{\mathrm{in}}$ with
$|S|\leq R_N$, there exists a Hermitian Pauli string $Q_S$ such that
\begin{equation}
    S(Q_S)=S,
    \qquad
    \operatorname{supp} Q_S
    \subset
    B_G(S,K_1|S|)\cap X_{\mathrm{spin}}.
    \label{eq:local-representative-existence}
\end{equation}
\end{enumerate}
\end{assumptionprime}
\end{assumptionframe}
\endgroup

The scale $R_N$ is the common scale in all three conditions.
It need not be the largest scale for which these conditions hold separately.  

\begin{proposition}[Local structure from the coding assumptions]
\label{prop:coding-implies-local-structure}
Under Assumption~\ref{ass:uniform-geometry},
Assumption~\ref{ass:coding-structure} implies
Assumption~\ref{ass:logarithmic-structure} at the same scale $R_N$.
\end{proposition}

\begin{lemma}[Small syndrome components]
\label{lem:metacheck-small-component}
Let $C$ be a connected component of an admissible syndrome. If
$|C|<d_{\mathsf M}$, then $C$ is admissible.
\end{lemma}

\begin{proof}
A metacheck meets at most one component, since its checks are
pairwise adjacent in $G_{\mathrm{chk}}$. Thus $C$ inherits even parity
on every metacheck from the full syndrome. By the definition of
$d_{\mathsf M}$, this makes $C$ admissible.
\end{proof}

\begin{lemma}[Localization from quadratic soundness]
\label{lem:quadratic-soundness-localization}
Under quadratic error soundness, every admissible syndrome $S$ of size
$m\leq R_N$ has a Hermitian Pauli representative supported in
$B_G(S,Km)$. Under quadratic check soundness, every stabilizer of
support $U$, with $|U|\leq R_N$, is generated up to phase by checks
in $B_G(U,K|U|)$. In each case $K$ is a uniform constant.
\end{lemma}

\begin{proof}
We use the shell argument of \cite[Appendix~B.4]{YinLucas2025}.
Choose a minimum-weight error $e$ with syndrome $S$. For $m=0$ take
the identity. Otherwise $|e|\leq Am^2$ by error soundness.
For $j\geq1$, restrict $e$ to the qubits at distance at least $j$
from $S$ and denote the weight and syndrome of this tail by $w_j$
and $s_j$. The tail is itself of minimum weight for its syndrome:
a lighter replacement would lower $|e|$.

Every check in $s_j$ touches a tail qubit at distance exactly $j$.
For $j=1$ this follows from $s_1=S$. For $j>1$ a check in $s_j$
lies outside $S$, so its tail contribution must cancel against a qubit
in an earlier shell. Qubits sharing a check are adjacent, hence their
distances to $S$ differ by at most one. Bounded incidence now gives
\[
 |s_j|\leq\Delta(w_j-w_{j+1}),\qquad w_j\leq A|s_j|^2.
\]
The second inequality follows from soundness if $|s_j|\leq R_N$,
and from $w_j\leq Am^2$ otherwise. Whenever $w_j>0$, these bounds give
\[
 \sqrt{w_j}-\sqrt{w_{j+1}}\geq (2\Delta\sqrt A)^{-1}.
\]
Since $\sqrt{w_1}\leq\sqrt A\,m$, the support extends at most
$2\Delta A m$ shells from $S$. Choose the overall phase to make the
representative Hermitian.

For check soundness, start with a minimum set of checks generating the
stabilizer up to phase and take shells about $U$. The same two bounds
hold with $s_j$ the support of the tail product: checks sharing a qubit
are adjacent, and each check acts on at most $\Delta$ qubits.
Telescoping gives the stated radius with the check-soundness constant.
\end{proof}

\begin{proof}[Proof of Proposition~\ref{prop:coding-implies-local-structure}]
Since $R_N<d_{\mathsf M}$, Lemma~\ref{lem:metacheck-small-component}
makes every component of size at most $R_N$ of an admissible syndrome
admissible. Its complement in the syndrome is admissible as well, by
closure under symmetric difference. A disconnected indecomposable
syndrome therefore has no such component, proving (i).
For (ii), the exclusion of logicals in $R_N$-balls makes every
zero-syndrome Pauli supported in such a ball a stabilizer up to phase.
If its weight is at most $R_N$, the check-soundness part of
Lemma~\ref{lem:quadratic-soundness-localization} supplies local
generators. The error-soundness part gives (iii).
\end{proof}

\section[Polymer representation of the partition function]{\textcolor{black}{Polymer representation of the partition function}}
\label{sec:polymer-representation}

\textcolor{black}{In this section, we derive the polymer representation of $Z_\beta$ outlined in Section~\ref{subsubsec:intro-polymer-representation}. Recall that the partition function is}
\[
  {\color{black} Z_\beta=\operatorname{Tr}(e^{-\beta H}).}
\]

\subsection{Syndrome decomposition}\label{subsec:syndrome-decomposition}
\begingroup\color{grapheditcolor}
In the Dyson expansion we sum over the admissible syndrome at the time
boundary. We find it convenient to write this sum as a sum over unordered
collections $\mathcal B$ of indecomposable admissible syndromes $T$:
distinct members have no check in common and no edge of $G$ joins them. To count each syndrome $S$ once, we fix one such
decomposition $D(S)$, with $D(\varnothing)=\varnothing$.

\begin{wrapfigure}{r}{.39\linewidth}
\vspace{-9pt}
\centering
\begin{tikzpicture}[x=1cm,y=1cm,font=\scriptsize]
\foreach \offset/\pairs in {0/{12\mid34},2.20/{13\mid24}}{
  \begin{scope}[xshift=\offset cm]
  \draw[densely dotted,gray] (.08,-.13)--(.08,1.31) (1.45,-.13)--(1.45,1.31);
  \foreach \k in {1,2,3,4}{
    \pgfmathsetmacro{\yy}{1.2-.4*(\k-1)}
    \pgfmathtruncatemacro{\firstpair}{(\offset==0 && \k<=2)||(\offset>0 && (\k==1 || \k==3))}
    \ifnum\firstpair=1
      \draw[sea,very thick] (.08,\yy)--(1.45,\yy);
    \else
      \draw[black,very thick,dashed] (.08,\yy)--(1.45,\yy);
    \fi
    \node[left,black,inner sep=2pt] at (.03,\yy){\k};
  }
  \node[black] at (.72,-.39){$\pairs$};
  \end{scope}}
\end{tikzpicture}
\par\smallskip
{\footnotesize Two pairings of the same four loops. In each panel the dotted sides are identified.\par}
\vspace{-5pt}
\end{wrapfigure}
A syndrome can indeed have several such decompositions. In the periodic
four-dimensional toric code, take four pairwise disjoint loops on the primal
lattice, far enough apart to be nonadjacent, each winding once around the same periodic direction. A single
loop cannot be the boundary of a membrane, but any two together bound a
strip. Thus, for the pairing $12\mid34$, the two members of $\mathcal B$
are the unions of loops 1 and 2, and of loops 3 and 4. Each union is
admissible and indecomposable, although it has two connected components.
The four loops admit three decompositions into pairs, two of which are
shown alongside.

Set $b_D(\mathcal B)=1$ if $\mathcal B=D(\bigcup_{T\in\mathcal B}T)$ and
$b_D(\mathcal B)=0$ otherwise. Then
\[
 \sum_{S\in\Scal} F(S)
 =\sum_{\mathcal B} b_D(\mathcal B)\,
 F\!\left(\bigcup_{T\in\mathcal B}T\right),
\]
that is, the selector $b_D$ ensures that each syndrome is counted exactly once. The sum includes the empty collection. We choose $D$ so that members $T$ of size at most $R_N$
can be removed from $\mathcal B$ without changing the selector.

\begin{lemma}\label{lem:small-components-admissible}
If $C$ is a connected component of an admissible syndrome and
$|C|\leq R_N$, then $C$ is admissible. Moreover, $D$ can be chosen so that
for every collection $\mathcal B$ as above,
\[
 b_D(\mathcal B)=b_D\bigl(\{T\in\mathcal B:|T|>R_N\}\bigr).
\]
\end{lemma}

\begin{proof}
Consider any decomposition $S=T_1\sqcup\cdots\sqcup T_m$ into
indecomposable admissible syndromes as above. Since no edge joins
distinct $T_i$, each connected component $C$ of $S$ is a connected
component of exactly one $T_i$. If $|C|\leq R_N$, this $T_i$ must be
connected: by Assumption~\ref{ass:logarithmic-structure}(i), every component of a disconnected
indecomposable admissible syndrome has size greater than $R_N$. Hence
$C=T_i$, so $C$ is admissible.

To construct $D(S)$, include each connected component of $S$ of size at
most $R_N$ as a member of $D(S)$. When we remove these components from
$S$, the remainder is admissible because admissibility is preserved
under symmetric difference. For each possible remainder, fix once and
for all one decomposition into indecomposable admissible syndromes,
taking the empty collection for the empty remainder. Add the members
of this decomposition to $D(S)$.

Now any $T\in\mathcal B$ of size at most $R_N$ is connected by
Assumption~\ref{ass:logarithmic-structure}(i), hence is one of the small components taken in the
first step. Removing $T$ leaves the same remainder and the same choice
of decomposition in the second step. This proves the identity.
\end{proof}

For each indecomposable admissible $T$, fix a Hermitian Pauli $Q_T$
with syndrome $T$, using the localized representative of
Assumption~\ref{ass:logarithmic-structure}(iii) when $|T|\leq R_N$. Fix a total order on the indecomposable admissible syndromes
and write $Q_{\mathcal B}=Q_{T_m}\cdots Q_{T_1}$ for
$T_1\prec\cdots\prec T_m$, with $Q_{\varnothing}=I$. For
$\mathcal B=D(S)$ this gives $P_S=Q_{\mathcal B}P Q_{\mathcal B}^{\dagger}$.
We may therefore take $Q_S$ to be $Q_{D(S)}$ up to the phase that makes
it Hermitian.
\endgroup

\subsection{Dyson expansion}

We decompose the partition function into syndrome sectors. Since
\(Q_S\) is Hermitian and \(P_S=Q_S P Q_S\), cyclicity of the trace gives
\[
Z_\beta\coloneq \operatorname{Tr}(e^{-\beta H})
=\sum_{S\in\mathcal S}\operatorname{Tr}(P_S e^{-\beta H})
=\sum_{S\in\mathcal S}
  \operatorname{Tr}_{P\mathcal H}\!\left(P Q_S e^{-\beta H} Q_S P\right).
\]

Fix \(S\). \graphedit{Using the imaginary-time Dyson expansion as in~\cite{BorgsKoteckyUeltschi1996}, we expand \(e^{-\beta H}\) in powers of}
\(V=\sum_{Q\in\mathcal Q}v(Q)Q\) \graphedit{and sum over} the number \(n\) of
insertions and their labels \(Q_1,\ldots,Q_n\), and integrate over
their ordered times:
\[
\begin{aligned}
\operatorname{Tr}(P_S e^{-\beta H})
={}&\sum_{n=0}^{\infty}
    \sum_{(Q_1,\ldots,Q_n)\in\mathcal Q^n}
    \left(\prod_{i=1}^n v(Q_i)\right)
    \int_{0<t_1<\cdots<t_n<\beta} \\
&\quad \operatorname{Tr}_{P\mathcal H}\!\left(
  P Q_S e^{-(\beta-t_n)H_0}
  \overleftarrow{\prod}_{i=1}^{n}
      \left[Q_i e^{-(t_i-t_{i-1})H_0}\right]
  Q_S P
\right)\,dt_1\cdots dt_n .
\end{aligned}
\]
Here \(t_0=0\), and the arrow places later insertions to the left.
The \(n=0\) term is \(e^{-\beta|S|}\operatorname{Tr}(P)\).

\graphedit{We now sum over the collections $\mathcal B$ of Section~\ref{subsec:syndrome-decomposition}.
We call the members of $\mathcal B$ the \emph{boundary components} of the history.
List the members of $\mathcal B$ in the fixed}
order \(S_1\prec\cdots\prec S_m\). Then
\begin{equation}\label{eq:dyson-boundary-sum}
\begin{aligned}
Z_\beta
&=\sum_{\mathcal B\in\operatorname{ran}(D)}
  \operatorname{Tr}_{P\mathcal H}\!\left(
    P Q_{\mathcal B}^{\dagger} e^{-\beta H} Q_{\mathcal B} P
  \right) \\
&=\sum_{m\ge 0}
  \sum_{\substack{S_1\prec\cdots\prec S_m,\quad S_j\in\mathcal S_{\rm in}\\
                  S_1,\ldots,S_m\ \text{pairwise disjoint and nonadjacent}}}
  b_D(\mathcal B)
  \graphedit{\sum_{n\ge0}\sum_{Q_1,\ldots,Q_n\in\mathcal Q}
    \biggl(\prod_{i=1}^{n} v(Q_i)\biggr)}\\
&\quad\graphedit{\times\int_{0<t_1<\cdots<t_n<\beta}
  \operatorname{Tr}_{P\mathcal H}\!\left(
    P Q_{\mathcal B}^{\dagger}e^{-(\beta-t_n)H_0}
    \overleftarrow{\prod}_{i=1}^{n}\!
      \left[Q_i e^{-(t_i-t_{i-1})H_0}\right]
    Q_{\mathcal B} P
  \right)\,dt_1\cdots dt_n,}
\end{aligned}
\end{equation}
with $ \mathcal B=\{S_1,\ldots,S_m\}$. Indeed, \(b_D\) selects exactly the list
\(\mathcal B=D(S)\) for \(S=\bigcup_{j=1}^m S_j\).
For this list, \(Q_S=\omega_S Q_{\mathcal B}\), and the phase cancels
between the two boundaries. The empty list corresponds to \(S=\emptyset\). The reason we introduce this term $b_D$ is that it allows us to write the sum over all $S_i$, which will allow us to factorize the sum later on.

\graphedit{We group the boundary list, insertion labels, and insertion times
in~\eqref{eq:dyson-boundary-sum} into a single history.}

\begin{definition}[Dyson history]\label{def:dyson-history}

A history consists of a boundary list $S_1\prec\cdots\prec S_m$
of pairwise disjoint, nonadjacent indecomposable admissible
syndromes and a list of bulk insertions,
\[
  \Gamma
  =\bigl((S_1,\ldots,S_m);
         (Q_1,t_1),\ldots,(Q_n,t_n)\bigr),
  \qquad
  Q_i\in\mathcal Q,\quad 0<t_1<\cdots<t_n<\beta.
\]
Empty boundary lists and empty insertion lists are allowed.
We call a history $\Gamma$ closed if
\[
  \bigtriangleup_{i=1}^n S(Q_i)=\emptyset,
\]
which is a necessary condition for its contribution to the trace
to be nonzero. Write $\mathfrak H_\beta$ for the set of closed
histories.

\end{definition}

\graphedit{We write $\int_{\mathfrak H_\beta} (\cdot)\,d\Gamma$ as shorthand
for the sums over labels and the integrals over ordered times in
\eqref{eq:dyson-boundary-sum}, restricted to closed histories.
To apply the cluster-expansion theorem of~\cite{Ueltschi2004}, we need
this notation to represent integration against a genuine measure.
We construct the corresponding measure space in
Appendix~\ref{app:history-measure}.}

\begin{definition}
For a closed history
\(\Gamma=\bigl((S_1,\ldots,S_m);(Q_1,t_1),\ldots,(Q_n,t_n)\bigr)\),
write \(\mathcal B_\Gamma=\{S_1,\ldots,S_m\}\). We define the syndrome path
\(S_\Gamma(t)\) to starts at \(S_\Gamma(0)=\bigcup_{j=1}^m S_j\),
is constant for $t_i <t < t_{i+1}$, and changes at each insertion
according to
\[
S_\Gamma(t_i)=S_\Gamma(t_i^-)\mathbin{\triangle}S(Q_i).
\]
Define
\[
w(\Gamma):=\left(\prod_{i=1}^n v(Q_i)\right)
  \exp\!\left(-\int_0^\beta |S_\Gamma(t)|\,dt\right),
\qquad
Q_\Gamma:=Q_{\mathcal B_\Gamma}^{\dagger}
           Q_n\cdots Q_1 Q_{\mathcal B_\Gamma}.
\]
\end{definition}

With these definitions, the boundary selector \(b_D\) picks out the
chosen decomposition of each initial syndrome, giving
\[
Z_\beta
=\int_{\mathfrak H_\beta}
  b_D(\mathcal B_\Gamma)\,w(\Gamma)\,
  \operatorname{Tr}_{P\mathcal H}(P Q_\Gamma P)\,d\Gamma .
\]

\subsection{From histories to connection graphs}

There is a nice way to visualize the elements of $\mathfrak H_\beta$ as pictures. Fix a closed history \(\Gamma\in\mathfrak H_\beta\) with boundary
collection \(\mathcal B_\Gamma=\{S_1,\ldots,S_m\}\). We do not assume $\mathcal{ B} = D(S)$ for some syndrome $S$.

To draw \(\Gamma\), we draw it as a subset of $[0,\beta]\times \left( X_{spin}\sqcup X_{chk}\right)$. Put time on the vertical axis and draw $\{t_i\}\times \operatorname{supp}(Q_i)$ for
each bulk insertion \(Q_i\). Draw $\bigcup_{t=0}^\beta \{t\}\times S_\Gamma(t)$, which follows each violated
check upwards with a vertical line for as long as it remains violated.
At the two boundaries, draw the bars \(Q_{S_j}\) in their prescribed
order at \(0\) and in reverse order at \(\beta\).

The integral over $\mathfrak h$ can be toughed of as the sum over all such pictures.
\begin{figure}[htbp]
    \centering
    \includegraphics[width=0.80\linewidth]{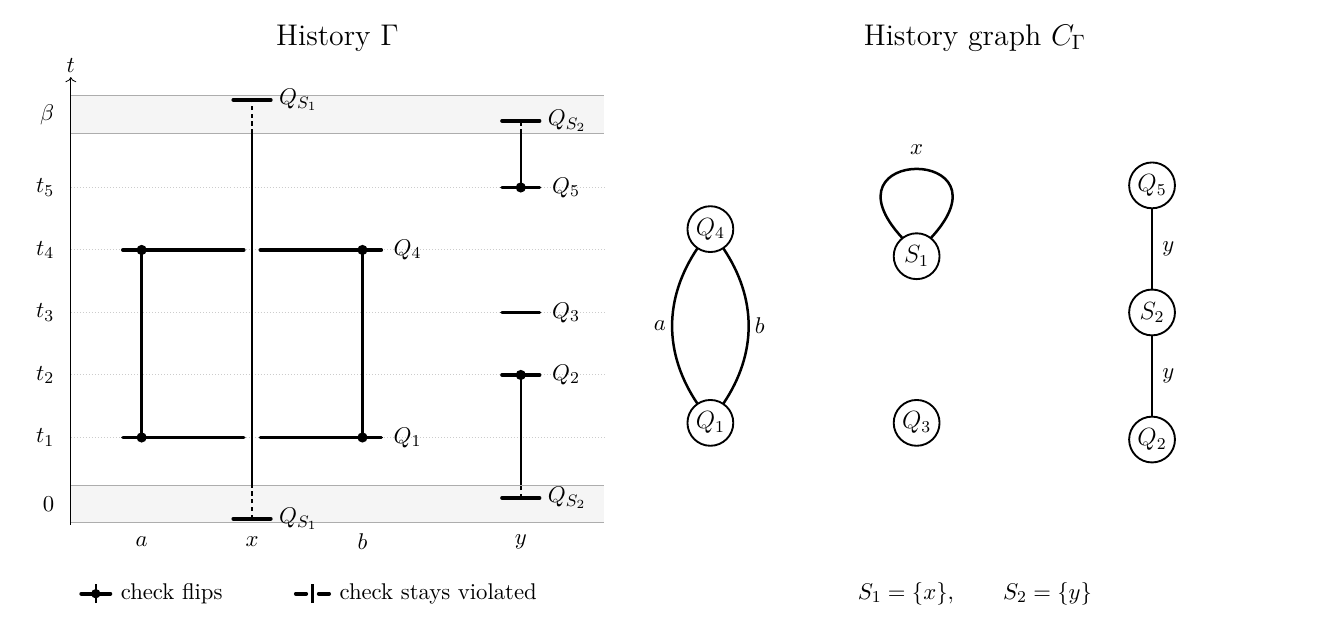}
    \caption{A closed history (left) and its history graph (right), with
boundary components $S_1=\{x\}$ and $S_2=\{y\}$.
The insertion $Q_1$ creates violations at $a$ and $b$, which $Q_4$
removes. The insertion $Q_2$ removes the violation at $y$, and $Q_5$
restores it. The check $x$ remains violated throughout $[0,\beta]$,
giving a self-loop at the boundary vertex $S_1$.
The insertion $Q_3$ flips no checks and therefore forms an isolated
vertex. The shaded bands indicate the ordering of the boundary
operators and have zero duration.}
    \label{fig:dyson-history}
\end{figure}

\begin{definition}[History graph]\label{def:history-graph}
For a closed history \(\Gamma\) with arbitrary boundary collection
\(\mathcal B_\Gamma\), define its history graph \(\graphedit{G}_\Gamma\) as follows.
Each bulk insertion \((Q_i,t_i)\) is a vertex. Each \graphedit{boundary component}
\(S_j\in\mathcal B_\Gamma\) is a single vertex represented by the two
bars labelled \(Q_{S_j}\) at times \(0\) and \(\beta\).

Each maximal interval \(I\) during which a check \(x\) is violated
gives an edge labelled \((x,I)\). At a bulk endpoint, the edge meets
the insertion that flips \(x\). At a boundary endpoint, it meets the
unique boundary vertex \(S_j\) containing \(x\).
\end{definition}

\subsection{Merging histories and the linking sign}

In this section, for histories $\Gamma_1,\Gamma_2$, we define their merger $\Gamma_1 \cup \Gamma_2$.

\begin{definition}[Compatible histories and their merge]
\label{def:compatible-histories}
Let
\[
\begin{aligned}
\Gamma_1
&=\bigl((S_1,\ldots,S_m);
        (Q_1,t_1),\ldots,(Q_n,t_n)\bigr),\\
\Gamma_2
&=\bigl((S'_1,\ldots,S'_{m'});
        (Q'_1,t'_1),\ldots,(Q'_{n'},t'_{n'})\bigr)
\end{aligned}
\]
be two closed histories. We call them \emph{compatible} if
\begin{enumerate}
    \item \(t_i\neq t'_j\) for every \(1\le i\le n\) and
          \(1\le j\le n'\);
    \item \(S_{\Gamma_1}(t)\cap S_{\Gamma_2}(t)=\emptyset\)
          for every \(t\in[0,\beta]\);
    \item \(S_i\) and \(S'_j\) are disjoint and nonadjacent for every
          \(1\le i\le m\) and \(1\le j\le m'\).
\end{enumerate}

For compatible histories, their \emph{merge} is
\[
\Gamma_1\cup\Gamma_2
=\bigl((\widetilde S_1,\ldots,\widetilde S_{m+m'});
       (\widetilde Q_1,\widetilde t_1),\ldots,
       (\widetilde Q_{n+n'},\widetilde t_{n+n'})\bigr),
\]
where the \(\widetilde S_k\) are all the \(S_i\) and \(S'_j\) listed
in increasing order under \(\prec\), and the
\((\widetilde Q_k,\widetilde t_k)\) are all the \((Q_i,t_i)\) and
\((Q'_j,t'_j)\) listed in increasing order of time.
\end{definition}

One trivially sees that
\[
\graphedit{G}_{\Gamma_1\cup\Gamma_2}=\graphedit{G}_{\Gamma_1}\sqcup \graphedit{G}_{\Gamma_2},
\qquad
w(\Gamma_1\cup\Gamma_2)=w(\Gamma_1)w(\Gamma_2).
\]
In general it is not true that $Q_{\Gamma_1\cup\Gamma_2}
=Q_{\Gamma_2}Q_{\Gamma_1}$. Indeed, take a check \(Z_x\). Let \(\Gamma_1\) consist of the
boundary pair \(X_x\) at \(0\) and \(\beta\), and let \(\Gamma_2\)
consist of a single bulk insertion \(Z_x\) with empty boundary.
The histories are compatible since \(Z_x\) flips no check. Yet
\(Q_{\Gamma_1}=I\), \(Q_{\Gamma_2}=Z_x\), and the merged word is
\(X_x Z_x X_x=-Z_x\).

In general, it is true that both $Q_{\Gamma_1} Q_{\Gamma_2}$ and $Q_{\Gamma_1 \cup \Gamma_2}$ are made by multiplying the same Pauli stings, just in a different order. The basic properties of Paulistrings then tells us that $Q_{\Gamma_1} Q_{\Gamma_2}= \pm Q_{\Gamma_1 \cup \Gamma_2}$, which lets us define the following notion.

\begin{definition}[Linking sign]\label{def:linking-sign}
For an ordered pair of compatible histories, define
\(L(\Gamma_1,\Gamma_2)\in\{+1,-1\}\) by
\[
Q_{\Gamma_1\cup\Gamma_2}
=L(\Gamma_1,\Gamma_2)\,Q_{\Gamma_2}Q_{\Gamma_1}.
\]
\end{definition}

We note that we do not necessarily have that $L(\Gamma_1,\Gamma_2) = L(\Gamma_2,\Gamma_1)$ but we do have that 
\[
Q_{\Gamma_1\cup\cdots\cup\Gamma_m}
=
\left(\prod_{1\le i<j\le m}L(\Gamma_i,\Gamma_j)\right)
Q_{\Gamma_m}\cdots Q_{\Gamma_1}.
\]

\subsection{Splitting histories and polymers}\label{subsec:polymer-decomposition}

We now define how to split a closed history along the connected components of its
history graph. This allows us to express \(Z_\beta\) as an integral
over families of connected histories.

\begin{definition}[Polymer]\label{def:polymer}
A polymer is a closed history \(\Psi\) whose history graph \(\graphedit{G}_\Psi\)
is nonempty and connected. Write \(\mathrm{Pol}_\beta\) for the set of
polymers on \([0,\beta]\). We call \(\Psi\) a bulk polymer if
\(\mathcal B_\Psi=\emptyset\) and a boundary polymer otherwise.
\end{definition}

We use \(\Psi\) for a general polymer and reserve \(\gamma\) for small
polymers.

\begin{lemma}[Polymer decomposition]\label{lem:polymer-decomposition}
Every closed history \(\Gamma\) is the merge of a unique unordered
family of pairwise compatible polymers. Their history graphs are the
connected components of \(\graphedit{G}_\Gamma\). The empty history corresponds
to the empty family.
\end{lemma}

\begin{proof}
Let \(K\) be a connected component of \(\graphedit{G}_\Gamma\). Form a history
\(\Psi\) from the \graphedit{boundary components} and bulk insertions belonging to
\(K\), keeping their inherited orders.

Fix a check \(x\). The occupied intervals labelled by \(x\) in \(K\)
start with the occupation prescribed by the inherited \graphedit{boundary components}.
Their occupation changes exactly at the inherited insertions that
flip \(x\), so these intervals reproduce the syndrome path of \(\Psi\)
at \(x\). Their occupation at \(\beta\) agrees with that at \(0\),
since both occurrences of each \graphedit{boundary component} belong to the same
vertex. Thus \(\Psi\) is closed and \(\graphedit{G}_\Psi=K\).

Distinct components have distinct bulk insertion times and inherit
disjoint, nonadjacent \graphedit{boundary components}. Their intervals on any given
check are disjoint, so the resulting polymers are pairwise compatible.
Merging them recovers \(\Gamma\). Conversely, merging compatible
polymers gives the disjoint union of their connected history graphs,
so each polymer must come from one component of \(\graphedit{G}_\Gamma\).
\end{proof}

In the preceding figure, the components \(\{Q_1,Q_4\}\) and \(\{Q_3\}\)
give bulk polymers, while \(\{S_1\}\) and \(\{Q_2,S_2,Q_5\}\) give
boundary polymers.

Let \(d\Psi\) be the restriction of the history measure \(d\Gamma\)
to \(\mathrm{Pol}_\beta\), and define the polymer activity by
\[
d\mu_\beta(\Psi):=w(\Psi)\,d\Psi.
\]
For \(\Psi,\Psi'\in\mathrm{Pol}_\beta\), define the compatibility
indicator
\[
h_0(\Psi,\Psi')
:=\mathbf 1_{\{\Psi\text{ and }\Psi'\text{ are compatible}\}}.
\]

By Lemma~\ref{lem:polymer-decomposition} and the factorization of the
linking sign, the partition function becomes
\[
\begin{aligned}
Z_\beta
={}&\sum_{k\geq0}\frac{1}{k!}
\int_{\mathrm{Pol}_\beta^k}
 b_D\!\left(\bigcup_{i=1}^k\mathcal B_{\Psi_i}\right)
 \left(\prod_{1\leq i<j\leq k}
 h_0(\Psi_i,\Psi_j)L(\Psi_i,\Psi_j)\right)\\
&\hspace{3em}\times
 \operatorname{Tr}_{P\mathcal H}\!\left(PQ_{\Psi_k}\cdots
 Q_{\Psi_1}P\right)
 \prod_{i=1}^k d\mu_\beta(\Psi_i).
\end{aligned}
\]
The integrand is understood to be zero whenever any pair is
incompatible. The selector \(b_D\) acts on the combined boundary
collection, since this is where the original Dyson expansion imposes
its choice of decomposition. The factor \(1/k!\) accounts for the
orderings of the \(k\) polymers. For each ordering, the linking signs
and the ordered Pauli product reconstruct the same word \(Q_\Gamma\).
The \(k=0\) term is \(\operatorname{Tr}(P)\).

\subsection{Small polymers in a fixed background}\label{subsec:small-polymers-fixed-background}

We would now like to write this sum as a cluster expansion. A direct cluster expansion would require scalar activities and symmetric
pair interactions. The expansion of \(Z_\beta\) fails this in multiple ways, since the Pauli words are in general operators, and need not commute, the linking sign is not symmetric, and \(b_D\)
acts on the whole boundary collection, not only pairwise. We therefore split the polymers into large and small, and make a small polymer cluster expansion with the large polymers as a background.

\begin{definition}[Counting size and small polymers]
\label{def:small-polymer}
For a polymer \(\Psi\) with bulk insertions
\((Q_i,t_i)_{i=1}^n\) and boundary collection \(\mathcal B_\Psi\),
define its counting size by
\[
H_\Psi
:=\sum_{i=1}^n \ell(Q_i)
  +\sum_{S\in\mathcal B_\Psi}|S|.
\]
Here \(\ell(Q_i)\) is the size of a smallest connected carrier of
\(Q_i\), and each \graphedit{boundary component} is counted once. {\color{black}Taking $K_1\geq1$ without loss of generality, set}
\[
{\color{black}h_N:=\frac{R_N}{4K_1+2}.}
\]
A polymer is \emph{small} if \(H_\Psi\le h_N\) and \emph{large}
otherwise. Write \(\mathrm{Pol}_{\rm sm}\) and \(\mathrm{Pol}_{\rm lg}\)
for the two classes.
\textcolor{black}{With this choice, every small polymer has spatial diameter at most $R_N/2$, as shown in the proof below.}
\end{definition}

\begin{lemma}[Small-polymer factorization]
\label{lem:small-polymer-factorization}
Every small polymer \(\gamma\) has the following properties.
\begin{enumerate}
\item Its Pauli word acts as a phase on the ground space,
\[
P Q_\gamma P=\omega_\gamma P,
\qquad |\omega_\gamma|=1.
\]
\item For every polymer \(\Psi\) compatible with \(\gamma\),
\[
L(\gamma,\Psi)=L(\Psi,\gamma).
\]
\item If \(\gamma,\Psi_1,\ldots,\Psi_n\) are pairwise compatible and
\(\mathcal B=\bigcup_{a=1}^n\mathcal B_{\Psi_a}\), then
\[
b_D(\mathcal B_\gamma\cup\mathcal B)=b_D(\mathcal B).
\]
\end{enumerate}
\end{lemma}

\begin{proof}
Associate \(\operatorname{supp}(Q_i)\cup S(Q_i)\) to each bulk vertex.
This set has diameter at most \(2\ell(Q_i)\), since every flipped check
is adjacent to the support of \(Q_i\).
Associate \(S\cup\operatorname{supp}(Q_S)\) to each boundary vertex.
As \(|S|\le H_\gamma\le R_N\), the \graphedit{boundary component} \(S\) is connected, and
{Assumption~\ref{ass:logarithmic-structure}}(iii) bounds the diameter of this set by {\((2K_1+1)|S|\)}.

Vertices joined by an edge of \(\graphedit{G}_\gamma\) share the check labelling
that edge. Summing the diameter bounds along a path in \(\graphedit{G}_\gamma\)
shows that the union of all the vertex sets has diameter at most
\({\color{black}(2K_1+1)}H_\gamma\le R_N/2\). In particular, \(Q_\gamma\) is
supported in a ball within the LTQO scale. Since \(\gamma\) is closed,
\(Q_\gamma\) has empty syndrome. {Assumption~\ref{ass:logarithmic-structure}}(ii) therefore makes it
a stabilizer up to a phase \(\omega_\gamma\), proving the first claim.

For the second claim, \(Q_\Psi\) has empty syndrome and hence commutes
with every stabilizer. Thus \(Q_\gamma Q_\Psi=Q_\Psi Q_\gamma\), and
the two orders give the same linking sign. Finally, every \graphedit{member of}
\(\mathcal B_\gamma\) has size at most \(R_N\). By
\graphedit{Lemma~\ref{lem:small-components-admissible}}, removing these \graphedit{boundary components} leaves \(b_D\)
unchanged.
\end{proof}
\paragraph{The small-polymer sum.}
For an ordered pair of polymers, write
\[
1+\eta(\Psi,\Psi')
:=
\begin{cases}
L(\Psi,\Psi'), & \Psi \text{ and } \Psi' \text{ are compatible},\\
0,             & \text{otherwise}.
\end{cases}
\]
Thus \(1+\eta\) combines the compatibility indicator \(h_0\) and the
linking sign. By Lemma~\ref{lem:small-polymer-factorization}, it is
symmetric whenever at least one of the two polymers is small.

Since \(\mathrm{Pol}_\beta=\mathrm{Pol}_{\rm sm}\sqcup
\mathrm{Pol}_{\rm lg}\), the expansion from the preceding subsection
reads
\[
Z_\beta
=\sum_{k\ge0}\frac{1}{k!}
  \int_{(\mathrm{Pol}_{\rm sm}\sqcup\mathrm{Pol}_{\rm lg})^k}
  \mathcal I_k(\Psi_1,\ldots,\Psi_k)
  \prod_{i=1}^k d\mu_\beta(\Psi_i),
\]
where, for a compatible family,
\[
\mathcal I_k(\Psi_1,\ldots,\Psi_k)
:=b_D\!\left(\bigcup_{i=1}^k\mathcal B_{\Psi_i}\right)
  \prod_{1\le i<j\le k}[1+\eta(\Psi_i,\Psi_j)]\,
  \operatorname{Tr}_{P\mathcal H}(P Q_{\Psi_k}\cdots Q_{\Psi_1}P).
\]
Set \(\mathcal I_0=\operatorname{Tr}(P)\).

Suppose that \(\ell\) of the \(k\) polymers are small, denoted by
\(\gamma_1,\ldots,\gamma_\ell\), and that the remaining \(m=k-\ell\)
are large, denoted by \(\underline\Psi=(\Psi_1,\ldots,\Psi_m)\).
We may list the small polymers first because the linking signs and
the ordered Pauli product together give the word of the merged history.
Thus the \(\binom{k}{\ell}\) choices of positions for the small polymers
give equal contributions, with prefactor
\(\binom{k}{\ell}/k!=1/(\ell!\,m!)\).

By Lemma~\ref{lem:small-polymer-factorization}, each small polymer
\(\gamma_i\) contributes a phase \(\omega_{\gamma_i}\) to the trace,
and removing its \graphedit{boundary components} leaves \(b_D\) unchanged. Hence
\[
\begin{aligned}
&\mathcal I_k(\gamma_1,\ldots,\gamma_\ell,\Psi_1,\ldots,\Psi_m)\\
&\quad=
\mathcal I_m(\Psi_1,\ldots,\Psi_m)
\prod_{i=1}^{\ell}
  \left(\omega_{\gamma_i}
        \prod_{a=1}^{m}[1+\eta(\gamma_i,\Psi_a)]\right)
\prod_{1\le i<j\le\ell}[1+\eta(\gamma_i,\gamma_j)].
\end{aligned}
\]
Hence, at fixed \(\underline\Psi\), we set
\[
d\nu_\beta^{\underline\Psi}(\gamma)
:=\omega_\gamma
  \prod_{a=1}^{m}[1+\eta(\gamma,\Psi_a)]\,d\mu_\beta(\gamma).
\]

At fixed \(\underline\Psi\), the sum over the small polymers has scalar
activity \(d\nu_\beta^{\underline\Psi}\) and symmetric pair factor
\(1+\eta\). We define its partition function by
\begin{equation}
\label{eq:small-polymer-partition-function}
Z_{\rm sm}(\underline\Psi)
:=\sum_{\ell\ge0}\frac{1}{\ell!}
  \int_{\mathrm{Pol}_{\rm sm}^{\,\ell}}
  \prod_{1\le i<j\le\ell}[1+\eta(\gamma_i,\gamma_j)]
  \prod_{i=1}^{\ell}d\nu_\beta^{\underline\Psi}(\gamma_i).
\end{equation}
Summing over the large polymers then gives
\begin{equation}
\label{eq:partition-function-large-polymers}
Z_\beta
=\sum_{m\ge0}\frac{1}{m!}
  \int_{\mathrm{Pol}_{\rm lg}^{\,m}}
  \mathcal I_m(\Psi_1,\ldots,\Psi_m)\,
  Z_{\rm sm}(\underline\Psi)
  \prod_{a=1}^{m}d\mu_\beta(\Psi_a).
\end{equation}
For the empty background, write \(Z_{\rm sm}:=Z_{\rm sm}(\emptyset)\).
The \(m=0\) term is then \(\operatorname{Tr}(P)Z_{\rm sm}\). We note that we can easyily extend this definition to allow $\underline{\Psi}$ to also contain small polymers. We will need this in later sections.

\section[The Koteck\'y--Preiss bound for small polymers]{\textcolor{black}{The Koteck\'y--Preiss bound for small polymers}}
\label{sec:small-polymer-kp}

{\color{black}Fix a family \(\underline\Psi\) of large polymers. Section~\ref{subsec:small-polymers-fixed-background} expresses \(Z_{\rm sm}(\underline\Psi)\) as the partition function of a gas of small polymers, with the background \(\underline\Psi\) entering only through their activities. We now verify the Koteck\'y--Preiss criterion for this gas, uniformly in \(\underline\Psi\). Once this criterion is established, it follows that
\[
    Z_{\rm sm}(\underline\Psi)
    = \exp\!\bigl(-F_{\rm sm}(\underline\Psi)\bigr),
\]
where \(-F_{\rm sm}(\underline\Psi)\) is a convergent sum over connected clusters of small polymers.}

{\color{black}The proof has two ingredients. In both, we mark a vertex or an edge of the history graph introduced in Definition~\ref{def:history-graph}.
\begin{itemize}
\item \textbf{Estimating polymers with a mark (Section~\ref{subsec:rooted-estimates}).}
We bound the total weight of polymers with a prescribed mark. Corollary~\ref{cor:rooted-marks} gives the two estimates used below: the weight of polymers that occupy a given check at a given time, or have a bulk insertion acting on a given qubit during a given time interval.
\item \textbf{Finding a mark when two polymers interact (Sections~\ref{subsec:negative-linking-mark}--\ref{subsec:kp-bound}).}
For incompatible polymers, a spacetime contact or two adjacent boundary components supply the mark directly. For compatible polymers, Section~\ref{subsec:negative-linking-mark} shows that a negative linking sign also forces a mark near the other polymer. In Section~\ref{subsec:kp-bound} we sum over the possible marks and apply the estimates of Section~\ref{subsec:rooted-estimates} to obtain the Koteck\'y--Preiss bound.
\end{itemize}}

\subsection{Rooted estimates}\label{subsec:rooted-estimates}

We fix a vertex \(v\) and bound the total weight of all polymers whose
history graph contains \(v\). We first bound the weight of a polymer
by a product of vertex and edge weights \textcolor{black}{(Lemma~\ref{lem:vertex-edge-weights})}. We then estimate the sum of
vertex weights at a prescribed check and use this estimate to sum the
graph toward \(v\).

The weight used in the Koteck\'y--Preiss bound is \(e^{a(\Psi)}\),
where
\[
a(\Psi):=\frac18\left(
  \int_0^\beta |S_\Psi(t)|\,dt+\sum_i\ell(Q_i)
\right).
\]
We retain an additional factor \(e^{sH_\Psi}\) to gain \(e^{-sh_N}\)
when we later restrict the integral to large polymers.

\begin{lemma}[Vertex and edge weights]
\label{lem:vertex-edge-weights}
Let \(s\ge0\), \(\lambda_0>0\), and \(\beta\ge4(s+\lambda_0)\).
Define the boundary and bulk vertex weights by
\[
b(S):=e^{-\lambda_0|S|},
\qquad
p(Q):=|v(Q)|\exp\!\left(
  \left(s+\tfrac18\right)\ell(Q)
  +\tfrac{s+\lambda_0}{2}|S(Q)|
\right).
\]
{\color{black}For every polymer \(\Psi\),
\[
 e^{a(\Psi)+sH_\Psi}|w(\Psi)|
 \le
 \prod_{S\in\mathcal B_\Psi}b(S)\,
 \prod_i p(Q_i)\,
 \prod_{e\in E(G_\Psi)}e^{-|I_e|/2}.
\]
}
\end{lemma}

\begin{proof}
Write
\[
\sigma_\Psi:=\int_0^\beta |S_\Psi(t)|\,dt,
\qquad
B_\Psi:=\sum_{S\in\mathcal B_\Psi}|S|=|S_\Psi(0)|.
\]
Expanding \(a(\Psi)\), \(H_\Psi\), and the activity gives
\[
e^{a(\Psi)+sH_\Psi}{\color{black}|w(\Psi)|}
=
e^{-7\sigma_\Psi/8}\,e^{sB_\Psi}
\prod_i\left(|v(Q_i)|e^{(s+1/8)\ell(Q_i)}\right).
\]

To extract the boundary weights from \(e^{sB_\Psi}\), consider a
check violated at time zero. If it stays violated throughout
\([0,\beta]\), it contributes \(\beta\) to \(\sigma_\Psi\).
Otherwise, it is flipped at least twice, since the history is closed.
Counting the initially violated checks in these two cases gives
\[
B_\Psi\le \frac{\sigma_\Psi}{\beta}
          +\frac12\sum_i |S(Q_i)|.
\]
Thus, with \(\lambda=s+\lambda_0\),
\[
e^{sB_\Psi}
=e^{-\lambda_0B_\Psi}e^{\lambda B_\Psi}
\le
\left(\prod_{S\in\mathcal B_\Psi}b(S)\right)
e^{\lambda\sigma_\Psi/\beta}
\prod_i e^{\lambda|S(Q_i)|/2}.
\]

For each insertion \(Q_i\), the last factor completes its weight
\(p(Q_i)\). The remaining energy factor satisfies
\[
e^{-(7/8-\lambda/\beta)\sigma_\Psi}
\le e^{-\sigma_\Psi/2}
=\prod_{e\in E(\graphedit{G}_\Psi)}e^{-|I_e|/2},
\]
since \(\beta\ge4\lambda\) and \(\sigma_\Psi\) is the sum of the
occupied edge lengths.
\end{proof}

\textcolor{black}{We next show that, for a prescribed check $x$, the vertex weights are summable with a small bound, both for boundary syndromes containing $x$ and for bulk insertions that flip $x$.}

\begin{lemma}[Vertex weights at a prescribed check]
\label{lem:vertex-label-sums}
There is a structural constant \(A_*\ge1\) such that, for every
check \(x\) and \(n\ge1\),
\[
\#\{S\in\mathcal S_{\rm in}:x\in S,\ |S|=n\}\le A_*^n.
\]
For every \(0<q\le1/6\), one can choose \(\lambda_0>0\) sufficiently
large and then \(\varepsilon_*>0\) sufficiently small, uniformly
in the system size, so that whenever
\(s\ge0\) and \(\varepsilon e^{(1+\Delta/2)s}\le\varepsilon_*\),
\[
\sup_{x\in X_{\rm chk}}
\sum_{\substack{S\in\mathcal S_{\rm in}\\x\in S}}
b(S)e^{|S|}
\le q,
\qquad
\sup_{x\in X_{\rm chk}}
\sum_{\substack{Q\in\mathcal Q\\x\in S(Q)}}
p(Q)e^{|S(Q)|}
\le q.
\]
\end{lemma}

\begin{proof}
We first count the indecomposable syndromes of size \(n\) containing
a prescribed check \(x\). By bounded degree, there is a structural
constant \(A_{\rm con}\) such that at most \(A_{\rm con}^n\)
connected sets of \(n\) checks contain \(x\). Indeed, a depth-first
traversal of a spanning tree visits the entire set in \(2(n-1)\)
steps starting at \(x\).

Now let \(S\in\mathcal S_{\rm in}\) contain \(x\), and list its
connected components with the component containing \(x\) first.
For prescribed component sizes \(n_1+\cdots+n_j=n\), the number
of possibilities is at most
\[
A_{\rm con}^{n_1}\prod_{i=2}^j N A_{\rm con}^{n_i}
=A_{\rm con}^n N^{j-1}.
\]
Here \(N\) bounds the number of choices of an initial check in
each further component. If \(j\ge2\), the componentwise syndrome
condition gives \(n_i>R_N\ge A_{\log}\log(N+2)\) for every \(i\).
Consequently,
\[
N^{j-1}\le
\exp\!\left(\frac{1}{A_{\log}}\sum_{i=2}^j n_i\right)
\le e^{n/A_{\log}}.
\]
For \(j=1\) the same bound is immediate. Summing over the
\(2^{n-1}\) ordered compositions of \(n\) proves the counting
estimate, for instance with \(A_*=2A_{\rm con}e^{1/A_{\log}}\).

The boundary label sum therefore satisfies
\[
\sup_x\sum_{\substack{S\in\mathcal S_{\rm in}\\x\in S}}
b(S)e^{|S|}
\le \sum_{n\ge1}\bigl(A_*e^{1-\lambda_0}\bigr)^n.
\]
Choose \(\lambda_0\) large enough that this sum is at most \(q\).

For the bulk label sum, a Pauli string flipping \(x\) acts on at
least one qubit in \(\operatorname{supp}(C_x)\). There are at most
\(\Delta\) choices for this qubit. By Lemma~\ref{lem:LDPC}, at most $C_0^h$ strings of carrier
size $h$ flip $x$, after absorbing the choice of qubit into the
structural constant $C_0$.
Using \(|v(Q)|\le\varepsilon^h\) and \(|S(Q)|\le\Delta h\), we get
\[
\sup_x\sum_{Q:\,x\in S(Q)}p(Q)e^{|S(Q)|}
\le
\sum_{h\ge1}
\left(
 C_0e^{1/8+\Delta(1+\lambda_0/2)}
 \,\varepsilon e^{(1+\Delta/2)s}
\right)^h.
\]
With \(\lambda_0\) fixed, choose \(\varepsilon_*\) small enough that
the last sum is at most \(q\) whenever
\(\varepsilon e^{(1+\Delta/2)s}\le\varepsilon_*\).
\end{proof}

\textcolor{black}{To sum over polymers containing a prescribed vertex \(v\), we introduce the measure that keeps \(v\) fixed while the rest of the polymer varies.}

\begin{definition}[Polymer measure with a fixed vertex]
\label{def:fixed-polymer-measure}
For a boundary vertex \(v=S\in\mathcal S_{\rm in}\), let \(d_v\Psi\)
be \(d\Psi\) restricted to polymers with \(S\in\mathcal B_\Psi\).
For a bulk vertex \(v=(Q_0,t_0)\), mark an occurrence of \(Q_0\)
and \textcolor{black}{factor the measure for that choice as}
\[
d\Psi=d_v\Psi\,dt_0,
\]
where \(t_0\) is the time of the marked insertion. Thus \(d_v\Psi\)
sums over the position of the marked insertion in the ordered list
and integrates the remaining bulk times.
{\color{black}For either type of vertex, write \(d_v|\Psi|:=|w(\Psi)|\,d_v\Psi\).}
\end{definition}

\textcolor{black}{We now use these bounds to sum a spanning tree from its leaves toward a fixed vertex $v$, giving a bound on the total weight of polymers containing $v$.}

\begin{lemma}[Contraction toward a fixed vertex]
\label{lem:fixed-root-contraction}
Assume the label bounds of Lemma~\ref{lem:vertex-label-sums} with
\(0<q\le 1/6\) {\color{black}and suppose \(\beta\ge4(s+\lambda_0)\). Then for every fixed vertex \(v\),}
\[
\int_{\Psi:\,v\in V(\graphedit{G}_\Psi)}
  e^{a(\Psi)+sH_\Psi}\,d_v|\Psi|
\le
\begin{cases}
b(S)e^{|S|},        & v=S,\\[2pt]
p(Q_0)e^{|S(Q_0)|}, & v=(Q_0,t_0).
\end{cases}
\]
\end{lemma}

\begin{proof}
Fix the root \(v\). For every polymer \(\Psi\) containing \(v\),
choose a spanning tree \(T_\Psi\) of \(\graphedit{G}_\Psi\) rooted at \(v\).
In the bound of Lemma~\ref{lem:vertex-edge-weights}, we may drop
the weights of the edges outside \(T_\Psi\), since each is at most
one. The tree still contains all boundary labels and all bulk
insertions with their times, which together determine \(\Psi\).


We bound the contribution of polymers for which \(T_\Psi\) has
height at most \(h\) by summing over all rooted trees of height at
most \(h\), retaining only the attachment conditions along their
edges. Denote this tree sum by \(T_h(v)\), with the weight of the
fixed root omitted.

Let \(A(v)\) be the set of attachment checks at \(v\), so that
\(A(Q,t)=S(Q)\), \(A(S)=S\), and \(k(v)=|A(v)|\). For
\(x\in A(v)\), write \(B_{h,x}(v)\) for the total weight of one
branch attached to \(v\) through \(x\). Such a branch consists of
the edge to a child \(w\), the child itself, and a tree of height
at most \(h\) rooted at \(w\). Cutting a tree at its root therefore
gives the recursion
\[
T_0(v)=1,\qquad
T_{h+1}(v)
=\sum_{d=0}^{\infty}\frac{1}{d!}
  \left(\sum_{x\in A(v)}B_{h,x}(v)\right)^d.
\]
Here \(d\) is the number of children of \(v\), and \(1/d!\)
accounts for the ordering of the \(d\) branches in the product.

We prove \(T_h(v)\le e^{k(v)}\) by induction on \(h\). The bound
holds at height zero. Suppose it holds at height \(h\) for every
root. We first estimate \(B_{h,x}(v)\) for one fixed attachment
check \(x\).

If \(v=(Q,t)\) is a bulk vertex, the child is either a bulk
insertion flipping \(x\) or a \graphedit{boundary component} containing \(x\).
Thus
\[
\begin{aligned}
B_{h,x}(Q,t)
={}&\int_0^\beta e^{-|t-t'|/2}
    \sum_{Q':\,x\in S(Q')}p(Q')\,T_h(Q',t')\,dt'\\
 &+\bigl(e^{-t/2}+e^{-(\beta-t)/2}\bigr)
    \sum_{S'\ni x}b(S')\,T_h(S').
\end{aligned}
\]
For the bulk child, the induction hypothesis and
Lemma~\ref{lem:vertex-label-sums} give
\[
\sum_{Q':\,x\in S(Q')}p(Q')\,T_h(Q',t')
\le \sum_{Q':\,x\in S(Q')}p(Q')e^{|S(Q')|}
\le q.
\]
The same argument bounds the boundary label sum by \(q\).
The two terms in the boundary factor correspond to attachment at
\(0\) and at \(\beta\). We obtain
\[
B_{h,x}(Q,t)
\le q\int_0^\beta e^{-|t-t'|/2}\,dt'
   +q\bigl(e^{-t/2}+e^{-(\beta-t)/2}\bigr)
\le 4q+2q=6q.
\]

If \(v=S\) is a boundary vertex, the child is a bulk insertion
flipping \(x\). Summing its label as above and integrating its time
over the two possible boundary attachments gives
\[
B_{h,x}(S)
\le q\int_0^\beta
   \bigl(e^{-t'/2}+e^{-(\beta-t')/2}\bigr)\,dt'
\le 4q.
\]
Hence \(B_{h,x}(v)\le6q\) for either type of parent. Summing over
the \(k(v)\) attachment checks and applying the recursion yields
\[
T_{h+1}(v)
\le \sum_{d=0}^{\infty}\frac{(6q\,k(v))^d}{d!}
=e^{6q\,k(v)}
\le e^{k(v)},
\]
since \(q\le1/6\). This closes the induction. {\color{black}Since the tree weights are nonnegative and every finite tree has finite height, letting \(h\to\infty\) bounds the sum over all finite trees rooted at \(v\) by \(e^{k(v)}\).}

Finally, restoring the weight of the fixed root gives
\(b(S)e^{|S|}\) for \(v=S\) and \(p(Q_0)e^{|S(Q_0)|}\) for
\(v=(Q_0,t_0)\). In the bulk case \(t_0\) remains fixed throughout,
as required by \(d_v\Psi\).
\end{proof}

\textcolor{black}{The following two estimates are the only results from this subsection needed in the proof of the Koteck\'y--Preiss bound.}

\begin{corollary}[Occupation and insertion estimates]
\label{cor:rooted-marks}
Under the hypotheses of Lemma~\ref{lem:fixed-root-contraction}, choose
\(\varepsilon_*\) sufficiently small. For every check \(x\) and every
\(t\in[0,\beta]\),
\[
\int_{\mathrm{Pol}_\beta}
  \mathbf 1_{\{x\in S_\Psi(t)\}}\,
  e^{a(\Psi)+sH_\Psi}\,d|\Psi|
\le q+4q^2\le 2q.
\]
For every qubit \(u\) and every interval \(J\subset[0,\beta]\),
\[
\int_{\mathrm{Pol}_\beta}
  \left(\sum_{i:\,t_i\in J}
    \mathbf 1_{\{u\in\operatorname{supp}(Q_i)\}}\right)
  e^{a(\Psi)+sH_\Psi}\,d|\Psi|
\le q|J|.
\]
Consequently, the same integral counting insertions that flip a
prescribed check \(x\) is bounded by \(\Delta q|J|\).
\end{corollary}

\begin{proof}
\emph{Occupation at a fixed time.}
First consider polymers with \(x\in S_\Psi(0)\). Each has a boundary
vertex \(S\) containing \(x\). Fixing this vertex and summing over its
label gives, by Lemmas~\ref{lem:fixed-root-contraction}
and~\ref{lem:vertex-label-sums},
\[
\int_{\mathrm{Pol}_\beta}
  \mathbf 1_{\{x\in S_\Psi(0)\}}\,
  e^{a(\Psi)+sH_\Psi}\,d|\Psi|
\le \sum_{S\ni x} b(S)e^{|S|}
\le q.
\]

It remains to consider \(x\notin S_\Psi(0)\) and \(x\in S_\Psi(t)\).
Since \(\Psi\) is closed, \(x\) is also unoccupied at \(\beta\).
The occupied interval containing \(t\) therefore has two bulk
endpoints \(v_-=(Q_-,t_-)\) and \(v_+=(Q_+,t_+)\), both of which
flip \(x\).

Choose a spanning tree containing this occupied edge. Cutting the
edge leaves two trees rooted at \(v_-\) and \(v_+\). By
Lemma~\ref{lem:vertex-edge-weights}, we may drop the edges outside
the spanning tree. We can then sum the two rooted trees independently
for an upper bound. At each endpoint, summing the root label together
with its tree costs at most
\[
\sum_{Q:\,x\in S(Q)}p(Q)e^{|S(Q)|}\le q.
\]
The cut edge retains its weight \(e^{-(t_+-t_-)/2}\). Integrating
its endpoints on either side of \(t\) gives
\[
q^2\int_0^t\!\!dt_-\int_t^\beta\!\!dt_+\,
       e^{-(t_+-t_-)/2}
=
q^2
\left(\int_0^t e^{-(t-t_-)/2}\,dt_-\right)
\left(\int_t^\beta e^{-(t_+-t)/2}\,dt_+\right)
\le 4q^2.
\]
Adding the boundary contribution proves the first estimate.

\emph{Insertions during an interval.}
The carrier count in the proof of Lemma~\ref{lem:vertex-label-sums}
also applies at a prescribed qubit \(u\). Indeed, every label \(Q\)
acting on \(u\) has a connected carrier containing \(u\), and there
are at most \(C_0^h\) such labels of carrier size \(h\). The same
geometric series therefore gives, for \(\varepsilon_*\) sufficiently
small,
\[
\sum_{Q:\,u\in\operatorname{supp}(Q)}p(Q)e^{|S(Q)|}\le q.
\]
Mark one insertion \((Q,t_0)\) acting on \(u\). By the definition of
the fixed-vertex measure, integrating \(t_0\) over \(J\) counts each
such insertion once. Lemma~\ref{lem:fixed-root-contraction} thus
bounds the integral by
\[
\int_J\sum_{Q:\,u\in\operatorname{supp}(Q)}
       p(Q)e^{|S(Q)|}\,dt_0
\le q|J|.
\]
Finally, any insertion that flips \(x\) acts on at least one qubit
in \(\operatorname{supp}(C_x)\). Summing the qubit estimate over
these at most \(\Delta\) qubits gives \(\Delta q|J|\).
\end{proof}

\subsection{A negative linking sign gives a mark}
\label{subsec:negative-linking-mark}

{\color{black}Fix a reference polymer \(\Psi\) and a small polymer \(\gamma\) compatible with it. We show that if \(L(\gamma,\Psi)=-1\), then \(\gamma\) carries one of the two marks estimated in Corollary~\ref{cor:rooted-marks}. Either \(\gamma\) occupies a check near a bulk insertion of \(\Psi\), or \(\gamma\) has a bulk insertion near a check of \(\Psi\) while that check is occupied. In both cases the distance is at most \(C_{\rm loc}H_\gamma\).}

{\color{black}Write \((Q_i,t_i)_{i=1}^n\) for the bulk insertions of \(\gamma\) and
\((Q'_j,t'_j)_{j=1}^m\) for those of \(\Psi\).}

\begin{lemma}[Localization of the linking sign]
\label{lem:linking-mark}
{\color{black}Let \(\gamma\) and \(\Psi\) be as above.}
If \(L(\gamma,\Psi)=-1\), at least one of the following holds for a
structural constant \(C_{\rm loc}\).
\begin{enumerate}
\item {\color{black}There is a bulk insertion \((Q'_j,t'_j)\) of \(\Psi\) with the following property.
\begin{enumerate}[label=\textup{(\alph*)}]
\item If \(\gamma\) is a bulk polymer (\(\mathcal B_\gamma=\emptyset\)), then there is an excited check \(x\in S_\gamma(t'_j)\) and a qubit \(z\in\operatorname{supp}(Q'_j)\) with \(d_G(x,z)\le C_{\rm loc}H_\gamma\).
\item If \(\gamma\) meets the temporal boundary (\(\mathcal B_\gamma\ne\emptyset\)), then there is a check \(x\in S_\gamma(0)\) and a qubit \(z\in\operatorname{supp}(Q'_j)\) with \(d_G(x,z)\le C_{\rm loc}H_\gamma\).
\end{enumerate}}
\item {\color{black}\(n\ge1\), and for every qubit \(u_*\in\operatorname{supp}(Q_n)\), there is a check \(x\in S_\Psi(t_n)\) such that \(d_G(u_*,x)\le C_{\rm loc}H_\gamma\).}
\end{enumerate}
\end{lemma}

In the first alternative, \(\gamma\) has an occupation mark at time
\(t'_j\) or at time zero. In the second, \(t_n\) lies in an occupied
interval of \(\Psi\) at \(x\), so \(Q_n\) gives a qubit-insertion
mark during that interval. Corollary~\ref{cor:rooted-marks} bounds
the weight of small polymers carrying either mark.

\begin{proof}
{\color{black}
Write \(\chi(X,Y)\) for the sign in \(XY=\chi(X,Y)YX\).
By Lemma~\ref{lem:small-polymer-factorization}, we may compute the linking sign by grouping the merged word as \(Q_\gamma Q_\Psi\).
Order the boundary factors at time zero with \(Q_{\mathcal B_\Psi}\) acting first. Reordering them gives the same sign at \(\beta\), so the two signs cancel.
In moving each \(Q'_j\) earlier, it crosses \(Q_{\mathcal B_\gamma}\) and every \(Q_i\) with \(t_i<t'_j\).
The only other sign comes from moving \(Q_{\mathcal B_\Psi}^\dagger\) past \(Q_\gamma\), which differs from \(Q_n\cdots Q_1\) only by a phase.

For \(n\ge1\), every \(Q'_j\) after \(t_n\) crosses the entire product \(Q_n\cdots Q_1\).
This product has empty syndrome since \(\gamma\) is closed. For any \(u_*\in\operatorname{supp}(Q_n)\), its support lies within distance \((2K_1+1)H_\gamma\le R_N/2\) of \(u_*\) by the diameter bound in Lemma~\ref{lem:small-polymer-factorization}, and its weight is at most \(\sum_i\ell(Q_i)\le H_\gamma<R_N\).
Thus Assumption~\ref{ass:logarithmic-structure}(ii) expresses it, up to phase, as a product of checks indexed by a set \(D\) within distance \(C_{\rm loc}H_\gamma\) of \(u_*\), for a structural constant \(C_{\rm loc}\).
Each of these checks contributes a minus sign for each flip after \(t_n\) and for each violation at the final boundary. Reading the closed history of \(\Psi\) backwards, their combined parity is precisely \(|D\cap S_\Psi(t_n)|\) modulo two. Hence
\[
L(\gamma,\Psi)=
\prod_j\chi(Q_{\mathcal B_\gamma},Q'_j)
\prod_{i,j:\,t_i<t'_j<t_n}\chi(Q_i,Q'_j)
\;(-1)^{|D\cap S_\Psi(t_n)|}.
\]
If \(n=0\), only the first product occurs.

A minus sign in the first product requires a nonempty boundary collection and a qubit shared by \(Q'_j\) and \(Q_{\mathcal B_\gamma}\). The diameter bound places this qubit within \(C_{\rm loc}H_\gamma\) of a check in \(S_\gamma(0)\), giving (1b).
A minus sign in the second product likewise gives a qubit shared by \(Q'_j\) and \(Q_i\). If \(\gamma\) meets the boundary, the same diameter bound gives (1b). If \(\gamma\) is a bulk polymer, \(t_i<t'_j<t_n\) puts \(t'_j\) between two successive insertions of \(\gamma\). Some occupied edge must cross this gap, since the history graph is connected. Its check lies in \(S_\gamma(t'_j)\) and is within \(C_{\rm loc}H_\gamma\) of the shared qubit, giving (1a).
Finally, a minus sign in the last factor gives a check in \(D\cap S_\Psi(t_n)\), hence (2). If the linking sign is negative, at least one of these cases occurs.}
\end{proof}

\subsection{The Koteck\'y--Preiss bound}
\label{subsec:kp-bound}

Fix a background \(\underline\Psi=(\Psi_1,\ldots,\Psi_m)\) of large
polymers and a reference polymer \(\Psi\).

\begin{lemma}[Small-polymer KP bound]\label{lem:small-polymer-kp}
There are structural constants \(\theta\ge0\) and \(q_0>0\) such that,
whenever the rooted estimates of \graphedit{Section~\ref{subsec:rooted-estimates}} hold with
\(\beta\ge1\), \(s\ge\theta\), and \(q\le q_0\), we have
\[
\int_{\mathrm{Pol}_{\rm sm}}
  |\eta(\Psi,\gamma)|\,e^{a(\gamma)}
  \bigl|d\nu_\beta^{\underline\Psi}(\gamma)\bigr|
\le a(\Psi)
\]
for every background \(\underline\Psi\) and every reference polymer
\(\Psi\).
\end{lemma}

For \(\Psi\in\mathrm{Pol}_{\rm sm}\), this is the \graphedit{pair-interaction form of the KP criterion~\cite{KoteckyPreiss1986,Ueltschi2004,PoghosyanUeltschi2009}} for
\(Z_{\rm sm}(\underline\Psi)\). We will use the same estimate for
\(\Psi\in\mathrm{Pol}_{\rm lg}\) to bound the change in
\(\log Z_{\rm sm}(\underline\Psi)\) when \(\Psi\) is added to the
background. We also need  to allow $\underline \Psi$ to contain small polymers, for later sections.

\begin{proof}
Since each background factor satisfies
\(\lvert1+\eta(\gamma,\Psi_a)\rvert\le1\), we have
\(\lvert d\nu_\beta^{\underline\Psi}(\gamma)\rvert
  \le\lvert d\mu_\beta(\gamma)\rvert\).
It therefore suffices to prove the estimate for the empty background.

Write the bulk insertions of \(\Psi\) as \((Q'_j,t_j)\), and let
\(\mathcal I_\Psi\) be the set of pairs \((x,I)\) for which \(I\)
is a maximal occupied interval of \(\Psi\) at the check \(x\). Then
\[
\sigma_\Psi:=\int_0^\beta |S_\Psi(t)|\,dt
=\sum_{(x,I)\in\mathcal I_\Psi}|I|,
\qquad
m_\Psi:=\sum_j\ell(Q'_j).
\]
We bound the two ways in which \(\eta(\Psi,\gamma)\) can be nonzero.

\emph{Incompatible polymers.}
Fix \((x,I)\in\mathcal I_\Psi\), and let \(l\) be the left endpoint
of \(I\). If \(\gamma\) occupies \(x\) during \(I\), then either
\(x\in S_\gamma(l)\) or a bulk insertion of \(\gamma\) flips \(x\)
during \(I\). By the rooted estimates, these events have total
integrated weight at most \(Cq(1+|I|)\).

If two \graphedit{boundary components} overlap or are adjacent, then
\(S_\gamma(0)\) contains a check in the closed neighbourhood of
\(S_\Psi(0)\). By bounded degree and the rooted estimate at time
zero, this costs at most \(Cq|S_\Psi(0)|\). Each check in
\(S_\Psi(0)\) starts an occupied interval, so this cost is already
bounded by \(Cq|\mathcal I_\Psi|\). Coincidences with a fixed bulk
insertion time have measure zero. Thus incompatible polymers
contribute at most
\[
Cq\sum_{(x,I)\in\mathcal I_\Psi}(1+|I|).
\]

\emph{Compatible polymers with negative linking sign.}
Since \(\gamma\) is small, \(L(\Psi,\gamma)=L(\gamma,\Psi)\), and
\graphedit{Lemma~\ref{lem:linking-mark}} gives two possible marks. In both cases the mark lies
within distance \(C_{\rm loc}H_\gamma\) of a prescribed site.
Choose \(\rho>0\) so that
\(K_\rho:=\sup_z\sum_{y\in G}e^{-\rho d_G(z,y)}<\infty\)
uniformly in the system size, and set \(\theta=\rho C_{\rm loc}\).
Then
\[
\mathbf 1_{\{d_G(z,y)\le C_{\rm loc}H_\gamma\}}
\le e^{\theta H_\gamma}e^{-\rho d_G(z,y)}.
\]
Since \(s\ge\theta\), the rooted estimates absorb the first factor.
Summing over the location \(y\) of the mark costs at most \(K_\rho\).

In the first case, a reference insertion \(Q'_j\) acts on a qubit
near a check occupied by \(\gamma\) at time \(t_j\) or at time zero.
For each qubit in \(\operatorname{supp}(Q'_j)\), the two fixed-time
estimates cost at most \(Cq\) after summing over the check. Summing
over the reference insertions gives
\[
Cq\sum_j|\operatorname{supp}(Q'_j)|\le Cq\,m_\Psi.
\]
In the second case, the last insertion of \(\gamma\) occurs during
some \((x,I)\in\mathcal I_\Psi\) and acts on a qubit near \(x\).
Counting all such insertions gives an upper bound. The rooted
insertion estimate costs at most \(Cq|I|\) after summing over the
qubit, so this case contributes at most \(Cq\sigma_\Psi\).

Combining the estimates and using \(|\eta|=1\) for incompatibility
and \(|\eta|=2\) for negative linking of compatible polymers gives
\[
\int_{\mathrm{Pol}_{\rm sm}}
  |\eta(\Psi,\gamma)|\,e^{a(\gamma)}\,|d\mu_\beta(\gamma)|
\le Cq\bigl(|\mathcal I_\Psi|+\sigma_\Psi+m_\Psi\bigr).
\]

It remains to count the occupied intervals. An interval that spans
\([0,\beta]\) contributes \(\beta\) to \(\sigma_\Psi\). Every other
interval has a bulk endpoint at an insertion that flips its check.
For each check flipped by \(Q'_j\), exactly one occupied interval at
that check has an endpoint at \(t_j\). Hence
\[
|\mathcal I_\Psi|
\le \frac{\sigma_\Psi}{\beta}+\sum_j|S(Q'_j)|
\le \sigma_\Psi+\Delta m_\Psi,
\]
where we used \(\beta\ge1\). The integral is therefore at most
\(C'q(\sigma_\Psi+m_\Psi)\). Choosing \(q_0\) so that
\(C'q_0\le1/8\) gives the claimed bound
\(a(\Psi)=(\sigma_\Psi+m_\Psi)/8\).
\end{proof}

\section[Large polymers and bounds on observables]{\textcolor{black}{Large polymers and bounds on observables}}
\label{sec:proof-large-component-bound}

\textcolor{black}{We first use the convergent expansion for the small polymers to bound the contribution of large polymers to the partition function (Lemma~\ref{lem:large-polymer-contribution}). We then mark a polymer to estimate the probability of a large syndrome component (Theorem~\ref{thm:large-component-bound}), the change in local expectations under perturbation (Proposition~\ref{prop:local-observables}(i)), and the decay of correlations (Proposition~\ref{prop:local-observables}(ii)).}

\subsection{The contribution of large polymers}

\graphedit{For each fixed background $\underline\Psi$ of large polymers,
Lemma~\ref{lem:small-polymer-kp} verifies the convergence criterion of
Ueltschi's Theorem~1~\cite{Ueltschi2004}. We use both its expansion of
$\log Z_{\rm sm}(\underline\Psi)$ and its bound on the sum over clusters
containing a prescribed small polymer.}

Let \(d_P:=\operatorname{Tr}(P)\). For a fixed background
\(\underline\Psi=(\Psi_1,\ldots,\Psi_m)\) of large polymers, write
\[
Z_{\rm sm}(\underline\Psi)=e^{-F_{\rm sm}(\underline\Psi)},
\qquad
Z_{\rm sm}=Z_{\rm sm}(\emptyset),
\]
where \(-F_{\rm sm}(\underline\Psi)\) is the convergent connected
cluster series. We first bound how much the background can change
this series.

Adding a large polymer \(\Psi\) to \(\underline\Psi\) multiplies each
small-polymer activity by \(1+\eta(\gamma,\Psi)\). For a cluster
\((\gamma_1,\ldots,\gamma_\ell)\), telescoping the product and using
\(\lvert1+\eta\rvert\le1\) gives
\[
\left|\prod_{i=1}^{\ell}\bigl[1+\eta(\gamma_i,\Psi)\bigr]-1\right|
\le \sum_{i=1}^{\ell}|\eta(\gamma_i,\Psi)|.
\]
Each summand marks one small polymer \(\gamma\) in the cluster.
For fixed \(\gamma\), the rooted cluster bound sums the remaining
polymers at a cost of at most \(e^{a(\gamma)}\). Since
\(\eta(\gamma,\Psi)=\eta(\Psi,\gamma)\), the KP bound in the
background \(\underline\Psi\) gives
\[
\bigl|F_{\rm sm}(\underline\Psi,\Psi)-F_{\rm sm}(\underline\Psi)\bigr|
\le
\int_{\mathrm{Pol}_{\rm sm}}
  |\eta(\Psi,\gamma)|\,e^{a(\gamma)}
  \bigl|d\nu_\beta^{\underline\Psi}(\gamma)\bigr|
\le a(\Psi).
\]
For later, we also allow $\underline \Psi$ to contain smaller polymers. Adding the background polymers one at a time and exponentiating yields
\[
\left|\frac{Z_{\rm sm}(\underline\Psi)}{Z_{\rm sm}}\right|
\le \prod_{a=1}^{m}e^{a(\Psi_a)}.
\]

\begin{lemma}[Contribution of large polymers]
\label{lem:large-polymer-contribution}
Define the weighted mass of a single large polymer by
\[
M_\beta:=\int_{\mathrm{Pol}_{\rm lg}}e^{a(\Psi)}\,d|\Psi|.
\]
Under the hypotheses of Lemma~\ref{lem:small-polymer-kp},
\[
\left|\frac{Z_\beta}{d_P Z_{\rm sm}}-1\right|
\le e^{M_\beta}-1.
\]
Moreover, for every \(s\ge\theta\) satisfying the hypotheses of
Corollary~\ref{cor:rooted-marks},
\[
M_\beta
\le q\bigl(N+\beta|X_{\rm spin}|\bigr)e^{-s h_N}
\le qN(1+\Delta\beta)e^{-s {\color{black}h_N}}.
\]
\end{lemma}

\begin{proof}
The empty background contributes \(d_P Z_{\rm sm}\) to \(Z_\beta\).
For a nonempty background \(\underline\Psi\), the boundary selector
and all pair factors in \(\mathcal I_m(\underline\Psi)\) have modulus
at most one. The ordered Pauli word has norm at most one after
compression to \(P\mathcal H\), so its trace has modulus at most
\(d_P\). Thus \(|\mathcal I_m(\underline\Psi)|\le d_P\).
Using the bound on \(Z_{\rm sm}(\underline\Psi)/Z_{\rm sm}\) in the
expansion over large polymers gives
\[
\begin{aligned}
\left|\frac{Z_\beta}{d_P Z_{\rm sm}}-1\right|
&\le
\sum_{m\ge1}\frac{1}{m!}
\int_{\mathrm{Pol}_{\rm lg}^{\,m}}
   \prod_{a=1}^{m}\bigl(e^{a(\Psi_a)}\,d|\Psi_a|\bigr) \\
&=\sum_{m\ge1}\frac{M_\beta^m}{m!}
=e^{M_\beta}-1.
\end{aligned}
\]

To estimate \(M_\beta\), use \(H_\Psi>h_N\) for every large polymer.
Then
\[
M_\beta
\le e^{-s h_N}
   \int_{\mathrm{Pol}_\beta}e^{a(\Psi)+sH_\Psi}\,d|\Psi|.
\]
Every polymer has at least one initially violated check or one bulk
insertion acting on a qubit. Writing its bulk insertions as
\((Q'_j,t_j)\) and summing over these marks gives
\[
\begin{aligned}
\int_{\mathrm{Pol}_\beta}e^{a(\Psi)+sH_\Psi}\,d|\Psi|
&\le
\sum_{x\in X_{\rm chk}}
\int_{\mathrm{Pol}_\beta}
  \mathbf 1_{\{x\in S_\Psi(0)\}}\,
  e^{a(\Psi)+sH_\Psi}\,d|\Psi| \\
&\quad+
\sum_{u\in X_{\rm spin}}
\int_{\mathrm{Pol}_\beta}
  \left(\sum_j\mathbf 1_{\{u\in\operatorname{supp}(Q'_j)\}}\right)
  e^{a(\Psi)+sH_\Psi}\,d|\Psi| \\
&\le qN+q\beta|X_{\rm spin}|.
\end{aligned}
\]
The last inequality uses the time-zero bound \(q\) from the proof of
Corollary~\ref{cor:rooted-marks} and its qubit-insertion estimate
with \(J=(0,\beta)\). Since \(|X_{\rm spin}|\le\Delta N\), the claimed bound on \(M_\beta\) follows.
\end{proof}

The largest \(s\) allowed by the rooted estimates is
\[
s_*=\min\left\{
  \frac{\beta}{4}-\lambda_0,\,
  \frac{\log(\varepsilon_*/\varepsilon)}{1+\Delta/2}
\right\}.
\]
For \(\beta\ge1\) and \(s_*\ge\theta\), we may therefore use
\(M_\beta\le M\), where
\[
M:=qN(1+\Delta\beta)\exp\!\bigl(-{\color{black}h_N} s_*\bigr).
\]
If \(M<\log 2\), the reverse triangle inequality gives
\[
\frac{Z_\beta}{d_P|Z_{\rm sm}|}\ge 2-e^M>0.
\]

\subsection{Marked polymers and local observables}
\label{subsec:marked-polymers-and-observables}

{\color{black}For an observable $O$, write
\[
  Z_\beta[O]
  := \operatorname{Tr}(e^{-\beta H}O),
  \qquad
  Z_\beta=Z_\beta[I],
  \qquad
  \langle O\rangle_\beta=\frac{Z_\beta[O]}{Z_\beta}.
\]
For Theorem~\ref{thm:large-component-bound}, the observable of interest
is $O=I-P_r$, since $\delta_r=Z_\beta[I-P_r]/Z_\beta$.}

\subsubsection{One marked polymer}
\label{sec:one-marked-polymer}

In the polymer expansion for $Z_\beta$, fix one polymer $\Psi_*$ and
integrate over all the others. \graphedit{Writing $I_k$ for the integrand in Section~\ref{subsec:polymer-decomposition} with respect to the product of the $k$ activities, we obtain}
\begin{equation}
 \mathcal R_\beta(\Psi_*)
 :=\sum_{n\geq0}\frac{1}{n!}
 \int_{\mathrm{Pol}_\beta^n}
 I_{n+1}(\Psi_*,\Psi_1,\ldots,\Psi_n)
 \prod_{i=1}^n d\mu_\beta(\Psi_i).
 \label{eq:one-mark-remainder}
\end{equation}
The boundary selector, linking signs and ordered Pauli trace in $I_{n+1}$
are evaluated on the whole family. The factor $1/n!$ accounts for
relabellings of the $n$ remaining polymers.

\begin{lemma}[One marked polymer]\label{lem:one-marked-polymer}
Assume the small-polymer Koteck\'y--Preiss bound. For every reference
polymer $\Psi_*$ to which it applies,
\begin{equation}
 \frac{|\mathcal R_\beta(\Psi_*)|}{d_P|Z_{\rm sm}|}
 \leq e^{M_\beta}e^{a(\Psi_*)}.
 \label{eq:one-mark-uniform}
\end{equation}
Consequently, if $M_\beta<\log 2$ and $d\nu$ is a marked activity with
$\int e^{a(\Psi_*)}|d\nu(\Psi_*)|<\infty$, then
\begin{equation}
 \left|\frac{1}{Z_\beta}\int\mathcal R_\beta(\Psi_*)\,d\nu(\Psi_*)\right|
 \leq\frac{e^{M_\beta}}{2-e^{M_\beta}}
      \int e^{a(\Psi_*)}|d\nu(\Psi_*)|.
 \label{eq:one-mark-normalized-integral}
\end{equation}
\end{lemma}

\begin{proof}
Fix the list $\underline\Psi=(\Psi_1,\ldots,\Psi_m)$ of remaining large
polymers. Summing over the small polymers gives
\[
 \mathcal R_\beta(\Psi_*)=
 \sum_{m\geq0}\frac{1}{m!}\int_{\mathrm{Pol}_{\rm lg}^m}
 I_{m+1}(\Psi_*,\underline\Psi)\,
 Z_{\rm sm}(\Psi_*,\underline\Psi)
 \prod_{j=1}^m d\mu_\beta(\Psi_j).
\]
For fixed $\Psi_*$ the dressing estimate bounds
$|Z_{\rm sm}(\Psi_*,\underline\Psi)/Z_{\rm sm}|$ by
$e^{a(\Psi_*)}\prod_j e^{a(\Psi_j)}$, and $|I_{m+1}|\leq d_P$.
The integrals over the remaining large polymers give
$\sum_{m\geq0}M_\beta^m/m!=e^{M_\beta}$, proving \eqref{eq:one-mark-uniform}.
Integration against $d\nu$ and the lower bound
$|Z_\beta|\geq d_P|Z_{\rm sm}|(2-e^{M_\beta})$ give
\eqref{eq:one-mark-normalized-integral}.
\end{proof}

\subsubsection{Marking a large boundary component}
\label{sec:one-mark-boundary}

Fix an integer $r\geq0$ and put $k=r+1$. For an admissible syndrome $S$,
let $n_r(S)$ be the number of its connected components containing at
least $k$ checks. Define the counting operator
\[
 N_r:=\sum_{S\in\mathcal S}n_r(S)P_S.
\]
Recall that $P_r$ projects onto syndromes whose components all have
size at most $r$. On every syndrome sector selected by $1-P_r$,
the eigenvalue of $N_r$ is at least one. Thus
\[
 1-P_r\leq N_r,\qquad
 \delta_r=\langle 1-P_r\rangle_\beta\leq\langle N_r\rangle_\beta.
\]
Write $n_r(\Psi):=n_r(S_\Psi(0))$. In a compatible family the initial
syndromes are disjoint and nonadjacent. Each connected component of
their union therefore belongs to a unique polymer, and
\[
 n_r\!\left(\bigsqcup_{i=1}^m S_{\Psi_i}(0)\right)
 =\sum_{i=1}^m n_r(\Psi_i).
\]
Inserting $N_r$ multiplies each history by $\sum_i n_r(\Psi_i)$.
All $m$ summands give the same integral because the linking signs and
ordered Pauli word together are invariant under relabelling. Moving the
chosen polymer to the first position changes $1/m!$ to $1/(m-1)!$, so

\begin{equation}
 \operatorname{Tr}(N_r e^{-\beta H})
 =\int_{\mathrm{Pol}_\beta} n_r(\Psi_*)\,\mathcal R_\beta(\Psi_*)\,
 d\mu_\beta(\Psi_*).
 \label{eq:one-mark-boundary-trace}
\end{equation}

\begin{lemma}[Marked boundary component]\label{lem:one-mark-boundary}
Under the hypotheses of Lemma~\ref{lem:one-marked-polymer}, if
$M_\beta<\log 2$, then for every $s\geq\theta$ allowed by the rooted
occupation estimates,
\[
 \delta_r\leq\langle N_r\rangle_\beta
 \leq\frac{e^{M_\beta}}{2-e^{M_\beta}}\,
      \frac{qN}{r+1}\,e^{-s(r+1)}.
\]
\end{lemma}

\begin{proof}
Apply \eqref{eq:one-mark-normalized-integral} to
\eqref{eq:one-mark-boundary-trace} with
$d\nu(\Psi)=n_r(\Psi)d\mu_\beta(\Psi)$. It remains to bound the marked integral.

The counted components are disjoint, so $k n_r(\Psi)\leq |S_\Psi(0)|$.
If $n_r(\Psi)>0$, then $H_\Psi\geq |S_\Psi(0)|\geq k$. Hence
\[
 \int_{\mathrm{Pol}_\beta} n_r(\Psi)e^{a(\Psi)}\,|d\mu_\beta(\Psi)|
 \leq \frac{e^{-sk}}{k}\sum_{x\in X_{\rm chk}}
 \int_{\mathrm{Pol}_\beta} \mathbf 1_{\{x\in S_\Psi(0)\}}
 e^{a(\Psi)+sH_\Psi}\,|d\mu_\beta(\Psi)|
 \leq \frac{qN}{k}e^{-sk}.
\]
The last inequality uses the time-zero occupation bound $q$ at each
check. Substituting $k=r+1$ proves the claim.
\end{proof}

\subsubsection{{Proof of stability of a local expectation value}}
\label{subsec:locobs-one}

\begingroup
\paragraph{Uniform parameters for the local-observable proofs.}
Choose $q\leq q_0$, $\lambda_0$ and $\varepsilon_*$ as in the rooted
estimates and the small-polymer Koteck\'y--Preiss bound. Fix $u>0$ and
set $s_0=\theta+2u+2(1+\Delta)$. {Choose a fixed coupling radius}
$0<{\varepsilon_{\mathrm{ref}}}<1$ with
${\varepsilon_{\mathrm{ref}}}e^{(1+\Delta/2)s_0}\leq\varepsilon_*$, as in
\graphedit{Lemmas~\ref{lem:vertex-edge-weights}--\ref{lem:small-polymer-kp}}. {The common threshold $\tau_0$ is chosen so that
\[
 \tau_0\leq\min\left\{
 \exp\bigl(-\max\{1,4(s_0+\lambda_0)\}\bigr),
 \varepsilon_{\mathrm{ref}}/2\right\}.
\]
Thus the standing assumptions ensure the required lower bound on $\beta$
and upper bound on $\varepsilon$.} For the proofs of both parts, set $\kappa={\color{black}u/(4K_1+2)}$ and write
\begin{equation}
 M_{\mathrm{ref}}:=C_{\mathrm{bg}}N(1+\beta)e^{-{\color{black}u h_N}}.
 \label{eq:locobs-window}
\end{equation}
{The common constant $C_{\mathrm{bg}}$ is chosen large enough for the bound in}
\graphedit{Lemma~\ref{lem:large-polymer-contribution}}, also on an interval of length $\beta+1$. In particular,
${M_{\mathrm{ref}}}$ bounds the dressed large-polymer mass throughout the
coupling disk used below.
\endgroup

Let $O$ be a local observable. By cyclicity of the trace,
\begin{equation}
 Z_\beta[O]=\operatorname{Tr}\!\left(e^{-\beta H/2}Oe^{-\beta H/2}\right).
 \label{eq:locobs-mid}
\end{equation}
Expanding the two propagators separately places $O$ at the fixed time
$t_*=\beta/2$. By linearity, it suffices to treat a Pauli string $K$
on the support of $O$. The identity gives $Z_\beta[I]=Z_\beta$.

A history with ordinary insertions $Q_1,\ldots,Q_n$, of which $j$ occur
before $t_*$, has bulk word $Q_n\cdots Q_{j+1}KQ_j\cdots Q_1$.
Include $v=(K,t_*)$ as a prescribed vertex of $\graphedit{G}_\Gamma$. It has
coefficient one and changes the closure condition to
\begin{equation}
 \bigtriangleup_{i=1}^n S(Q_i)=S(K).
 \label{eq:locobs-close}
\end{equation}
For $K\ne I$, exactly one component of $\graphedit{G}_\Gamma$ contains $v$.
Write $\Psi_*$ for its polymer. In the fixed-vertex measure
$d_v\Psi_*$ the ordinary times are integrated and $t_*$ is held fixed.
Thus
\[
 d\mu_{\beta;v}(\Psi_*)=
 e^{-\int_0^\beta |S_{\Psi_*}(t)|\,dt}
 \left(\prod_{(Q_i,t_i)\ {\rm ordinary\ in}\ \Psi_*}v(Q_i)\right)d_v\Psi_* .
\]
Summing the remaining polymers by \eqref{eq:one-mark-remainder} gives
\begin{equation}
 Z_\beta[K]=\int\mathcal R_\beta(\Psi_*)\,d\mu_{\beta;v}(\Psi_*).
 \label{eq:locobs-midpoint-mark}
\end{equation}
If $S(K)=\varnothing$, $v$ is an isolated polymer and its linking
signs still enter $\mathcal R_\beta$. For a local stabilizer
$K=\omega_K\prod_{y\in D_K}C_y$, this amounts to weighting the ordinary
history by $\omega_K(-1)^{|D_K\cap S_\Gamma(t_*)|}$.

\begin{proof}[{Proof of Proposition~\ref{prop:local-observables}(i)}]
Take $C\geq4C_{\mathrm{bg}}$ and $0<c\leq\kappa$.
The hypothesis in (i) then gives $M_{\mathrm{ref}}\leq1/4$.
The case $\varepsilon=0$ is immediate. For $\varepsilon>0$, set
\[
 H(z)=H_0-\frac{z}{\varepsilon}V,
 \qquad F_O(z)=\frac{Z_\beta[O](z)}{Z_\beta(z)},
\]
where both partition functions are evaluated with $H(z)$.
For $|z|\leq\varepsilon_{\rm ref}$, each perturbation coefficient satisfies
\[
 \left|\frac{z}{\varepsilon}v(Q)\right|
 \leq |z|\varepsilon^{\ell(Q)-1}
 \leq \varepsilon_{\rm ref}^{\ell(Q)}.
\]
The small-polymer expansion gives $Z_{\rm sm}(z)\ne0$, and \graphedit{Lemma~\ref{lem:large-polymer-contribution}}
gives $|Z_\beta(z)|\geq d_P|Z_{\rm sm}(z)|(2-e^{M_{\rm ref}})>0$.
Both finite-volume traces are entire, so $F_O$ is holomorphic in a
neighbourhood of the disk.

For $K\ne I$, apply \eqref{eq:one-mark-normalized-integral} to
\eqref{eq:locobs-midpoint-mark}, with the ordinary coefficients evaluated
at $z$. The prefactor is at most $2$. The fixed-vertex estimate
(\graphedit{Lemma~\ref{lem:fixed-root-contraction}} at $s=0$), with coefficient one at $v$, gives
\[
 |F_K(z)|\leq 2\int e^{a(\Psi_*)}|d\mu_{\beta;v}(\Psi_*)|
 \leq 2\exp\!\left\{\frac{\ell(K)}8+
         \left(1+\frac{\lambda_0}{2}\right)|S(K)|\right\}.
\]
Let $b_r$ be a uniform upper bound on the size of a radius-$r$ ball.
In $O=\sum_K o_KK$, every $K\ne I$ has $\ell(K)\leq b_r$ and
$|S(K)|\leq\Delta\ell(K)$, while $F_I=1$. Since
$\sum_K|o_K|\leq 2^{|A|}\|O\|$, this gives
$\sup_{|z|\leq\varepsilon_{\rm ref}}|F_O(z)|\leq D_r\|O\|$, uniformly
in $N,\beta,x$. Cauchy's formula at $0$ and $\varepsilon$ now yields
\[
 |\langle O\rangle_\beta-\langle O\rangle_{\beta,0}|
 =|F_O(\varepsilon)-F_O(0)|
 \leq D_r\|O\|\frac{\varepsilon}{\varepsilon_{\rm ref}-\varepsilon}
 \leq \frac{2D_r}{\varepsilon_{\rm ref}}\|O\|\varepsilon .
\]

\end{proof}

\subsubsection{{Proof of spatial decay of the covariance}}
\label{subsec:locobs-two}

\begin{proof}[{Proof of Proposition~\ref{prop:local-observables}(ii)}]
By homogeneity take $\|O\|=\|O'\|=1$. The covariance is at most $2$.
This proves the claim when $A\cap B\ne\varnothing$ or $M_{\rm ref}>1/4$,
after increasing $C_r$. Scalar observables have zero covariance.
We may therefore take $A,B$ disjoint and nonempty, with $M_{\rm ref}\leq1/4$.

Disjoint supports give $[O,O']=0$. Set
\[
 Z(\alpha,\alpha')=
 \operatorname{Tr}\!\left(e^{-\beta H/2}
       e^{\alpha O+\alpha'O'}e^{-\beta H/2}\right).
\]
Then $\left.\partial_\alpha\partial_{\alpha'}\log Z\right|_{(0,0)}$ is the covariance.
Realize the middle exponential on one auxiliary interval of length one
at $t_*$. On this interval the generator is $\alpha O+\alpha'O'$.
Remove the identity coefficients, which add only linear terms to
$\log Z$. Each remaining insertion comes from precisely one support.

With the same ball-size bounds as above, set $\rho_A=\varepsilon_{\rm ref}^{b_r}$ and
$\rho_B=\varepsilon_{\rm ref}^{b_r}$. On the polydisk of these radii,
each source coefficient is bounded by $\varepsilon_{\rm ref}^{\ell(Q)}$,
since the Pauli coefficients have modulus at most one and the corresponding
ball is a connected carrier. Omitting $H_0$ on the auxiliary interval $J$
increases the absolute weight relative to the usual majorant on
$[0,\beta+1]$ by at most
\[
 \exp\!\left(\int_J |S_\Psi(t)|\,dt\right)
 \leq e^{(1+\Delta)H_\Psi}.
\]
Here $|S_\Psi(t)|\leq\sum_{S\in\mathcal B_\Psi}|S|
+\sum_i |S(Q_i)|$ and $|S(Q_i)|\leq\Delta\ell(Q_i)$. The choice of
$s_0$ covers this cost and leaves the KP bound valid with an extra
$e^{uH_\gamma}$ per small polymer. Extracting $e^{-u h_N}$ on the large
polymers gives the bound $M_{\rm ref}$ of \eqref{eq:locobs-window}.
The selector and linking signs are those of the ordered history on the
extended interval.

Write $f=\log Z_{\rm sm}$ for the small-polymer gas. The connected
expansion of $f(\alpha,\alpha')-f(\alpha,0)-f(0,\alpha')+f(0,0)$
contains only clusters with source insertions from both $A$ and $B$.
Choose a path between the polymers carrying two such insertions. It may
consist of a single polymer. \graphedit{The diameter estimate in the proof of Lemma~\ref{lem:small-polymer-factorization} bounds} the diameter of each path
polymer by ${\color{black}(2K_1+1)}H_\gamma$. Incompatible neighbours have a contact
or adjacent boundary checks, up to a null set of coincident times. Adjacent checks have $d_G$-distance one, since
$G_{\mathrm{chk}}$ is an induced subgraph of $G$.
For a linking interaction, \graphedit{Lemma~\ref{lem:linking-mark}} bounds the separation by
$C_{\rm loc}H_\gamma$. Thus
\[
 d_G(A,B)\leq C_{\rm path}\sum_{\gamma\ {\rm on\ the\ path}} H_\gamma .
\]
The extra moments supply $e^{-\mu d_G(A,B)}$, with $\mu=u/C_{\rm path}$.
Root the cluster at an insertion on the smaller support. The rooted
cluster bound sums the remaining polymers at cost $e^{a(\gamma)}$.
\graphedit{Corollary~\ref{cor:rooted-marks}} on the unit interval bounds the root integral by
$q\min\{|A|,|B|\}$. Cauchy's estimate on the two source disks then gives
\[
 |\partial_\alpha\partial_{\alpha'} f(0,0)|
 \leq \frac{q\min\{|A|,|B|\}}{\rho_A\rho_B}\,e^{-\mu d_G(A,B)} .
\]

After the scalar factors have been removed, \graphedit{Lemma~\ref{lem:large-polymer-contribution}} gives
$|Z/(d_PZ_{\rm sm})-1|\leq e^{M_{\rm ref}}-1$ throughout the polydisk.
Since $M_{\rm ref}\leq1/4$, the logarithm of this ratio is bounded by
$C M_{\rm ref}$. Its mixed derivative therefore contributes at most
$C M_{\rm ref}/(\rho_A\rho_B)$. The inverse radii depend only on $r$
and the fixed reference parameters. Taking $c=\min\{\mu,\kappa\}$ and
absorbing the fixed prefactors into $C_r$ proves \eqref{eq:locobs-two}.
\end{proof}

The factor $N(1+\beta)$ in \eqref{eq:locobs-window} comes from unmarked
large polymers. The $O(\varepsilon)$ estimate uses the bound on $M_{\rm ref}$
throughout the disk of radius $\varepsilon_{\rm ref}$.
By (2.11) one can absorb $N$ into the exponential if
$\kappa>A_{\log}^{-1}$. If also $\log(1+\beta)\leq bR_N$ with
$b<\kappa-A_{\log}^{-1}$, the remainder in \eqref{eq:locobs-two} is at
most $C e^{-(\kappa-A_{\log}^{-1}-b)R_N}$.

\section{{Proofs on dressed logicals}}
\label{sec:proofs-dressed-logicals}

\begingroup
In this section we prove Theorem~\ref{thm:emergent-symmetry}.
Recall the expression for the dressed logical $\overline L$
from \eqref{eq:define_dressed_logical}.
For every Hermitian dressed logical satisfying $\overline L^2=I$,
we want to prove
\[
  \bigl|\langle \overline L(t)\overline L\rangle_\beta-1\bigr|
  \le C'|t|N^{3/2}\tau^{c'R_N},
  \qquad
  \overline L(t):=e^{itH}\overline L e^{-itH}.
\]
We do this by controlling the time derivative of the left hand side.
Cauchy--Schwarz, stationarity of the Gibbs state, and
$\overline L^2=I$ give
\[
  \left|
    \frac{d}{dt}\langle \overline L(t)\overline L\rangle_\beta
  \right|
  =
  \bigl|\langle i[H,\overline L](t)\overline L\rangle_\beta\bigr|
  \le
  \bigl\langle
    [H,\overline L]^\dagger[H,\overline L]
  \bigr\rangle_\beta^{1/2}
  =:D_2 ^{1/2}.
\]
Since $\langle \overline L(0)\overline L\rangle_\beta=1$,
integration yields $
  \bigl|\langle \overline L(t)\overline L\rangle_\beta-1\bigr|
  \le |t|D_2 ^{1/2}$, it hence suffices to prove that $D_2 ^{1/2} \leq C'N^{3/2}\tau^{c'R_N} $.

\begin{lemma}[Energy cost and commutator in a Gibbs state]
\label{lem:gibbs-energy-commutator}
Let $H$ be a finite-dimensional Hermitian operator, $\beta>0$, and
$\rho_\beta=\e^{-\beta H}/\operatorname{Tr}\e^{-\beta H}$.
For every Hermitian unitary $A$,
\begin{equation}
 \bigl\langle[H,A]^\dagger[H,A]\bigr\rangle_\beta
 \leq \left(2\|H\|+\frac2\beta\right)
       \langle AHA-H\rangle_\beta.
 \label{eq:gibbs-energy-commutator}
\end{equation}
\end{lemma}

\begin{proof}
Choose an energy eigenbasis with $E_i\leq E_j$ for $i<j$, and put
$p_i=\e^{-\beta E_i}/Z_\beta$ and $A_{ji}=\langle j|A|i\rangle$.
Using $A^2=I$ and $|A_{ji}|^2=|A_{ij}|^2$, pairing the terms gives
\begin{align*}
 \langle AHA-H\rangle_\beta
 &=\sum_{i<j}(p_i-p_j)(E_j-E_i)|A_{ji}|^2,\\
 \bigl\langle[H,A]^\dagger[H,A]\bigr\rangle_\beta
 &=\sum_{i<j}(p_i+p_j)(E_j-E_i)^2|A_{ji}|^2.
\end{align*}
For $\omega=E_j-E_i>0$, the ratio of the corresponding coefficients is
\[
 \omega\frac{p_i+p_j}{p_i-p_j}
 =\omega\coth\!\left(\frac{\beta\omega}{2}\right)
 =\omega+\frac{2\omega}{\e^{\beta\omega}-1}
 \leq\omega+\frac2\beta
 \leq2\|H\|+\frac2\beta.
\]
Degenerate pairs contribute zero, so comparison term by term proves
the claim.
\end{proof}

Recall we write $H= H_0-V$. To prove Theorem~\ref{thm:emergent-symmetry}, it therefore suffices
to bound the mean energy cost
\[
  \bigl\langle \overline L H\overline L-H\bigr\rangle_\beta
  =
  -\bigl\langle[H,\overline L]\overline L\bigr\rangle_\beta
  =
  \bigl\langle[V,\overline L]\overline L\bigr\rangle_\beta.
\]
We do this by writing
\[
\begin{aligned}
  \bigl\langle[V,\overline L]\overline L\bigr\rangle_\beta
  ={}&
  \operatorname{Tr}\!\left(
    P_r\rho_\beta P_r[V,\overline L]\overline L
  \right)
  +
  \operatorname{Tr}\!\left(
    (\rho_\beta-P_r\rho_\beta P_r)
    [V,\overline L]\overline L
  \right),
\end{aligned}
\]
where $P_r$ projects onto syndromes whose connected components
all have size at most $r$, with $r$ fixed later.
The second term we will prove to be small by
Theorem~\ref{thm:large-component-bound}.

To bound the first term, we define
\[
  V_{\le\ell}
  :=
  \sum_{\substack{Q\in\mathcal Q\\ \ell(Q)\le\ell}}v(Q)Q,
  \qquad
  V_{>\ell}
  :=
  \sum_{\substack{Q\in\mathcal Q\\ \ell(Q)>\ell}}v(Q)Q,
\]
with $\ell(Q)$ defined in \eqref{eq:geometric-size}, and
$\ell$ fixed later.
Then $V=V_{\le\ell}+V_{>\ell}$, and
\[
\begin{aligned}
  \operatorname{Tr}\!\left(
    P_r\rho_\beta P_r[V,\overline L]\overline L
  \right)
  ={}&
  \operatorname{Tr}\!\left(
    P_r\rho_\beta P_r[V_{\le\ell},\overline L]\overline L
  \right)
  +
  \operatorname{Tr}\!\left(
    P_r\rho_\beta P_r[V_{>\ell},\overline L]\overline L
  \right).
\end{aligned}
\]
The second term we will bound in function of $\|V_{>\ell}\|$, which is small by
Assumption~\ref{ass:perturbation}.
The first term vanishes, for suitable $\ell$ and $r$, by the
following proposition.

\begin{proposition}\label{prop:dressed_logical_commutes}
    Let $r ,\ell\ge 0$ be integers obeying \begin{equation}
        \ell+1+(2+K_1)r < R_N. \label{eq:ell_RN_inequality}
    \end{equation}
    Then for any Pauli string $Q$ such that the connected carrier size $\ell(Q) \le \ell$, as defined in \eqref{eq:geometric-size}, for any dressed logical $\overline{L}$, \begin{equation}
        P_r[Q,\overline{L}]P_r = 0. \label{eq:QLPr_commutator}
    \end{equation}
    \end{proposition}

\begin{proof}[{Proof of Proposition~\ref{prop:dressed_logical_commutes}}]
Recall that $K_1$ is the localization constant in
Assumption~\ref{ass:logarithmic-structure}(iii): for each indecomposable
syndrome $C$ with $|C|\leq R_N$, its chosen correction satisfies
$\operatorname{supp}Q_C\subset B_G(C,K_1|C|)\cap X_{\mathrm{spin}}$.

Scalar $Q$ is immediate. Decomposing the compressed commutator into
syndrome blocks gives
\[
P_r[Q,\overline L]P_r
=\sum_{\substack{S,T\in\Scal\\
                  P_SP_r=P_S,\;P_TP_r=P_T}}
 P_S[Q,\overline L]P_T.
\]
The conditions under the sum mean that every connected component of
$S$ and $T$ has size at most $r$.
Since $\overline L$ preserves each syndrome sector, while $Q$ maps
sector $T$ to sector $T\triangle S(Q)$, a summand can be nonzero only
if $S\triangle T=S(Q)$. Fix such a pair $S,T$ and set
\[
E:=Q_SQQ_T.
\]
Then $E$ has empty syndrome. By our componentwise choice of
representatives, corrections for connected components common
to $S$ and $T$ cancel in $E$, up to an overall phase.

Every remaining component $C$ of either syndrome contains a check
in $S\triangle T$, or is adjacent to such a check. Indeed, a
component disjoint from and nonadjacent to $S\triangle T$ would
remain unchanged. Fix $u\in\operatorname{supp}Q$. Every check in
$S(Q)$ is within distance $\ell(Q)$ of $u$, because it touches
the support of $Q$, which lies in a connected carrier of size
$\ell(Q)$. Since $|C|\le r$, every check in a remaining component
is therefore within distance $\ell(Q)+r$ of $u$.
{Assumption~\ref{ass:logarithmic-structure}}(iii) places the support
of its correction within a further distance $K_1r$. Consequently,
\[
\operatorname{supp}E
\subset B_G\bigl(u,\ell(Q)+(K_1+1)r\bigr).
\]
If $S=T$, all component corrections cancel and this inclusion
holds directly. By \eqref{eq:ell_RN_inequality}, the displayed
radius is less than $R_N$.
{Assumption~\ref{ass:logarithmic-structure}}(ii) thus makes $E$
a stabilizer up to phase, so $EP=PE=\lambda_E P$.
{This uses only the no-local-logical conclusion, so no weight bound on $E$ is required.}

Finally, using $P_S=Q_SPQ_S$ and $P_T=Q_TPQ_T$,
\[
P_S[Q,\overline{L}]P_T
=Q_SP[E,L]PQ_T
=0.
\]
Summing over $S,T$ proves \eqref{eq:QLPr_commutator}.
\end{proof}
\endgroup

\begingroup

\begin{proof}[Proof of Theorem~\ref{thm:emergent-symmetry}]
Set $B=\overline L H\overline L-H$ and
$\delta_r=\langle I-P_r\rangle_\beta$.
Choose $\ell,r$ satisfying \eqref{eq:ell_RN_inequality},
to be fixed below.
Since $[\overline L,P_r]=0$,
Proposition~\ref{prop:dressed_logical_commutes} gives
$P_rBP_r=P_r[V_{>\ell},\overline L]P_r\overline L$,
and hence
\[
 \|P_rBP_r\|\leq2\|V_{>\ell}\|,
 \qquad
 \|V_{>\ell}\|\leq
 \frac{n(C\varepsilon)^{\ell+1}}{1-C\varepsilon},
\]
where the second bound follows from Lemma~\ref{lem:LDPC},
with $C$ its counting constant and $C\varepsilon<1$ by the choice
of $\tau_0$.
The gentle measurement bound~\cite{Winter1999,Watrous2018}
$\|\rho_\beta-P_r\rho_\beta P_r\|_1\leq2\sqrt{\delta_r}$
and $\|B\|\leq2\|H\|$ imply
\[
 0\leq\langle B\rangle_\beta
 \leq2\|V_{>\ell}\|+4\|H\|\sqrt{\delta_r}.
\]
Applying Lemma~\ref{lem:gibbs-energy-commutator}, and using
$\|H\|+\beta^{-1}\leq CN$, yields
\[
 D_2=\bigl\langle
 [H,\overline L]^\dagger[H,\overline L]
 \bigr\rangle_\beta
 \leq C\bigl(N\|V_{>\ell}\|+N^2\sqrt{\delta_r}\bigr).
\]
Stationarity, Duhamel's formula, and Cauchy--Schwarz now give
\[
 \bigl|\langle\overline L(t)\overline L\rangle_\beta-1\bigr|
 \leq
 \bigl\langle(\overline L(t)-\overline L)^2\bigr\rangle_\beta^{1/2}
 \leq |t|\sqrt{D_2}
 \leq C|t|\left(\sqrt{N\|V_{>\ell}\|}
                   +N\delta_r^{1/4}\right).
\]
For $R_N\geq4$, take $\ell=\lfloor R_N/4\rfloor$ and
$r=\lfloor R_N/[4(K_1+2)]\rfloor$.
Theorem~\ref{thm:large-component-bound} and the perturbation tail
bound then give $C|t|N^{5/4}\tau^{cR_N}$, after choosing $\tau_0$
sufficiently small, which implies the stated bound with adjusted
constants.
For $R_N<4$, the conclusion follows directly from
$[H_0,\overline L]=0$ and $\|V\|\leq CN\varepsilon$.
\end{proof}

\endgroup

\begingroup
\section{Proof of the preparation-complexity theorem}
\label{sec:proof-preparation-complexity}

We prove Theorem~\ref{thm:thermal-preparation-stability} by constructing
an approximate conversion from the perturbed Gibbs state to the
maximally mixed code state $\rho_{\mathrm g} = P/\operatorname{Tr}(P)$. The conversion has depth proportional to
a syndrome-component cutoff $r$ and belongs to the preparation model
of Section~\ref{subsec:thermal-preparation-stability}. 

The approximate conversion from $\rho_\beta$ to $\rho_{\mathrm g}$ happens in two steps. In the first step, we fix an $0 \le r\le R_N$ to be fixed later, and construct a channel $\mathcal{R}_r$, which corrects every component of a syndrome of size at most $r$. This step can be done within $O(r+1)$ layers, and by Theorem \ref{thm:large-component-bound} returns a large part of $\rho_\beta$ to some $\sigma_{\mathrm g}$  with $P \sigma_{\mathrm g} P = \sigma_{\mathrm g}$, see \eqref{eq:recovery-good-bad}.

To go from some $\sigma_g$ in the ground state sector, we define a second channel $\mathcal{W}$ via logical randomization, with $\mathcal{W}(\sigma_{\mathrm g}) = \rho_{\mathrm g}$ for any  $\sigma_{\mathrm g}$ with $P \sigma_{\mathrm g} P = \sigma_{\mathrm g}$. In the last step,  we optimize constants.

\begin{proof}[Proof of Theorem~\ref{thm:thermal-preparation-stability}]
For an integer $0\leq r\leq R_N$, write
\[
 \delta_r(\rho):=\operatorname{Tr}\bigl(\rho(I-P_r)\bigr).
\]
We first construct a channel $\mathcal T_r$ which is a
finite convex combination of circuits with gate range one and
depth $d_r\leq K(r+1)$, where $K$ is a uniform structural constant,
and which satisfies, for every input state $\rho$,
\begin{equation}
 D_{\mathrm{tr}}\bigl(\mathcal T_r(\rho),
                     \rho_{\mathrm g}\bigr)
 \leq\delta_r(\rho).
 \label{eq:recovery-conversion-error}
\end{equation}

\emph{Local syndrome recovery.}
Measure all commuting checks, storing the outcome of $C_x$ at its
check vertex $x$. This can be done in a uniformly bounded number
of layers: colour the bounded-degree graph joining checks that
share a physical qubit, and measure one colour at a time.
Checks of the same colour have disjoint physical supports; each
is measured using an auxiliary qubit at its check vertex and at
most $\Delta$ controlled Pauli gates along incidence edges\graphedit{~\cite{Gottesman1997}},
followed by an on-site measurement. Since the full check
measurements commute, their joint measurement has projectors $P_S$.

For each connected component $C$ of the measured syndrome with
$|C|\leq r$, apply its fixed correction $Q_C$. Such a component is
admissible by Lemma~\ref{lem:small-components-admissible}, and its
correction satisfies
\[
 \supp Q_C\subseteq B_G(C,K_1|C|)\cap\Xsp
\]
by {Assumption~\ref{ass:logarithmic-structure}}(iii).
Apply the product of these corrections in a fixed order; only its
on-site Pauli factors matter, since changing the order changes at
most the overall phase.

Here this conditional correction is a local circuit, despite the
possibly large support of an individual $Q_C$. At a spin vertex
$u$, collect all syndrome bits in the ball of radius
$\lceil(K_1+1)r\rceil+1$ about $u$. This determines every component
of size at most $r$ whose correction can act at $u$, together with
all its neighbouring check outcomes. In particular, it verifies
that a candidate is an entire component, rather than a portion
of a larger one. Indeed, if $Q_C$ acts at $u$, then $u$ is within
$K_1r$ of $C$, and connectedness places all of $C$ and its check
neighbours in the indicated ball.

The required records can be gathered in $O(r+1)$ layers. In each
communication round, transmit copies of the accumulated classical
records along every edge of $G$, using an edge colouring to obtain
a uniformly bounded number of disjoint-edge layers. A single
edge map may transmit an arbitrarily large finite classical
register, as allowed by our preparation model. Finally, each
spin vertex computes the prescribed Pauli factor from its local
records and applies it in one on-site layer. This proves a bound
$O(r+1)$ on the depth, without any restriction on the computational
cost of the local lookup tables.

Denote the resulting measurement-and-correction channel by
$\mathcal R_r$, with all records discarded. For a syndrome $S$
selected by $P_r$, the product of its component corrections has
syndrome $S$, so it maps $P_S\mathcal H$ into $P\mathcal H$.
Moreover, the check measurement removes coherences between
syndromes selected by $P_r$ and those selected by $I-P_r$.
Consequently,
\begin{equation}
 \mathcal R_r(\rho)
 =(1-\delta_r(\rho))\sigma_{\mathrm g}
   +\delta_r(\rho)\sigma_{\mathrm b},
 \qquad P\sigma_{\mathrm g}P=\sigma_{\mathrm g},
 \label{eq:recovery-good-bad}
\end{equation}
where a state multiplying a zero coefficient may be chosen
arbitrarily. No measurement outcome is postselected.

\emph{Logical randomization.}
Choose physical Pauli representatives $L_\alpha$ of the $4^k$
logical Paulis and define
\[
 \mathcal W(\sigma)
 :=4^{-k}\sum_{\alpha=1}^{4^k}
 L_\alpha\sigma L_\alpha^\dagger.
\]
By the standard Pauli averaging identity {\cite[Theorem~4.1]{AmbainisMoscaTappDeWolf2000}},
applied to the $k$ logical qubits,
$\mathcal W(\sigma)=P/\operatorname{Tr}P=\rho_{\mathrm g}$
for every state $\sigma$ supported on the code space.
Each $L_\alpha$ is a tensor product of on-site Pauli operators,
so $\mathcal W$ is a convex combination of depth-one circuits,
using the shared randomness allowed in our preparation class.

Set $\mathcal T_r:=\mathcal W\circ\mathcal R_r$.
Equation~\eqref{eq:recovery-good-bad} gives
\[
 \mathcal T_r(\rho)
 =(1-\delta_r(\rho))\rho_{\mathrm g}
   +\delta_r(\rho)\widetilde\sigma_{\mathrm b},
\]
which proves~\eqref{eq:recovery-conversion-error}.
Including the final layer of on-site Pauli operators bounds the depth of $\mathcal T_r $ by $d_r\leq K(r+1)$
after increasing the uniform constant $K$.

\emph{Choice of cutoff and parameters.}
Fix $c>0$ and choose $0<\alpha\leq1/2$ with
$K\alpha\leq c/2$. Set
$r=\lfloor\alpha A_{\log}\log(N+2)\rfloor\leq\alpha R_N$.
Then $d_r=O(\log N)$.
For all sufficiently large $N$,
\[
 d_r\leq K\alpha R_N+K\leq cR_N.
\]
Write $b>0$ for the decay constant in
Theorem~\ref{thm:large-component-bound}, to distinguish it from
the prescribed depth-loss coefficient $c$. Under the standing
background-smallness condition, that theorem gives
\[
 \delta_r(\rho_\beta)
 \leq \frac{CN}{r+1}\tau^{b(r+1)}.
\]
Choose $\Lambda_*>0$ sufficiently large that
\[
 b\alpha A_{\log}\Lambda_*\geq2,
 \qquad c_{\mathrm{bg}}A_{\log}\Lambda_*\geq2,
\]
and set
$\tau_{\mathrm{prep}}:=\min\{\tau_0,\e^{-\Lambda_*}\}$.
Then $\tau\leq\tau_{\mathrm{prep}}$ implies $\tau\leq\e^{-\Lambda_*}$ and
\graphedit{$r+1>\alpha A_{\log}\log(N+2)$}, so
\[
 \delta_r(\rho_\beta)
 \leq\frac{CN}{(N+2)^2}\graphedit{\leq\frac{C}{N}.}
\]
All these choices are independent of $D$ and the admissible choice of $R_N$.
\graphedit{The same cutoff and estimate apply to $\rho_\beta^{(0)}$ by
taking $V=0$ in Theorem~\ref{thm:large-component-bound}.}

\emph{Transfer of the preparation obstruction.}
Let $D\geq cR_N$. Composition with $\mathcal T_r$ maps
$\mathfrak C_a(D-cR_N)$ into $\mathfrak C_a(D)$: the recovery has
range one, $a\geq1$, and
\[
 \lfloor D-cR_N\rfloor+d_r\leq\lfloor D\rfloor.
\]
This remains true for convex mixtures and their trace-norm limits.
\graphedit{For every $\sigma\in\mathfrak C_a(D-cR_N)$, the triangle
inequality, \eqref{eq:recovery-conversion-error}, and contractivity give
\begin{align*}
 D_{\mathrm{tr}}\bigl(\rho_{\mathrm g},\mathfrak C_a(D)\bigr)
 &\leq D_{\mathrm{tr}}\bigl(\rho_{\mathrm g},\mathcal T_r(\sigma)\bigr)\\
 &\leq \delta_r(\rho_\beta)+D_{\mathrm{tr}}(\rho_\beta,\sigma).
\end{align*}
Taking the infimum over $\sigma$ and using
$\delta_r(\rho_\beta)\leq C/N$ proves~\eqref{eq:thermal-preparation-transfer}.}

\graphedit{For the version with $\rho_\beta^{(0)}$ on the right, let
$Q_S$ be a Pauli of syndrome $S$ and set
$p_S=\e^{-\beta|S|}/\sum_{T\in\Scal}\e^{-\beta|T|}$. Since
$Q_SPQ_S^\dagger=P_S$ and $H_0P_S=|S|P_S$, the channel
\[
 \mathcal H_\beta(\sigma)=\sum_{S\in\Scal}p_S Q_S\sigma Q_S^\dagger
 \qquad\text{satisfies}\qquad
 \mathcal H_\beta(\rho_{\mathrm g})=\rho_\beta^{(0)}.
\]
It maps $\mathfrak C_a(D)$ into itself at the same depth. Shared
randomness selects $S$, and the on-site factors of $Q_S$ can be absorbed
into the final layer (or into the product input at depth zero).
Contractivity therefore gives
$D_{\mathrm{tr}}(\rho_\beta^{(0)},\mathfrak C_a(D))
 \leq D_{\mathrm{tr}}(\rho_{\mathrm g},\mathfrak C_a(D))$.
Substitution in~\eqref{eq:thermal-preparation-transfer} proves the assertion.}
\end{proof}
\endgroup

\section*{Acknowledgements}
We thank Alessio Lerose and Jerome Lloyd for discussions at an early stage of this project, and Chao Yin for a mutual exchange of notes.  \\
AL was supported in part by AFOSR Grant FA9550-24-1-0120. \\
WDR and NV were supported by the FWO and F.R.S.-FNRS under the Excellence of Science (EOS) program through the research project G0H1122N EOS 40007526 CHEQS, the KULeuven Runner-up Grant No. iBOF DOA/20/011, and the internal KULeuven Grant No. C14/21/086.
\appendix
\section[The measure on Dyson histories]{\graphedit{The measure on Dyson histories}}
\label{app:history-measure}

\graphedit{Recall the space $\mathfrak H_\beta$ of closed histories from
Definition~\ref{def:dyson-history}.}
We now define a Borel $\sigma$-algebra $\mathfrak B$ and a measure
$\mu$ on $\mathfrak H_\beta$. For this, write
\[
  \mathfrak H_\beta
  =\bigsqcup_{n,m\geq0}\mathfrak H_\beta^{n,m},
\]
where $\mathfrak H_\beta^{n,m}$ consists of the closed histories
with $m$ \graphedit{boundary components} and $n$ bulk insertions.
We first define a Borel $\sigma$-algebra $\mathfrak B^{n,m}$
and a measure $\mu^{n,m}$ on each $\mathfrak H_\beta^{n,m}$.

We identify
\[
  \mathfrak H_\beta^{n,m}
  \cong\mathcal L_{n,m}\times\Delta_n(\beta),
\]
where $\mathcal L_{n,m}$ is the set of pairs
$\bigl((S_1,\ldots,S_m),(Q_1,\ldots,Q_n)\bigr)$ such that
$(S_1,\ldots,S_m)$ is an allowed boundary list,
$Q_i\in\mathcal Q$, and
$\bigtriangleup_{i=1}^n S(Q_i)=\emptyset$, and where
\[
  \Delta_n(\beta)
  :=\{(t_1,\ldots,t_n)\in\mathbb R^n:
          0<t_1<\cdots<t_n<\beta\}.
\]
We give the finite set $\mathcal L_{n,m}$ the discrete topology
and $\Delta_n(\beta)$ the Euclidean topology, and define
\[
  \mathfrak B^{n,m}
  :=\mathcal P(\mathcal L_{n,m})
       \otimes\mathcal B(\Delta_n(\beta)),
  \qquad
  \mu^{n,m}
  :=\#_{\mathcal L_{n,m}}
       \otimes\bigl(\lambda_n|_{\Delta_n(\beta)}\bigr).
\]
Here $\mathcal B(\Delta_n(\beta))$ is the usual Borel
$\sigma$-algebra, $\#$ denotes counting measure, and $\lambda_n$
is $n$-dimensional Lebesgue measure. For $n=0$, we take
$\Delta_0(\beta)=\{()\}$ and assign this singleton mass one.

On the full history space, define
\[
  \mathfrak B
  :=\bigl\{A\subseteq\mathfrak H_\beta:
       A\cap\mathfrak H_\beta^{n,m}\in\mathfrak B^{n,m}
       \text{ for every }n,m\geq0\bigr\},
\]
and, for $A\in\mathfrak B$, set
\[
  \mu(A)
  :=\sum_{n,m\geq0}
       \mu^{n,m}\bigl(A\cap\mathfrak H_\beta^{n,m}\bigr).
\]
Thus $\mu$ sums over the boundary lists and insertion labels
and integrates over the ordered insertion times.

Equivalently, for every nonnegative measurable function $g$,
and for every $\mu$-integrable function $g$, we have
\[
\begin{aligned}
  \int_{\mathfrak H_\beta}g(\Gamma)\,d\mu(\Gamma)
  ={}&
  \sum_{\mathcal B}\sum_{n\geq0}
  \sum_{\substack{Q_1,\ldots,Q_n\in\mathcal Q\\
                  \bigtriangleup_{i=1}^n S(Q_i)=\emptyset}}
  \int_{0<t_1<\cdots<t_n<\beta}
  g\bigl(\mathcal B;(Q_1,t_1),\ldots,(Q_n,t_n)\bigr)
  \,dt_1\cdots dt_n .
\end{aligned}
\]
Here $\mathcal B$ runs over all allowed boundary lists in the
fixed order, including the empty list. For $n=0$, the integral
is understood as $g(\mathcal B;\varnothing)$.

Henceforth, we denote this history measure by $d\Gamma:=\mu$,
so that
\[
  \int_{\mathfrak H_\beta}g(\Gamma)\,d\Gamma
  =
  \int_{\mathfrak H_\beta}g(\Gamma)\,d\mu(\Gamma).
\]

\bibliographystyle{unsrt}
\bibliography{references_codes}

@inproceedings{AmbainisMoscaTappDeWolf2000,
  author       = {Ambainis, Andris and Mosca, Michele and Tapp, Alain and de Wolf, Ronald},
  title        = {Private quantum channels},
  booktitle    = {Proceedings of the 41st Annual Symposium on Foundations of Computer Science},
  publisher    = {IEEE Computer Society},
  pages        = {547--553},
  year         = {2000},
  doi          = {10.1109/SFCS.2000.892142},
  url          = {https://homepages.cwi.nl/~rdewolf/publ/qc/AMTW00.pdf}
}

@article{KoteckyPreiss1986,
  author       = {Koteck{\'y}, Roman and Preiss, David},
  title        = {Cluster expansion for abstract polymer models},
  journal      = {Communications in Mathematical Physics},
  volume       = {103},
  number       = {3},
  pages        = {491--498},
  year         = {1986},
  doi          = {10.1007/BF01211762},
  url          = {https://doi.org/10.1007/BF01211762}
}

@article{Kitaev2003,
  author       = {Kitaev, A. Yu.},
  title        = {Fault-tolerant quantum computation by anyons},
  journal      = {Annals of Physics},
  volume       = {303},
  number       = {1},
  pages        = {2--30},
  year         = {2003},
  doi          = {10.1016/S0003-4916(02)00018-0},
  eprint       = {quant-ph/9707021},
  archivePrefix = {arXiv},
  url          = {https://arxiv.org/abs/quant-ph/9707021}
}

@misc{PlackeRakovszkyBreuckmannKhemani2024,
  author       = {Placke, Benedikt and Rakovszky, Tibor and Breuckmann, Nikolas P. and Khemani, Vedika},
  title        = {Topological Quantum Spin Glass Order and its realization in {qLDPC} codes},
  year         = {2024},
  howpublished = {arXiv:2412.13248},
  eprint       = {2412.13248},
  archivePrefix = {arXiv},
  primaryClass = {quant-ph},
  doi          = {10.48550/arXiv.2412.13248},
  url          = {https://arxiv.org/abs/2412.13248}
}

@article{BravyiHastingsMichalakis2010,
  author       = {Bravyi, Sergey and Hastings, Matthew B. and Michalakis, Spyridon},
  title        = {Topological quantum order: Stability under local perturbations},
  journal      = {Journal of Mathematical Physics},
  volume       = {51},
  number       = {9},
  pages        = {093512},
  year         = {2010},
  doi          = {10.1063/1.3490195},
  url          = {https://doi.org/10.1063/1.3490195}
}

@article{YinLucas2025,
  author       = {Yin, Chao and Lucas, Andrew},
  title        = {Low-Density Parity-Check Codes as Stable Phases of Quantum Matter},
  journal      = {PRX Quantum},
  volume       = {6},
  number       = {3},
  pages        = {030329},
  year         = {2025},
  doi          = {10.1103/361k-nj4b},
  url          = {https://doi.org/10.1103/361k-nj4b}
}

@article{DeRoeckEtAl2025,
  author       = {{De Roeck}, Wojciech and Khemani, Vedika and Li, Yaodong and O'Dea, Nicholas and Rakovszky, Tibor},
  title        = {Low-Density Parity-Check Stabilizer Codes as Gapped Quantum Phases: Stability under Graph-Local Perturbations},
  journal      = {PRX Quantum},
  volume       = {6},
  number       = {3},
  pages        = {030330},
  year         = {2025},
  doi          = {10.1103/7x71-8j7k},
  url          = {https://doi.org/10.1103/7x71-8j7k}
}

@article{BorgsKoteckyUeltschi1996,
  author       = {Borgs, Christian and Koteck{\'y}, Roman and Ueltschi, Daniel},
  title        = {Low temperature phase diagrams for quantum perturbations of classical spin systems},
  journal      = {Communications in Mathematical Physics},
  volume       = {181},
  number       = {2},
  pages        = {409--446},
  year         = {1996},
  doi          = {10.1007/BF02101010},
  url          = {https://doi.org/10.1007/BF02101010}
}

@article{GaiottoKapustinSeibergWillett2015,
  author       = {Gaiotto, Davide and Kapustin, Anton and Seiberg, Nathan and Willett, Brian},
  title        = {Generalized global symmetries},
  journal      = {Journal of High Energy Physics},
  volume       = {2015},
  number       = {2},
  pages        = {172},
  year         = {2015},
  doi          = {10.1007/JHEP02(2015)172},
  eprint       = {1412.5148},
  archivePrefix = {arXiv},
  primaryClass = {hep-th},
  url          = {https://arxiv.org/abs/1412.5148}
}

@article{Hastings2011Thermal,
  author       = {Hastings, Matthew B.},
  title        = {Topological Order at Nonzero Temperature},
  journal      = {Physical Review Letters},
  volume       = {107},
  number       = {21},
  pages        = {210501},
  year         = {2011},
  doi          = {10.1103/PhysRevLett.107.210501},
  url          = {https://doi.org/10.1103/PhysRevLett.107.210501}
}

@article{KoenigPastawski2014,
  author       = {K{\"o}nig, Robert and Pastawski, Fernando},
  title        = {Generating topological order: No speedup by dissipation},
  journal      = {Physical Review B},
  volume       = {90},
  number       = {4},
  pages        = {045101},
  year         = {2014},
  doi          = {10.1103/PhysRevB.90.045101},
  eprint       = {1310.1037},
  archivePrefix = {arXiv},
  primaryClass = {quant-ph},
  url          = {https://arxiv.org/abs/1310.1037}
}

@article{Ginibre1969,
  author  = {Ginibre, Jean},
  title   = {Existence of phase transitions for quantum lattice systems},
  journal = {Communications in Mathematical Physics},
  volume  = {14},
  pages   = {205--234},
  year    = {1969},
  doi     = {10.1007/BF01645421}
}

@article{Kennedy1985,
  author  = {Kennedy, Tom},
  title   = {Long range order in the anisotropic quantum ferromagnetic
             {Heisenberg} model},
  journal = {Communications in Mathematical Physics},
  volume  = {100},
  pages   = {447--462},
  year    = {1985},
  doi     = {10.1007/BF01206139}
}

@article{Borgs1988,
  author  = {Borgs, Christian},
  title   = {Confinement, deconfinement and freezing in lattice
             {Yang--Mills} theories with continuous time},
  journal = {Communications in Mathematical Physics},
  volume  = {116},
  pages   = {309--342},
  year    = {1988},
  doi     = {10.1007/BF01225259}
}

@article{DattaFernandezFrohlich1996,
  author  = {Datta, Nilanjana and Fern{\'a}ndez, Roberto
             and Fr{\"o}hlich, J{\"u}rg},
  title   = {Low-temperature phase diagrams of quantum lattice systems.
             {I}. Stability for quantum perturbations of classical
             systems with finitely-many ground states},
  journal = {Journal of Statistical Physics},
  volume  = {84},
  pages   = {455--534},
  year    = {1996},
  doi     = {10.1007/BF02179651}
}

@article{DattaFernandezFrohlichReyBellet1996,
  author  = {Datta, Nilanjana and Fr{\"o}hlich, J{\"u}rg
             and Rey-Bellet, Luc and Fern{\'a}ndez, Roberto},
  title   = {Low-temperature phase diagrams of quantum lattice systems.
             {II}. Convergent perturbation expansions and stability
             in systems with infinite degeneracy},
  journal = {Helvetica Physica Acta},
  volume  = {69},
  number  = {5--6},
  pages   = {752--820},
  year    = {1996},
  doi     = {10.5169/seals-116979}
}

@article{KoteckyUeltschi1999,
  author  = {Koteck{\'y}, Roman and Ueltschi, Daniel},
  title   = {Effective interactions due to quantum fluctuations},
  journal = {Communications in Mathematical Physics},
  volume  = {206},
  pages   = {289--335},
  year    = {1999},
  doi     = {10.1007/s002200050707},
  eprint  = {cond-mat/9804047},
  archivePrefix = {arXiv}
}

@article{FrohlichReyBelletUeltschi2001,
  author  = {Fr{\"o}hlich, J{\"u}rg and Rey-Bellet, Luc
             and Ueltschi, Daniel},
  title   = {Quantum lattice models at intermediate temperature},
  journal = {Communications in Mathematical Physics},
  volume  = {224},
  pages   = {33--63},
  year    = {2001},
  doi     = {10.1007/s002200100530},
  eprint  = {math-ph/0012011},
  archivePrefix = {arXiv}
}

@article{HelmuthMann2023,
  author  = {Helmuth, Tyler and Mann, Ryan L.},
  title   = {Efficient algorithms for approximating quantum partition
             functions at low temperature},
  journal = {Quantum},
  volume  = {7},
  pages   = {1155},
  year    = {2023},
  doi     = {10.22331/q-2023-10-25-1155},
  eprint  = {2201.06533},
  archivePrefix = {arXiv},
  primaryClass  = {quant-ph}
}

@article{Robinson1969,
  author  = {Robinson, Derek W.},
  title   = {A proof of the existence of phase transitions in the
             anisotropic {Heisenberg} model},
  journal = {Communications in Mathematical Physics},
  volume  = {14},
  pages   = {195--204},
  year    = {1969},
  doi     = {10.1007/BF01645420}
}

@article{ThomasYin1983,
  author  = {Thomas, Lawrence E. and Yin, Zhong},
  title   = {Low temperature expansions for the {Gibbs} states of
             weakly interacting quantum {Ising} lattice systems},
  journal = {Communications in Mathematical Physics},
  volume  = {91},
  pages   = {405--417},
  year    = {1983},
  doi     = {10.1007/BF01208782}
}

@article{ThomasYin1984,
  author  = {Thomas, Lawrence E. and Yin, Zhong},
  title   = {Low temperature expansions for the {Gibbs} states of
             quantum {Ising} lattice systems},
  journal = {Journal of Mathematical Physics},
  volume  = {25},
  pages   = {3128--3134},
  year    = {1984},
  doi     = {10.1063/1.526030}
}

@article{Yin:2024hjm,
    author = "Yin, Chao and Surace, Federica M. and Lucas, Andrew",
    title = "{Theory of Metastable States in Many-Body Quantum Systems}",
    eprint = "2408.05261",
    archivePrefix = "arXiv",
    primaryClass = "math-ph",
    doi = "10.1103/PhysRevX.15.011064",
    journal = "Phys. Rev. X",
    volume = "15",
    number = "1",
    pages = "011064",
    year = "2025"
}

@misc{liu2026robustquantummemorythermal,
      title={Robust Quantum Memory in Thermal Equilibrium}, 
      author={Jiaxin Liu and Danyue Ma and Jiancheng Fang},
      year={2026},
      eprint={2611.36879},
      archivePrefix={arXiv},
      primaryClass={quant-ph},
      url={https://arxiv.org/abs/2611.36879}, 
}

@misc{lucas26,
      title={{Robust emergent symmetry at finite energy density in quantum LDPC codes with linear confinement}}, 
      author={Andrew Lucas},
      year={to appear}
}

@article{Hong:2024vlr,
    author = "Hong, Yifan and Guo, Jinkang and Lucas, Andrew",
    title = "{Quantum memory at nonzero temperature in a thermodynamically trivial system}",
    eprint = "2403.10599",
    archivePrefix = "arXiv",
    primaryClass = "quant-ph",
    doi = "10.1038/s41467-024-55570-7",
    journal = "Nature Commun.",
    volume = "16",
    number = "1",
    pages = "316",
    year = "2025"
}

@article{BreuckmannEberhardt2021Balanced,
  author = {Breuckmann, Nikolas P. and Eberhardt, Jens N.},
  title = {Balanced Product Quantum Codes},
  journal = {IEEE Transactions on Information Theory},
  volume = {67},
  number = {10},
  pages = {6653--6674},
  year = {2021},
  doi = {10.1109/TIT.2021.3097347},
  eprint = {2012.09271},
  archivePrefix = {arXiv},
  primaryClass = {quant-ph}
}

@article{Kitaev1997QuantumComputations,
  author = {Kitaev, A. Yu.},
  title = {Quantum computations: algorithms and error correction},
  journal = {Russian Mathematical Surveys},
  volume = {52},
  number = {6},
  pages = {1191--1249},
  year = {1997},
  doi = {10.1070/RM1997v052n06ABEH002155}
}

@inproceedings{BravyiHastings2014Homological,
  author = {Bravyi, Sergey and Hastings, Matthew B.},
  title = {Homological Product Codes},
  booktitle = {Proceedings of the 46th Annual ACM Symposium on Theory of Computing},
  pages = {273--282},
  year = {2014},
  eprint = {1311.0885},
  archivePrefix = {arXiv},
  primaryClass = {quant-ph},
  note = {Section references refer to the full arXiv version}
}

@article{HiggottBreuckmann2023SingleShot,
  author = {Higgott, Oscar and Breuckmann, Nikolas P.},
  title = {Improved Single-Shot Decoding of Higher-Dimensional Hypergraph-Product Codes},
  journal = {PRX Quantum},
  volume = {4},
  number = {2},
  pages = {020332},
  year = {2023},
  doi = {10.1103/PRXQuantum.4.020332},
  eprint = {2206.03122},
  archivePrefix = {arXiv},
  primaryClass = {quant-ph}
}

@article{ZengPryadko2019HigherDimensional,
  author = {Zeng, Weilei and Pryadko, Leonid P.},
  title = {Higher-Dimensional Quantum Hypergraph-Product Codes with Finite Rates},
  journal = {Physical Review Letters},
  volume = {122},
  number = {23},
  pages = {230501},
  year = {2019},
  doi = {10.1103/PhysRevLett.122.230501},
  eprint = {1810.01519},
  archivePrefix = {arXiv},
  primaryClass = {quant-ph}
}

@article{CalderbankShor1996,
  author = {Calderbank, A. R. and Shor, Peter W.},
  title = {Good Quantum Error-Correcting Codes Exist},
  journal = {Physical Review A},
  volume = {54},
  number = {2},
  pages = {1098},
  year = {1996},
  doi = {10.1103/PhysRevA.54.1098},
  eprint = {quant-ph/9512032},
  archivePrefix = {arXiv}
}

@article{Steane1996,
  author = {Steane, Andrew M.},
  title = {Multiple-Particle Interference and Quantum Error Correction},
  journal = {Proceedings of the Royal Society of London. Series A},
  volume = {452},
  pages = {2551},
  year = {1996},
  doi = {10.1098/rspa.1996.0136},
  eprint = {quant-ph/9601029},
  archivePrefix = {arXiv}
}

@article{DennisKitaevLandahlPreskill2002,
  author = {Dennis, Eric and Kitaev, Alexei and Landahl, Andrew and Preskill, John},
  title = {Topological Quantum Memory},
  journal = {Journal of Mathematical Physics},
  volume = {43},
  number = {9},
  pages = {4452--4505},
  year = {2002},
  doi = {10.1063/1.1499754},
  eprint = {quant-ph/0110143},
  archivePrefix = {arXiv}
}

@book{Hatcher2002,
  author = {Hatcher, Allen},
  title = {Algebraic Topology},
  publisher = {Cambridge University Press},
  year = {2002},
  url = {https://pi.math.cornell.edu/~hatcher/AT/AT.pdf}
}

@article{TillichZemor2014,
  author = {Tillich, Jean-Pierre and Z{\'e}mor, Gilles},
  title = {Quantum {LDPC} Codes With Positive Rate and Minimum Distance Proportional to the Square Root of the Blocklength},
  journal = {IEEE Transactions on Information Theory},
  volume = {60},
  number = {2},
  pages = {1193--1202},
  year = {2014},
  doi = {10.1109/TIT.2013.2292061},
  eprint = {0903.0566},
  archivePrefix = {arXiv}
}

@article{Ueltschi2004,
  author  = {Ueltschi, Daniel},
  title   = {Cluster expansions and correlation functions},
  journal = {Moscow Mathematical Journal},
  year    = {2004},
  volume  = {4},
  number  = {2},
  pages   = {511--522},
  doi     = {10.17323/1609-4514-2004-4-2-511-522},
  eprint  = {math-ph/0304003},
  archivePrefix = {arXiv}
}

@incollection{Penrose1967,
  author    = {Penrose, Oliver},
  title     = {Convergence of fugacity expansions for classical systems},
  booktitle = {Statistical Mechanics: Foundations and Applications},
  editor    = {Bak, T. A.},
  publisher = {W. A. Benjamin},
  address   = {New York},
  year      = {1967},
  pages     = {101--109}
}

@article{Mayer1937,
  author  = {Mayer, Joseph E.},
  title   = {The statistical mechanics of condensing systems. {I}},
  journal = {The Journal of Chemical Physics},
  year    = {1937},
  volume  = {5},
  number  = {1},
  pages   = {67--73},
  doi     = {10.1063/1.1749933}
}

@article{AlickiEtAl2010,
  author = {Alicki, R. and Horodecki, M. and Horodecki, P. and Horodecki, R.},
  title = {On Thermal Stability of Topological Qubit in {Kitaev}'s {4D} Model},
  journal = {Open Systems \& Information Dynamics},
  volume = {17},
  pages = {1--20},
  year = {2010},
  doi = {10.1142/S1230161210000023}
}

@article{BombinEtAl2013,
  author = {Bombin, H. and Chhajlany, R. W. and Horodecki, M. and Martin-Delgado, M. A.},
  title = {Self-correcting quantum computers},
  journal = {New Journal of Physics},
  volume = {15},
  pages = {055023},
  year = {2013},
  doi = {10.1088/1367-2630/15/5/055023}
}

@misc{Thorngren2026GaugeAveraging,
  author = {Thorngren, Ryan},
  title = {Perturbatively Stable Self-Correcting Classical Memory from Gauge Averaging},
  year = {2026},
  eprint = {2607.20605},
  archivePrefix = {arXiv},
  primaryClass = {quant-ph},
  doi = {10.48550/arXiv.2607.20605},
  url = {https://arxiv.org/abs/2607.20605}
}

@article{BrownEtAl2016,
  author = {Brown, Benjamin J. and Loss, Daniel and Pachos, Jiannis K. and Self, Chris N. and Wootton, James R.},
  title = {Quantum memories at finite temperature},
  journal = {Reviews of Modern Physics},
  volume = {88},
  pages = {045005},
  year = {2016},
  doi = {10.1103/RevModPhys.88.045005}
}

@article{PaceWen2023,
  author = {Pace, Salvatore D. and Wen, Xiao-Gang},
  title = {Exact emergent higher-form symmetries in bosonic lattice models},
  journal = {Physical Review B},
  volume = {108},
  pages = {195147},
  year = {2023},
  doi = {10.1103/PhysRevB.108.195147}
}

@article{BravyiHastingsVerstraete2006,
  author = {Bravyi, S. and Hastings, M. B. and Verstraete, F.},
  title = {{Lieb--Robinson} Bounds and the Generation of Correlations and Topological Quantum Order},
  journal = {Physical Review Letters},
  volume = {97},
  pages = {050401},
  year = {2006},
  doi = {10.1103/PhysRevLett.97.050401}
}

@article{SangZouHsieh2024,
  author = {Sang, Shengqi and Zou, Yijian and Hsieh, Timothy H.},
  title = {Mixed-State Quantum Phases: Renormalization and Quantum Error Correction},
  journal = {Physical Review X},
  volume = {14},
  pages = {031044},
  year = {2024},
  doi = {10.1103/PhysRevX.14.031044}
}

@article{HastingsWen2005,
  author       = {Hastings, M. B. and Wen, Xiao-Gang},
  title        = {Quasiadiabatic continuation of quantum states: The stability of topological ground-state degeneracy and emergent gauge invariance},
  journal      = {Physical Review B},
  volume       = {72},
  pages        = {045141},
  year         = {2005},
  doi          = {10.1103/PhysRevB.72.045141}
}

@article{BachmannEtAl2012,
  author       = {Bachmann, Sven and Michalakis, Spyridon and Nachtergaele, Bruno and Sims, Robert},
  title        = {Automorphic equivalence within gapped phases of quantum lattice systems},
  journal      = {Communications in Mathematical Physics},
  volume       = {309},
  pages        = {835--871},
  year         = {2012},
  doi          = {10.1007/s00220-011-1380-0}
}

@inproceedings{PanteleevKalachev2022,
  author       = {Panteleev, Pavel and Kalachev, Gleb},
  title        = {Asymptotically good quantum and locally testable classical {LDPC} codes},
  booktitle    = {Proceedings of the 54th Annual ACM SIGACT Symposium on Theory of Computing},
  pages        = {375--388},
  year         = {2022},
  doi          = {10.1145/3519935.3520017}
}

@inproceedings{LeverrierZemor2022,
  author       = {Leverrier, Anthony and Z{\'e}mor, Gilles},
  title        = {Quantum {Tanner} codes},
  booktitle    = {2022 IEEE 63rd Annual Symposium on Foundations of Computer Science (FOCS)},
  pages        = {872--883},
  year         = {2022},
  doi          = {10.1109/FOCS54457.2022.00117}
}

@article{LuHsiehGrover2020,
  author       = {Lu, Tsung-Cheng and Hsieh, Timothy H. and Grover, Tarun},
  title        = {Detecting topological order at finite temperature using entanglement negativity},
  journal      = {Physical Review Letters},
  volume       = {125},
  pages        = {116801},
  year         = {2020},
  doi          = {10.1103/PhysRevLett.125.116801}
}

@article{PoulinMelkoHastings2019,
  author       = {Poulin, David and Melko, Roger G. and Hastings, Matthew B.},
  title        = {Self-correction in {Wegner}'s three-dimensional {Ising} lattice gauge theory},
  journal      = {Physical Review B},
  volume       = {99},
  pages        = {094103},
  year         = {2019},
  doi          = {10.1103/PhysRevB.99.094103}
}

@article{StahlEtAl2026,
  author       = {Stahl, Charles and Placke, Benedikt and Khemani, Vedika and Li, Yaodong},
  title        = {Slow mixing and emergent one-form symmetries in three-dimensional {$\mathbb{Z}_2$} gauge theory},
  journal      = {Physical Review E},
  volume       = {114},
  pages        = {034126},
  year         = {2026},
  doi          = {10.1103/5ypm-x96s}
}

@article{HermeleFisherBalents2004,
  author       = {Hermele, Michael and Fisher, Matthew P. A. and Balents, Leon},
  title        = {Pyrochlore photons: The {$U(1)$} spin liquid in a {$S=1/2$} three-dimensional frustrated magnet},
  journal      = {Physical Review B},
  volume       = {69},
  pages        = {064404},
  year         = {2004},
  doi          = {10.1103/PhysRevB.69.064404}
}

@article{GingrasMcClarty2014,
  author       = {Gingras, M. J. P. and McClarty, P. A.},
  title        = {Quantum spin ice: a search for gapless quantum spin liquids in pyrochlore magnets},
  journal      = {Reports on Progress in Physics},
  volume       = {77},
  pages        = {056501},
  year         = {2014},
  doi          = {10.1088/0034-4885/77/5/056501}
}

@phdthesis{Gottesman1997,
  author       = {Gottesman, Daniel},
  title        = {Stabilizer Codes and Quantum Error Correction},
  school       = {California Institute of Technology},
  year         = {1997},
  doi          = {10.7907/rzr7-dt72},
  eprint       = {quant-ph/9705052},
  archivePrefix= {arXiv}
}

@article{CalderbankEtAl1998,
  author       = {Calderbank, A. R. and Rains, E. M. and Shor, P. W. and Sloane, N. J. A.},
  title        = {Quantum error correction via codes over {GF(4)}},
  journal      = {IEEE Transactions on Information Theory},
  volume       = {44},
  pages        = {1369--1387},
  year         = {1998},
  doi          = {10.1109/18.681315}
}

@article{Campbell2019,
  author       = {Campbell, Earl T.},
  title        = {A theory of single-shot error correction for adversarial noise},
  journal      = {Quantum Science and Technology},
  volume       = {4},
  pages        = {025006},
  year         = {2019},
  doi          = {10.1088/2058-9565/aafc8f}
}

@book{Watrous2018,
  author       = {Watrous, John},
  title        = {The Theory of Quantum Information},
  publisher    = {Cambridge University Press},
  year         = {2018},
  doi          = {10.1017/9781316848142}
}

@article{PoghosyanUeltschi2009,
  author       = {Poghosyan, Suren and Ueltschi, Daniel},
  title        = {Abstract cluster expansion with applications to statistical mechanical systems},
  journal      = {Journal of Mathematical Physics},
  volume       = {50},
  pages        = {053509},
  year         = {2009},
  doi          = {10.1063/1.3124770}
}

@article{Winter1999,
  author       = {Winter, Andreas},
  title        = {Coding theorem and strong converse for quantum channels},
  journal      = {IEEE Transactions on Information Theory},
  volume       = {45},
  pages        = {2481--2485},
  year         = {1999},
  doi          = {10.1109/18.796385}
}

@misc{YinLiKhemaniRakovszky2026,
  author = {Yin, Chao and Li, Yaodong and Khemani, Vedika and Rakovszky, Tibor},
  title  = {Provably stable quantum thermal phases of matter},
  year   = {to appear}
}

@article{BravyiHastings2011,
  author  = {Bravyi, Sergey and Hastings, Matthew B.},
  title   = {A Short Proof of Stability of Topological Order under Local Perturbations},
  journal = {Communications in Mathematical Physics},
  volume  = {307},
  pages   = {609--627},
  year    = {2011},
  doi     = {10.1007/s00220-011-1346-2}
}

@article{MichalakisZwolak2013,
  author  = {Michalakis, Spyridon and Zwolak, Justyna P.},
  title   = {Stability of Frustration-Free {Hamiltonians}},
  journal = {Communications in Mathematical Physics},
  volume  = {322},
  pages   = {277--302},
  year    = {2013},
  doi     = {10.1007/s00220-013-1762-6}
}

@article{NachtergaeleSimsYoung2022,
  author  = {Nachtergaele, Bruno and Sims, Robert and Young, Amanda},
  title   = {Quasi-Locality Bounds for Quantum Lattice Systems. Part {II}.
             Perturbations of Frustration-Free Spin Models with Gapped Ground States},
  journal = {Annales Henri Poincar{\'e}},
  volume  = {23},
  pages   = {393--511},
  year    = {2022},
  doi     = {10.1007/s00023-021-01086-5}
}

\end{document}